\expandafter\edef\csname hypers\string @fe\endcsname{\catcode
                                             `\noexpand @=\the\catcode`\@}%
\catcode`\@=11
%
%
\ifx\hyper@utoprocess\hyper@ndefined
\else
 \expandafter\hyper@utoprocess\fi
\ifx\hyperd@ne\hyper@ndefined
 \global\let\hyperd@ne=\relax
\else
 \hypers@fe
 \errhelp{hyperbasics.tex needs to be included only once outside
          of any {...} or \begingroup...\endgroup. You have tried to
          include it more than once. If the previous include was indeed
          outside any groupings, continue and all will be well.}%
 \errmessage{Input this file only once!}%
 \expandafter \fi
%
%
\def\hyperv@rsion{12}%
%
%
\newread\hyperf@le
\def\hyperf@lename{\jobname.hrf}%
\immediate\openin\hyperf@le\hyperf@lename\relax
\ifeof\hyperf@le\relax
 \immediate\closein\hyperf@le\relax
\else
 \immediate\closein\hyperf@le\relax
 \input \hyperf@lename
\fi
%
%
\newwrite\hyperf@le
\immediate\openout\hyperf@le\hyperf@lename
%
%
\newtoks\hypert@ks
%
%
\edef\hypert@mp{\catcode`\noexpand\%=\the\catcode`\%}
\catcode`\%=12
\def\hyperp@rcent{
\hypert@mp
\edef\hypert@mp{\catcode`\noexpand\#=\the\catcode`\#}%
\catcode`\#=12
\def\hyperh@sh{#}%
\hypert@mp
\let\hypert@mp=\relax
\let\hyper@nd=\relax
\def\hyperbl@nk{ }
\def\hyperstr@pquote#1"#2\hyper@nd{
   #1
   \ifx\hyper@nd#2\hyper@nd
   \else\hyperp@rcent22\hyperstr@pquote#2\hyper@nd\fi}%
\def\hyperstr@pblank#1 #2\hyper@nd{
   #1
   \ifx\hyper@nd#2\hyper@nd
   \else\hyperp@rcent20\hyperstr@pblank#2\hyper@nd\fi}
\long\def\hyper@nchor#1#2{\edef\hyperm@cro{html:<A #1>}%
                          \special\expandafter{\hyperm@cro}%
                          {#2}}%
\def\hyper@atm@ning#1->#2\hyper@nd{#2}
\def\hyperlink{\protect\hyperlink@}
\def\hyperlink@{{\catcode\expandafter`\noexpand\#=12 
                 \catcode\expandafter`\noexpand\%=12 
                 \catcode\expandafter`\noexpand\~=12
                \expandafter}\hyperlink@@}
\def\hyperlink@@#1{\protect\hyperlink@@@{#1}}
\def\hyperlink@@@#1{\edef\hypert@mp{#1}%
               \edef\hypert@mp{\expandafter\hyper@atm@ning\meaning\hypert@mp
                               \hyper@nd}%
               \edef\hypert@mp{\expandafter\hyperstr@pquote%
                               \hypert@mp"\hyper@nd}%
               \edef\hypert@mp{\expandafter\expandafter\expandafter
                               \hyperstr@pblank\expandafter%
                               \hypert@mp\hyperbl@nk\hyper@nd}%
               \hyper@nchor{href=\expandafter"\hypert@mp"}}%
\def\hypertarget#1{\edef\hypert@mp{#1}%
               \edef\hypert@mp{\expandafter\hyper@atm@ning\meaning\hypert@mp
                               \hyper@nd}%
               \edef\hypert@mp{\expandafter\hyperstr@pquote%
                               \hypert@mp"\hyper@nd}%
               \edef\hypert@mp{\expandafter\expandafter\expandafter
                               \hyperstr@pblank\expandafter%
                               \hypert@mp\hyperbl@nk\hyper@nd}%
               \hyper@nchor{name=\expandafter"\hypert@mp"}}%
\def\hyperref{\afterassignment\hyperr@f\let\hyperp@ram}
\def\hyperr@f{\ifx\hyperp@ram{\iffalse}\fi
               \expandafter\expandafter\expandafter\hyperr@@
               \expandafter{%
              \else
               \iffalse}\fi
               \ifx\hyperp@ram\hyper@ndefined
                 \message{Undefined reference}%
                 \def\hyperp@r@m{{}{undefined}{}}%
               \else
                 \edef\hyperp@r@m{\hyperp@ram}%
               \fi
               \expandafter\expandafter\expandafter\hyperr@@
               \expandafter\hyperp@r@m
              \fi}%
\def\hyperr@@#1#2#3{\ifx\hyper@ndefined#1\hyper@ndefined
                    \hypert@ks\expandafter{\hyperh@sh#2.#3}%
                    \else
                     \ifx\hyper@ndefined#2#3\hyper@ndefined
                      \hypert@ks{#1}%
                     \else
                      \def\hypert@mp{#1}%
                      \hypert@ks\expandafter\expandafter\expandafter
                      {\expandafter\hypert@mp\hyperh@sh#2.#3}%
                     \fi
                    \fi
                    \expandafter\hyperlink\expandafter{\the\hypert@ks}}%
\def\hyperdef#1#2#3{{\escapechar=`\\\relax
                     \edef\hyper@t@mp@{\hyperstr@pquote#2.#3"\hyper@nd}%
                     \expandafter\ifx\csname hyperd@\meaning\hyper@t@mp@
                     \endcsname
                     \relax
                     \expandafter\gdef\csname hyperd@\meaning\hyper@t@mp@
                     \endcsname{}%
                     \gdef#1{{}{\hyperstr@pquote#2"\hyper@nd}%
                               {\hyperstr@pquote#3"\hyper@nd}}%
                     \immediate\write\hyperf@le{\def\noexpand#1{{}%
                        {\noexpand\hyperstr@pquote#2"\noexpand\hyper@nd}%
                        {\noexpand\hyperstr@pquote#3"\noexpand\hyper@nd}}}%
                     \xdef\hyper@t@mp@{\global\let\noexpand\hyper@t@mp@=\relax
                                       \noexpand\hypertarget{\hyper@t@mp@}}%
                     \global\hypert@ks={\hyper@t@mp@}%
                     \else
                     \message\expandafter{\expandafter'\hyper@t@mp@' duplicate}%
		     \def\hyper@@tmp@{\hyperdef{#1}{#2}}%
		     \edef\hyper@@tmp@@{{#3@}}%
                     \global\let\hyper@t@mp@=\relax
                     \global\hypert@ks=\expandafter\expandafter
		     \expandafter{\expandafter\hyper@@tmp@\hyper@@tmp@@}%
                     \fi}\the\hypert@ks}%

\def\hyper@nique#1#2#3#4{{\escapechar=`\\\relax
                     \edef\hyper@t@mp@{\hyperstr@pquote#2.#3"\hyper@nd}%
                     \expandafter\ifx\csname hyperd@\meaning\hyper@t@mp@
                     \endcsname
                     \relax
                     \gdef#1{{}{\hyperstr@pquote#2"\hyper@nd}%
                               {\hyperstr@pquote#3"\hyper@nd}}%
                     \global\let\hyper@t@mp@=\relax
                     #4%
                     \else
		     \def\hyper@@tmp@{\hyper@nique{#1}{#2}}%
		     \edef\hyper@@tmp@@{{#3@}}%
                     \global\let\hyper@t@mp@=\relax
   		     \expandafter\hyper@@tmp@\hyper@@tmp@@{#4}%
                     \fi}}%

\ifx\protect\hyper@ndefined\let\protect=\relax\fi
\let\hyper@@@@=\relax
\def\hyper@@{\let\hyper@@@=\relax}%
\hyper@@
\def\hyper@{\relax\let\hyper@@@\noexpand\hyper@\noexpand}%
\def\hyperpr@ref{\hyper@@\hyperref}
\def\hyperpr@link{\hyper@@\hyperlink}
\def\hyperpr@def{\hyper@@\hyperdef}
\let\hyper@marker=\relax
\def\hyper@@tokenize#1\hyper@marker{#1}
\def\hyper@tokenize{\expandafter\endgroup\hyper@@tokenize}
\def\hyperpr@tokenize{\hyper@@\hyper@tokenize}

\edef\href{\begingroup\catcode`\string @=11
            \hyper@\hyperpr@tokenize\hyper@\hyperpr@link
            \hyper@marker}
\let\hname\hypertarget
\def\allowoncemore{\def\hyper@utoprocess{\let\hyper@utoprocess=\hyper@ndefined
                                         \hypers@fe }}%
%
%
\hypers@fe
 

\input amssym.tex 

\def\unredoffs{}
\tolerance=1000\hfuzz=2pt\def\fontflag{cm}
\catcode`\@=11 
\ifx\hyperdef\UNd@FiNeD\def\hyperdef#1#2#3#4{#4}\def\hyperref#1#2#3#4{#4}\def\href#1#2{#2}\fi
\magnification=1200\unredoffs\baselineskip=16pt plus 2pt minus 1pt
\def\Title#1#2{\nopagenumbers\rightline{#1}%
\vskip 1in\centerline{#2}\vskip .5in\pageno=0}
\def\Date#1{\vfill\leftline{#1}\tenpoint\supereject%
\footline={\hss\tenrm\hyperdef\hypernoname{page}\folio\folio\hss}}%

{\count255=\time\divide\count255 by 60 \xdef\hourmin{\number\count255}
 \multiply\count255 by-60\advance\count255 by\time
 \xdef\hourmin{\hourmin:\ifnum\count255<10 0\fi\the\count255}
}
\def\date{\number\day.\number\month.\number\year\ at \hourmin}

\def\draft{\message{ DRAFTMODE }\def\draftdate{{\rm Preliminary draft: \date}}%
\headline={\hfil\draftdate}\writelabels\baselineskip=20pt plus 2pt minus 2pt}
\def\nolabels{\def\wrlabeL##1{}\def\eqlabeL##1{}\def\reflabeL##1{}}
\def\writelabels{\def\wrlabeL##1{\leavevmode\vadjust{\rlap{\smash%
{\line{{\escapechar=` \hfill\rlap{\sevenrm\hskip.03in\string##1}}}}}}}%
\def\eqlabeL##1{{\escapechar-1\rlap{\sevenrm\hskip.05in\string##1}}}%
\def\reflabeL##1{\noexpand\llap{\noexpand\sevenrm\string\string\string##1}}}
\nolabels

\global\newcount\secno \global\secno=0
\global\newcount\meqno \global\meqno=1
\def\s@csym{}

\def\newsec#1\par{\global\advance\secno by1%
{\toks0{#1}\message{(\the\secno. \the\toks0)}}%
\global\subsecno=0\eqnres@t\let\s@csym\secsym\xdef\secn@m{\the\secno}\noindent
{\bf\hyperdef\hypernoname{section}{\the\secno}{\the\secno.} #1}%
\writetoca{{\string\hyperref{}{section}{\the\secno}{\bf \the\secno\quad}} {\bf #1}}\par%
\nobreak\medskip\nobreak\noindent\ignorespaces}
\def\eqnres@t{\xdef\secsym{\the\secno.}\global\meqno=1\bigbreak\bigskip}
\def\sequentialequations{\def\eqnres@t{\bigbreak}}\xdef\secsym{}

\global\newcount\subsecno \global\subsecno=0
\def\subsec#1\par{\global\advance\subsecno by1%
{\toks0{#1}\message{(\s@csym\the\subsecno. \the\toks0)}}%
\global\subsubsecno=0%
\ifnum\lastpenalty>9000\else\bigbreak\fi
\noindent{\it\hyperdef\hypernoname{subsection}{\secn@m.\the\subsecno}%
{\secn@m.\the\subsecno.} #1}\writetoca{\string\hskip1.45cm
{\string\hyperref{}{subsection}{\secn@m.\the\subsecno}{\secn@m.\the\subsecno.}}
{#1}}\par\nobreak\medskip\nobreak\noindent\ignorespaces}

\global\newcount\subsubsecno \global\subsubsecno=0
\def\subsubsec#1\par{\global\advance\subsubsecno by1%
{\toks0{#1}\message{(\secn@m.\the\subsecno.\the\subsubsecno. \the\toks0)}}%
\global\subsubsubsecno=0%
\ifnum\lastpenalty>9000\else\bigbreak\fi
\noindent{\it\hyperdef\hypernoname{subsubsection}{\secn@m.\the\subsecno\the\subsubsecno}%
{\secn@m.\the\subsecno.\the\subsubsecno.} #1}
\par\nobreak\medskip\nobreak\noindent\ignorespaces}

\global\newcount\subsubsubsecno \global\subsubsubsecno=0
\def\subsubsubsec#1\par{\global\advance\subsubsubsecno by1%
{\toks0{#1}\message{(\secn@m.\the\subsecno.\the\subsubsecno.\the\subsubsubsecno \the\toks0)}}%
\ifnum\lastpenalty>9000\else\bigbreak\fi
\noindent{\it\hyperdef\hypernoname{subsubsection}{\secn@m.\the\subsecno\the\subsubsecno\the\subsubsubsecno}%
{\secn@m.\the\subsecno.\the\subsubsecno.\the\subsubsubsecno.} #1}%
\par\nobreak\medskip\nobreak\noindent\ignorespaces}


\def\newnewsec#1#2\par{\global\advance\secno by1%
{\toks0{#2}\message{(\secn@m. \the\toks0)}}%
\global\subsecno=0\global\subsubsecno=0\eqnres@t\let\s@csym\secsym\xdef\secn@m{\the\secno}\noindent
\ifnum\lastpenalty>9000\else\bigbreak\fi
\noindent{\bf\hyperdef\hypernoname{section}{\secn@m}{\secn@m.} #2}%
\writetoca{{\string\hyperref{}{section}{\the\secno}{\bf \the\secno\quad}} {\bf #2}}
\DefWarn#1%
\xdef#1{\noexpand\hyperref{}{section}{\the\secno}%
{\the\secno}}\writedef{#1\leftbracket#1}\wrlabeL{#1=#1}%
\par\nobreak\medskip\nobreak\noindent\ignorespaces}

\def\newsubsec#1#2\par{\global\advance\subsecno by1%
{\toks0{#2}\message{(\secn@m.\the\subsecno. \the\toks0)}}%
\global\subsubsecno=0%
\ifnum\lastpenalty>9000\else\bigbreak\fi
\noindent{\it\hyperdef\hypernoname{subsection}{\secn@m.\the\subsecno}%
{\secn@m.\the\subsecno.} #2}
\DefWarn#1%
\xdef#1{\noexpand\hyperref{}{subsection}{\secn@m.\the\subsecno}%
{\secn@m.\the\subsecno}}\writedef{#1\leftbracket#1}\wrlabeL{#1=#1}%
\writetoca{\string\hskip1.45cm
{\string\hyperref{}{subsection}{\secn@m.\the\subsecno}{\secn@m.\the\subsecno.}}
{#2}}%
\par\nobreak\medskip\nobreak\noindent\ignorespaces}

\def\newsubsecstar#1#2\par{\global\advance\subsecno by1%
{\toks0{#2}\message{(\secn@m.\the\subsecno. \the\toks0)}}%
\global\subsubsecno=0%
\ifnum\lastpenalty>9000\else\bigbreak\fi
\noindent{\it\hyperdef\hypernoname{subsection}{\secn@m.\the\subsecno}%
{\secn@m.\the\subsecno.} #2}
\DefWarn#1%
\xdef#1{\noexpand\hyperref{}{subsection}{\secn@m.\the\subsecno}%
{\secn@m.\the\subsecno}}\writedef{#1\leftbracket#1}\wrlabeL{#1=#1}%
\par\nobreak\medskip\nobreak\noindent\ignorespaces}

\def\newsubsubsec#1#2\par{\global\advance\subsubsecno by1%
{\toks0{#2}\message{(\secn@m.\the\subsecno.\the\subsubsecno. \the\toks0)}}%
\global\subsubsubsecno=0%
\ifnum\lastpenalty>9000\else\bigbreak\fi
\noindent{\it\hyperdef\hypernoname{subsubsection}{\secn@m.\the\subsecno.\the\subsubsecno}%
{\secn@m.\the\subsecno.\the\subsubsecno.} #2}
\DefWarn#1%
\xdef#1{\noexpand\hyperref{}{subsubsection}{\secn@m.\the\subsecno.\the\subsubsecno}%
{\secn@m.\the\subsecno.\the\subsubsecno}}\writedef{#1\leftbracket#1}\wrlabeL{#1=#1}%
\par\nobreak\medskip\nobreak\noindent\ignorespaces}

\def\newsubsubsubsec#1#2\par{\global\advance\subsubsubsecno by1%
{\toks0{#2}\message{(\secn@m.\the\subsecno.\the\subsubsecno.\the\subsubsubsecno \the\toks0)}}%
\ifnum\lastpenalty>9000\else\bigbreak\fi
\noindent{\it\hyperdef\hypernoname{subsubsection}{\secn@m.\the\subsecno\the\subsubsecno\the\subsubsubsecno}%
{\secn@m.\the\subsecno.\the\subsubsecno.\the\subsubsubsecno.} #2}
\DefWarn#1%
\xdef#1{\noexpand\hyperref{}{subsubsubsection}{\secn@m.\the\subsecno.\the\subsubsecno.\the\subsubsubsecno}%
{\secn@m.\the\subsecno.\the\subsubsecno.\the\subsubsubsecno}}\writedef{#1\leftbracket#1}\wrlabeL{#1=#1}%
\par\nobreak\medskip\nobreak\noindent\ignorespaces}

\def\appendix#1#2{\global\meqno=1\global\subsecno=0\global\subsubsecno=0\xdef\secsym{\hbox{#1.}}%
\bigbreak\bigskip\noindent{\bf Appendix \hyperdef\hypernoname{appendix}{#1}%
{#1.} #2}{\toks0{(#1. #2)}\message{\the\toks0}}%
\xdef\s@csym{#1.}\xdef\secn@m{#1}%
\writetoca{{\string\hyperref{}{appendix}{#1}{\bf {#1}\quad}} {\bf #2}}%
\par\nobreak\medskip\nobreak}

%
\def\checkm@de#1#2{\ifmmode{\def\f@rst##1{##1}\hyperdef\hypernoname{equation}%
{#1}{#2}}\else\hyperref{}{equation}{#1}{#2}\fi}
\def\eqnn#1{\DefWarn#1\xdef #1{(\noexpand\relax\noexpand\checkm@de%
{\s@csym\the\meqno}{\secsym\the\meqno})}%
\wrlabeL#1\writedef{#1\leftbracket#1}\global\advance\meqno by1}
\def\f@rst#1{\c@t#1a\em@ark}\def\c@t#1#2\em@ark{#1}
\def\eqna#1{\DefWarn#1\wrlabeL{#1$\{\}$}%
\xdef #1##1{(\noexpand\relax\noexpand\checkm@de%
{\s@csym\the\meqno\noexpand\f@rst{##1}1}{\hbox{$\secsym\the\meqno##1$}})}
\writedef{#1\numbersign1\leftbracket#1{\numbersign1}}\global\advance\meqno by1}
\def\eqn#1#2{\DefWarn#1%
\xdef #1{(\noexpand\hyperref{}{equation}{\s@csym\the\meqno}%
{\secsym\the\meqno})}$$#2\eqno(\hyperdef\hypernoname{equation}%
{\s@csym\the\meqno}{\secsym\the\meqno})\eqlabeL#1$$%
\writedef{#1\leftbracket#1}\global\advance\meqno by1}
\def\xeqn{\expandafter\xe@n}\def\xe@n(#1){#1}
\def\xeqna#1{\expandafter\xe@n#1}
\def\eqns#1{(\e@ns #1{\hbox{}})}
\def\e@ns#1{\ifx\UNd@FiNeD#1\message{eqnlabel \string#1 is undefined.}%
\xdef#1{(?.?)}\fi{\let\hyperref=\relax\xdef\next{#1}}%
\ifx\next\em@rk\def\next{}\else%
\ifx\next#1\xeqn#1\else\def\n@xt{#1}\ifx\n@xt\next#1\else\xeqna#1\fi
\fi\let\next=\e@ns\fi\next}
\def\etag#1{\eqnn#1\eqno#1}\def\etaga#1{\eqna#1\eqno#1}
\def\DefWarn#1{}
%
\newskip\footskip\footskip14pt plus 1pt minus 1pt 
\def\footnotefont{\ninepoint}\def\f@t#1{\footnotefont #1\@foot}
\def\f@@t{\baselineskip\footskip\bgroup\footnotefont\aftergroup\@foot\let\next}
\setbox\strutbox=\hbox{\vrule height9.5pt depth4.5pt width0pt}
\global\newcount\ftno \global\ftno=0
\def\foot{\global\advance\ftno by1\def\foot@rg{\hyperref{}{footnote}%
{\the\ftno}{\the\ftno}\xdef\foot@rg{\noexpand\hyperdef\noexpand\hypernoname%
{footnote}{\the\ftno}{\the\ftno}}}\footnote{$^{\foot@rg}$}}
%
%
%
\global\newcount\refno \global\refno=1
\newwrite\rfile
\def\ref{[\hyperref{}{reference}{\the\refno}{\the\refno}]\nref}
\def\nref#1{\DefWarn#1%
\xdef#1{[\noexpand\hyperref{}{reference}{\the\refno}{\the\refno}]}%
\writedef{#1\leftbracket#1}%
\ifnum\refno=1\immediate\openout\rfile=\jobname.refs\fi
\chardef\wfile=\rfile\immediate\write\rfile{\noexpand\item{[\noexpand\hyperdef%
\noexpand\hypernoname{reference}{\the\refno}{\the\refno}]\ }%
\reflabeL{#1\hskip.31in}\pctsign}\global\advance\refno by1\findarg}
\def\findarg#1#{\begingroup\obeylines\newlinechar=`\^^M\pass@rg}
{\obeylines\gdef\pass@rg#1{\writ@line\relax #1^^M\hbox{}^^M}%
\gdef\writ@line#1^^M{\expandafter\toks0\expandafter{\striprel@x #1}%
\edef\next{\the\toks0}\ifx\next\em@rk\let\next=\endgroup\else\ifx\next\empty%
\else\immediate\write\wfile{\the\toks0}\fi\let\next=\writ@line\fi\next\relax}}
\def\striprel@x#1{} \def\em@rk{\hbox{}}
\def\lref{\begingroup\obeylines\lr@f}
\def\lr@f#1#2{\DefWarn#1\gdef#1{\let#1=\UNd@FiNeD\ref#1{#2}}\endgroup\unskip}
\def\semi{;\hfil\break}
\def\addref#1{\immediate\write\rfile{\noexpand\item{}#1}} 
\def\listrefs{\vfill\supereject\immediate\closeout\rfile\writestoppt
\baselineskip=\footskip\centerline{{\bf References}}\bigskip{\parindent=20pt%
\frenchspacing\escapechar=` \input \jobname.refs\vfill\eject}\nonfrenchspacing}
\def\startrefs#1{\immediate\openout\rfile=\jobname.refs\refno=#1}
\def\xref{\expandafter\xr@f}\def\xr@f[#1]{#1}
\def\refs#1{\count255=1[\r@fs #1{\hbox{}}]}
\def\r@fs#1{\ifx\UNd@FiNeD#1\message{reflabel \string#1 is undefined.}%
\nref#1{need to supply reference \string#1.}\fi%
\vphantom{\hphantom{#1}}{\let\hyperref=\relax\xdef\next{#1}}%
\ifx\next\em@rk\def\next{}%
\else\ifx\next#1\ifodd\count255\relax\xref#1\count255=0\fi%
\else#1\count255=1\fi\let\next=\r@fs\fi\next}
\def\figures{\centerline{{\bf Figure Captions}}\medskip\parindent=40pt%
\def\fig##1##2{\medskip\item{Fig.~\hyperdef\hypernoname{figure}{##1}{##1}.  }%
##2}}
%
\newwrite\ffile\global\newcount\figno \global\figno=1
\def\fig{fig.~\hyperref{}{figure}{\the\figno}{\the\figno}\nfig}
\def\nfig#1{\DefWarn#1%
\xdef#1{fig.~\noexpand\hyperref{}{figure}{\the\figno}{\the\figno}}%
\writedef{#1\leftbracket fig.\noexpand~\xfig#1}%
\ifnum\figno=1\immediate\openout\ffile=\jobname.figs\fi\chardef\wfile=\ffile%
{\let\hyperref=\relax
\immediate\write\ffile{\noexpand\medskip\noexpand\item{Fig.\ %
\noexpand\hyperdef\noexpand\hypernoname{figure}{\the\figno}{\the\figno}. }
\reflabeL{#1\hskip.55in}\pctsign}}\global\advance\figno by1\findarg}
\def\xfig{\expandafter\xf@g}\def\xf@g fig.\penalty\@M\ {}
\def\figs#1{figs.~\f@gs #1{\hbox{}}}
\def\f@gs#1{{\let\hyperref=\relax\xdef\next{#1}}\ifx\next\em@rk\def\next{}\else
\ifx\next#1\xfig #1\else#1\fi\let\next=\f@gs\fi\next}
%
\def\figin{\epsfcheck\figin}\def\figins{\epsfcheck\figins}
\def\epsfcheck{\ifx\epsfbox\UnDeFiNeD
\message{(NO epsf.tex, FIGURES WILL BE IGNORED)}
\gdef\figin##1{\vskip2in}\gdef\figins##1{\hskip.5in}
\else\message{(FIGURES WILL BE INCLUDED)}%
\gdef\figin##1{##1}\gdef\figins##1{##1}\fi}
\def\figinsert{\goodbreak\topinsert}
\def\ifig#1#2#3{\DefWarn#1\xdef#1{fig.~\the\figno}
\writedef{#1\leftbracket fig.\noexpand~\the\figno}%
\figinsert\figin{\centerline{#3}}
\smallskip
\leftskip=0pt \rightskip=0pt
\baselineskip12pt\noindent
{{\bf Fig.~\the\figno}\ \ninepoint #2}
\medskip
\global\advance\figno by1\par\endinsert}
\newwrite\lfile
{\escapechar-1\xdef\pctsign{\string\%}\xdef\leftbracket{\string\{}
\xdef\rightbracket{\string\}}\xdef\numbersign{\string\#}}
\def\writedefs{\immediate\openout\lfile=label.defs \def\writedef##1{%
{\let\hyperref=\relax\let\hyperdef=\relax\let\hypernoname=\relax
 \immediate\write\lfile{\string\checkdef\string##1\rightbracket}}}}%
\def\writestop{\def\writestoppt{\immediate\write\lfile{\string\pageno
 \the\pageno\string\startrefs\leftbracket\the\refno\rightbracket
 \string\def\string\secsym\leftbracket\secsym\rightbracket
 \string\secno\the\secno\string\meqno\the\meqno}\immediate\closeout\lfile}}
\def\writestoppt{}\def\writedef#1{}

\def\seclab#1\par{\DefWarn#1%
\xdef #1{\noexpand\hyperref{}{section}{\the\secno}{\the\secno}}%
\writedef{#1\leftbracket#1}\wrlabeL{#1=#1}\par%
\nobreak\medskip\nobreak\noindent\ignorespaces}
\def\subseclab#1\par{\DefWarn#1%
\xdef #1{\noexpand\hyperref{}{subsection}{\the\secno.\the\subsecno}%
{\the\secno.\the\subsecno}}\writedef{#1\leftbracket#1}\wrlabeL{#1=#1}\par%
\nobreak\medskip\nobreak\noindent\ignorespaces}
\def\subsubseclab#1\par{\DefWarn#1%
\xdef#1{\noexpand\hyperref{}{subsubsection}{\the\secno.\the\subsecno.\the\subsubsecno}%
{\the\secno.\the\subsecno.\the\subsubsecno}}\writedef{#1\leftbracket#1}\wrlabeL{#1=#1}\par%
\nobreak\medskip\nobreak\noindent\ignorespaces}
\def\applab#1\par{\DefWarn#1%
\xdef#1{\noexpand\hyperref{}{appendix}{\secn@m}{\secn@m}}%
\writedef{#1\leftbracket#1}\wrlabeL{#1=#1}%
\par\nobreak\medskip\nobreak\noindent\ignorespaces}
\def\appsublab#1{\DefWarn#1%
\xdef #1{\noexpand\hyperref{}{appendix}{\secn@m.\the\subsecno}{\secn@m.\the\subsecno}}%
\writedef{#1\leftbracket#1}\wrlabeL{#1=#1}}
\newwrite\tfile \def\writetoca#1{}
\def\leaderfill{\leaders\hbox to 1em{\hss.\hss}\hfill}
\def\writetoc{\immediate\openout\tfile=\jobname.toc
   \def\writetoca##1{{\edef\next{\write\tfile{\noindent ##1
   \string\leaderfill{
   \string\hyperref{}{page}{\noexpand\number\pageno}%
   {\noexpand\number\pageno}} \par}}\next}}
}
\newread\ch@ckfile
\def\listtoc{\immediate\closeout\tfile\immediate\openin\ch@ckfile=\jobname.toc
\ifeof\ch@ckfile\message{no file \jobname.toc, no table of contents this pass}%
\else\closein\ch@ckfile\centerline{\bf Contents}\nobreak\medskip%
{\baselineskip=15.5pt\footnotefont\parskip=0pt\catcode`\@=11\input\jobname.toc
\catcode`\@=12\bigbreak\bigskip}\fi}
\catcode`\@=12 
\font\authorfont=cmcsc10
\def\tenpoint{\def\rm{\fam0\tenrm}
\textfont0=\tenrm \scriptfont0=\sevenrm \scriptscriptfont0=\fiverm
\textfont1=\teni  \scriptfont1=\seveni  \scriptscriptfont1=\fivei
\textfont2=\tensy \scriptfont2=\sevensy \scriptscriptfont2=\fivesy
\textfont\itfam=\tenit \def\it{\fam\itfam\tenit}\def\footnotefont{\ninepoint}%
\textfont\bffam=\tenbf \def\bf{\fam\bffam\tenbf}\def\sl{\fam\slfam\tensl}\rm}
\font\ninerm=cmr9 \font\sixrm=cmr6 \font\ninei=cmmi9 \font\sixi=cmmi6
\font\ninesy=cmsy9 \font\sixsy=cmsy6 \font\ninebf=cmbx9
\font\nineit=cmti9 \font\ninesl=cmsl9 \skewchar\ninei='177
\skewchar\sixi='177 \skewchar\ninesy='60 \skewchar\sixsy='60
\def\ninepoint{\def\rm{\fam0\ninerm}
\textfont0=\ninerm \scriptfont0=\sixrm \scriptscriptfont0=\fiverm
\textfont1=\ninei \scriptfont1=\sixi \scriptscriptfont1=\fivei
\textfont2=\ninesy \scriptfont2=\sixsy \scriptscriptfont2=\fivesy
\textfont\itfam=\ninei \def\it{\fam\itfam\nineit}\def\sl{\fam\slfam\ninesl}%
\textfont\bffam=\ninebf \def\bf{\fam\bffam\ninebf}\rm}

\font\eightrm=cmr8
\font\eighti=cmmi8
\font\eightsy=cmsy8
\font\eightbf=cmbx8
\font\eighttt=cmtt8
\font\eightit=cmti8
\font\eightsl=cmsl8
\font\sixbf=cmbx6

\newskip\ttglue
\def\eightpoint{\def\rm{\fam0\eightrm}
  \textfont0=\eightrm \scriptfont0=\sixrm \scriptscriptfont0=\fiverm
  \textfont1=\eighti  \scriptfont1=\sixi  \scriptscriptfont1=\fivei
  \textfont2=\eightsy \scriptfont2=\sixsy \scriptscriptfont2=\fivesy
  \textfont3=\tenex   \scriptfont3=\tenex \scriptscriptfont3=\tenex
  \textfont\itfam=\eightit  \def\it{\fam\itfam\eightit}%
  \textfont\slfam=\eightsl  \def\sl{\fam\slfam\eightsl}%
  \textfont\ttfam=\eighttt  \def\tt{\fam\ttfam\eighttt}%
  \textfont\bffam=\eightbf  \scriptfont\bffam=\sixbf
   \scriptscriptfont\bffam=\fivebf  \def\bf{\fam\bffam\eightbf}%
  \tt \ttglue=.5em plus.25em minus.15em
  \normalbaselineskip=9pt
  \setbox\strutbox=\hbox{\vrule height7pt depth2pt width0pt}%
  \let\sc=\sixrm  \let\big=\eightbig  \normalbaselines\rm}
\hyphenation{anom-aly anom-alies coun-ter-term coun-ter-terms}

\def\tikzcaption#1#2{\DefWarn#1\xdef#1{Fig.~\the\figno}
\writedef{#1\leftbracket Fig.\noexpand~\the\figno}%
{
\smallskip
\leftskip=20pt \rightskip=20pt \baselineskip12pt\noindent
{{\bf Fig.~\the\figno}\ \ninepoint #2}
\bigskip
\global\advance\figno by1 \par}}

\def\ntoalpha#1{%
\ifcase#1%
@%
\or A\or B\or C\or D\or E\or F\or G\or H\or I\or J\or K\or L\or M%
\fi
}

\global\newcount\appno \global\appno=1
\def\applab#1{\xdef #1{\ntoalpha{\appno}}\writedef{#1\leftbracket#1}\wrlabeL{#1=#1}
\global\advance\appno by1}

\def\preprint#1 #2\par{\rightline{\vbox{\baselineskip12pt\hbox{#1}\hbox{#2}}}\vskip2cm}
%
\def\title#1\par{\centerline{\bf #1}\nopagenumbers\pageno=0}
\def\author#1\par{\bigskip\bigskip\centerline{#1}}

\newcount\addressno

\def\email#1#2{
\footnote{\null}{\kern-\parindent \llap{$^#1$\hskip1pt}email: #2}}

\def\startcenter{%
  \par
  \begingroup
  \leftskip=0pt plus 1fil
  \rightskip=\leftskip
  \parindent=0pt
  \parfillskip=0pt
}
\def\stopcenter{\endgroup}

\def\address{\bigskip%
  \ifnum\the\addressno=0\else\stopcenter\endgroup\fi
  \advance\addressno by 1%
  \begingroup
  \startcenter
  \it
  \obeylines
  \addressAux
}
\def\addressAux#1{#1}

\def\abstract{\stopcenter\endgroup\bigskip\bigskip\noindent}

\def\Dsl{\,\raise.15ex\hbox{/}\mkern-13.5mu D} 
\def\dsl{\raise.15ex\hbox{/}\kern-.57em\partial}
\def\tr{{\rm tr}} \def\Tr{{\rm Tr}}
\def\boxeqn#1{\vcenter{\vbox{\hrule\hbox{\vrule\kern3pt\vbox{\kern3pt
	\hbox{${\displaystyle #1}$}\kern3pt}\kern3pt\vrule}\hrule}}}
\def\grad#1{\,\nabla\!_{{#1}}\,}
\def\gradgrad#1#2{\,\nabla\!_{{#1}}\nabla\!_{{#2}}\,}
\def\lform{\hbox{$\sqcup$}\llap{\hbox{$\sqcap$}}}
\def\lie{\hbox{\it\$}} 

\def\ap{{\alpha^{\prime}}}
\def\halfap#1{\Big({\ap\over 2}\Big)^{\mkern-4mu #1}}
\def\a{\alpha}
\def\b{{\beta}}
\def\g{{\gamma}}
\def\d{{\delta}}
\def\e{{\epsilon}}
\def\l{\lambda}
\def\k{{\kappa}}
\def\s{{\sigma}}
\def\t{{\theta}}
\def\om{{\omega}}
\def\lb{{\overline\lambda}}
\def\llb{(\l\lb)}
\def\wb{{\overline w}}
\def\half{{1\over 2}}
\def\p{{\partial}}
\def\pb{{\overline\partial}}
\def\tb{{\overline\theta}}
\def\bar{\overline}
\def\({\left(}
\def\){\right)}
\def\dz{{\rm d}z}

\def\cA{{\cal A}}
\def\cB{{\cal B}}
\def\cC{{\cal C}}
\def\cF{{\cal F}}
\def\cI{{\cal I}}
\def\cJ{{\cal J}}
\def\cK{{\cal K}}
\def\cL{{\cal L}}
\def\cP{{\cal P}}
\def\cT{{\cal T}}
\def\cV{{\cal V}}
\def\cW{{\cal W}}
\def\cY{{\cal Y}}
\def\cZ{{\cal Z}}

\def\bV{{\Bbb V}}
\def\bA{{\Bbb A}}
\def\bW{{\Bbb W}}
\def\bF{{\Bbb F}}

\def\Box{\square}
\def\AYM{A^{\rm SYM}}

\def\psum{\mathop{\sum\nolimits'}}

\def\len#1{{%
\def\Dlen{\left|\mkern-1mu #1\mkern -0.5mu\right|}%
\def\Sslen{\left|\mkern-1.3mu #1\mkern -1.3mu\right|}%
\def\SSlen{\left|\mkern-2.8mu #1\mkern-1.3mu\right|}%
\mathchoice{\Dlen}{\Dlen}{\Sslen}{\SSlen}}}

\def\perm#1{{\rm perm}#1}
\def\eikx{{\bigl\langle \prod_{j=1}^4 {\rm e}^{i k^j\cdot x^j}\bigr\rangle}}
\def\ImOmega{\Im\Omega}
\def\lalb#1{(\l\g^{#1}\lb)}
\def\Im{\mathop{{\rm Im}}} 
\def\sfrac#1/#2{\kern.1em\raise.5ex\hbox{\the\scriptfont0 #1}%
\kern-.1em/\kern-.15em\lower.25ex\hbox{\the\scriptfont0 #2}}

\def\textbf#1{{\bf #1}}
\def\paragraph#1{\medskip\noindent{\it #1.} }

\font\tenshuffle=shuffle10 \font\sevenshuffle=shuffle7 \font\fiveshuffle=shuffle7 at 5pt
\def\shuffle{{%
\def\Dshuffle{\mathbin{\hbox{\tenshuffle\char'001}}}%
\def\Sshuffle{\mathbin{\hbox{\sevenshuffle\char'001}}}%
\def\SSshuffle{\mathbin{\hbox{\fiveshuffle\char'001}}}%
\mathchoice{\Dshuffle}{\Dshuffle}{\Sshuffle}{\SSshuffle}}}

\font\tenwedge=stmary10 \font\sevenwedge=stmary7 \font\fivewedge=stmary5
\def\owedge{%
\def\Dowedge{\mathbin{\hbox{\tenwedge\char"3F}}}%
\def\Sowedge{\mathbin{\hbox{\sevenwedge\char"3F}}}%
\def\SSowedge{\mathbin{\hbox{\fivewedge\char"3F}}}%
\mathchoice{\Dowedge}{\Dowedge}{\Sowedge}{\SSowedge}}

\def\qed{\hbox{\hskip 3pt
\vbox{\hrule\hbox to 7pt{\vrule height 7pt\hfill\vrule}
\hrule}}\hskip3pt}

\overfullrule=0pt\relax

\frenchspacing

\def\checkdef#1#2#{\harvcheckdefaux#1{#2}}
\def\harvcheckdefaux#1#2#3{%
\ifx\UndeFined#1%
  \def#1#2{#3}%
\else
  \immediate\write16{*** BUG ***: the label \string#1 is already defined ***}%
\fi}
\newread\instream
\def\openlabels{
\openin\instream= label.defs
\ifeof\instream\message{No labels in advance yet. Wait till next pass.}
\else\closein\instream \input label.defs
\fi}

\openin\instream= label.defs
\ifeof\instream\message{No labels in advance yet. Wait till next pass.}
\else\closein\instream \input label.defs
\fi
\writedefs

\def\arXiv:#1].{\hepthStrip#1 \nil}
\def\hepthStrip#1 #2\nil{\href{http://arxiv.org/abs/#1}{arXiv:#1 #2\unskip}].}

\font\frakfont=eufm10 at 10pt
\def\ce{\mathord{\hbox{\frakfont e}}}
\def\cf{\mathord{\hbox{\frakfont f}}}
\def\cm{\mathord{\hbox{\frakfont M}}}

\def\harvrefwarning#1{%
  \immediate\write16{Harvmac: unresolved reference \string#1; rerun TeX.}}
\def\harvrefcheck#1#2{%
  \ifx#1\harvrefundefined
    \harvrefwarning#1#2%
  \else\ifx#1\relax
    \harvrefwarning#1#2%
  \else#1\fi\fi}
\def\eqref#1{\harvrefcheck#1{(??)}}
\def\tabref#1{\harvrefcheck#1{Table~??}}
\def\secref#1{\harvrefcheck#1{??}}
\def\figref#1{\harvrefcheck#1{fig.~??}}
\def\eqaref#1#2{%
  \ifx#1\harvrefundefined
    \harvrefwarning#1(??#2)%
  \else\ifx#1\relax
    \harvrefwarning#1(??#2)%
  \else#1{#2}\fi\fi}

\def\harvdeclare#1#2{%
  \ifx#1\harvrefundefined\gdef#1{#2}%
  \else\ifx#1\relax\gdef#1{#2}\fi\fi}
\def\forwardeq#1{\harvdeclare#1{(??\harvrefwarning#1)}}
\def\forwardtable#1{\harvdeclare#1{\harvrefwarning#1Table~??}}
\def\forwardsection#1{\harvdeclare#1{\harvrefwarning#1??}}
\def\forwardfigure#1{\harvdeclare#1{\harvrefwarning#1fig.~??}}
\def\forwardeqa#1{%
  \ifx#1\harvrefundefined
    \gdef#1##1{(??##1\harvrefwarning#1)}%
  \else\ifx#1\relax
    \gdef#1##1{(??##1\harvrefwarning#1)}%
  \fi\fi}
\def\harvforwardstop{\harvforwardstop}
\def\harvforwardlist#1#2{%
  \begingroup\let\harvdeclareone#1%
  \harvforwardnext#2\harvforwardstop\endgroup}
\def\harvforwardnext#1{%
  \ifx#1\harvforwardstop
    \let\harvforwardcontinue\relax
  \else
    \harvdeclareone#1\let\harvforwardcontinue\harvforwardnext
  \fi\harvforwardcontinue}
\def\forwardeqs#1{\harvforwardlist\forwardeq{#1}}
\def\forwardeqas#1{\harvforwardlist\forwardeqa{#1}}
\def\forwardtables#1{\harvforwardlist\forwardtable{#1}}
\def\forwardsections#1{\harvforwardlist\forwardsection{#1}}
\def\forwardfigures#1{\harvforwardlist\forwardfigure{#1}}


\newcount\harvtableno
\newread\harvtablein
\newwrite\harvtableout

\def\harvtablelabel#1#2{%
  \xdef#1{Table\noexpand~\noexpand\hyperref{}{table}{#2}{#2}}}

\openin\harvtablein=\jobname.tables
\ifeof\harvtablein
  \closein\harvtablein
\else
  \closein\harvtablein
  \input \jobname.tables\relax
\fi
\immediate\openout\harvtableout=\jobname.tables

\def\tabref#1{%
  \ifx#1\harvtableundefined
    \message{Undefined table reference \string#1; rerun TeX.}%
    Table~??%
  \else #1\fi}

\long\def\harvtable#1#2#3#4{%
  \par\begingroup
  \global\advance\harvtableno by1
  \edef\harvcurrenttable{\the\harvtableno}%
  \harvtablelabel#2{\harvcurrenttable}%
  \immediate\write\harvtableout{%
    \string\harvtablelabel\string#2{\harvcurrenttable}}%
  #1%
  \centerline{\vbox{#3}}%
  \medskip
  {\baselineskip12pt\ninepoint\noindent\narrower
   {\bf\hyperdef\hypernoname{table}{\harvcurrenttable}%
     {Table~\harvcurrenttable.}}\ #4\par}%
  \endinsert
  \endgroup}

\long\def\toptable#1#2#3{\harvtable\topinsert#1{#2}{#3}}
\long\def\midtable#1#2#3{\harvtable\midinsert#1{#2}{#3}}

\input harvmac-linkstyle.tex
\edef\YoungRestoreAt{\catcode`\noexpand\@=\the\catcode`\@\relax}
\catcode`\@11\relax
\def\y@auto{auto}
\let\youngdim\y@auto
\def\Yinlinescale#1{\def\y@inline{#1}}
\def\Ydisplayscale#1{\def\y@display{#1}}
\def\Yfilledinlinescale#1{\def\y@filledinline{#1}}
\def\Yfilleddisplayscale#1{\def\y@filleddisplay{#1}}
\Yinlinescale{0.5}
\Ydisplayscale{0.8}
\Yfilledinlinescale{1.3}
\Yfilleddisplayscale{1.3}
\def\Yscale#1{\def\youngdim{#1}\y@autoscaletrue}
\def\Yautodim{\let\youngdim\y@auto\y@autoscaletrue}
\newbox\y@measurebox
\newbox\y@diagrambox
\newdimen\y@raise
\newif\ify@filled
\newif\ify@autoscale \y@autoscaletrue \def\Yautoscale#1{\ifnum #1=0
  \y@autoscalefalse\else\y@autoscaletrue\fi}
\newdimen\y@b@xdim
\newdimen\y@boxdim \y@boxdim=13pt
\def\Yboxdim#1{\y@autoscalefalse\y@boxdim=#1}
\newdimen\y@linethick    \y@linethick=.3pt
\def\Ylinethick#1{\y@linethick=#1}
\newskip\y@interspace \y@interspace=0ex plus 0.3ex
\def\Yinterspace#1{\y@interspace=#1}
\newif\ify@vcenter   \y@vcentertrue
\def\Yvcentermath#1{\ifnum #1=0 \y@vcenterfalse\else\y@vcentertrue\fi}
\newif\ify@stdtext   \y@stdtextfalse
\def\Ystdtext#1{\ifnum #1=0 \y@stdtextfalse\else\y@stdtexttrue\fi}
\newif\ify@enable@skew   \y@enable@skewfalse
\expandafter\ifx\csname enableskew\endcsname\relax
 \y@enable@skewfalse \else \y@enable@skewtrue\fi
\def\y@vr{\vrule height0.8\y@b@xdim width\y@linethick depth 0.2\y@b@xdim}
\def\y@emptybox{\y@vr\hbox to \y@b@xdim{\hfil}}
\ify@enable@skew
 \def\y@abcbox#1{\if :#1\else
   \y@vr\hbox to \y@b@xdim{\hfil#1\hfil}\fi}
 \def\y@mathabcbox#1{\if :#1\else
   \y@vr\hbox to \y@b@xdim{\hfil\mathsurround=0pt $#1$\hfil}\fi}
\else
 \def\y@abcbox#1{\y@vr\hbox to \y@b@xdim{\hfil#1\hfil}}
 \def\y@mathabcbox#1{\y@vr\hbox to \y@b@xdim{\hfil\mathsurround=0pt $#1$\hfil}}
\fi
\def\y@setdim{%
  \ify@autoscale
    \setbox\y@measurebox=\hbox{A}%
    \y@b@xdim=\y@scale\ht\y@measurebox
    \ifx\youngdim\y@auto
      \ify@filled\else
        \ifnum\y@style=2 \y@b@xdim=.7\y@b@xdim\fi
        \ifnum\y@style=3 \y@b@xdim=.5\y@b@xdim\fi
      \fi
    \fi
  \else
    \y@b@xdim=\y@boxdim \advance\y@b@xdim by -2\y@linethick
  \fi}
\def\y@make#1#2#3{\begingroup
  \def\y@style{#1}%
  \ifx\youngdim\y@auto
    \ify@filled
      \ifnum#1=0 \let\y@scale\y@filleddisplay
      \else\let\y@scale\y@filledinline\fi
    \else
      \ifnum#1=0 \let\y@scale\y@display
      \else\let\y@scale\y@inline\fi
    \fi
  \else\let\y@scale\youngdim\fi
  \y@setdim
  \setbox\y@diagrambox=\vbox{\offinterlineskip #2{#3}}%
  \ify@vcenter
    \ifmmode\vcenter{\box\y@diagrambox}%
    \else
      \y@raise=.5ex \advance\y@raise by -.5\ht\y@diagrambox
      \advance\y@raise by .5\dp\y@diagrambox
      \raise\y@raise\box\y@diagrambox
    \fi
  \else\box\y@diagrambox\fi
  \endgroup}
\def\y@typeset#1#2{%
  \ifmmode
    \mathchoice{\y@make0#1{#2}}{\y@make1#1{#2}}%
      {\y@make2#1{#2}}{\y@make3#1{#2}}%
  \else\y@make1#1{#2}\fi}
\newcount\y@counter
\newif\ify@islastarg
\def\y@lastargtest#1,#2 {\if\space #2 \y@islastargtrue
  \else\y@islastargfalse\fi}
\def\y@emptyboxes#1{\y@counter=#1\loop\ifnum\y@counter>0
  \advance\y@counter by -1 \y@emptybox\repeat}
\def\y@nelineemptyboxes#1{%
  \vbox{%
    \hrule height\y@linethick%
    \hbox{\y@emptyboxes{#1}\y@vr}
    \hrule height\y@linethick}\vskip-\y@linethick}
\def\yng(#1){\begingroup\y@filledfalse
  \hskip\y@interspace\y@typeset\y@buildempty{#1}%
  \hskip\y@interspace\endgroup}
\def\y@buildempty#1{%
  \y@lastargtest#1,
  \ify@islastarg\y@nelineemptyboxes{#1}%
  \else\y@ungempty(#1)\fi}
\def\y@ungempty(#1,#2){%
  \y@nelineemptyboxes{#1}
  \y@lastargtest#2,
  \ify@islastarg
   \y@nelineemptyboxes{#2}
  \else
   \y@ungempty(#2)
  \fi}
\def\y@nelettertest#1#2. {\if\space #2 \y@islastargtrue
  \else\y@islastargfalse\fi}
\def\y@abcboxes#1#2.{%
  \ify@stdtext\y@abcbox#1\else\y@mathabcbox#1\fi%
  \y@nelettertest #2.
  \ify@islastarg\unskip%
   \ify@stdtext\y@abcbox{#2}\else\y@mathabcbox{#2}\fi%
  \else\y@abcboxes#2.\fi}
 \newdimen\y@full@b@xdim
 \newcount\y@m@veright@cnt
\ify@enable@skew
 \def\y@get@m@veright@cnt#1#2.{%
   \if :#1 \advance\y@m@veright@cnt by 1\y@get@m@veright@cnt#2.\fi}
 \let\y@setdim@=\y@setdim
 \def\y@setdim{%
   \y@setdim@ \y@full@b@xdim=\y@b@xdim
   \advance\y@full@b@xdim by 1\y@linethick}
 \def\y@m@veright@ifskew#1{
   \y@m@veright@cnt=0 \y@get@m@veright@cnt#1.
   \moveright \y@m@veright@cnt\y@full@b@xdim}
\else
 \def\y@m@veright@ifskew#1{}
\fi
\def\y@nelineabcboxes#1{%
  \y@nelettertest #1.
  \ify@islastarg
   \y@m@veright@ifskew{#1}
    \vbox{
      \hrule height\y@linethick%
      \hbox{\ify@stdtext\y@abcbox#1\else\y@mathabcbox#1\fi\y@vr}
      \hrule height\y@linethick}\vskip-\y@linethick
  \else
   \y@m@veright@ifskew{#1}
    \vbox{
      \hrule height\y@linethick%
      \hbox{\y@abcboxes #1.\y@vr}%
      \hrule height\y@linethick}\vskip-\y@linethick
  \fi}
\def\young(#1){\begingroup\y@filledtrue
  \hskip\y@interspace\y@typeset\y@buildfilled{#1}%
  \hskip\y@interspace\endgroup}
\def\y@buildfilled#1{%
  \y@lastargtest#1,
  \ify@islastarg\y@nelineabcboxes{#1}%
  \else\y@ungabc(#1)\fi}
\def\y@ungabc(#1,#2){%
  \y@nelineabcboxes{#1}%
  \y@lastargtest#2,
  \ify@islastarg\y@nelineabcboxes{#2}%
  \else\y@ungabc(#2)%
  \fi}
\YoungRestoreAt
 

\input epsf.tex

\def\so{{\frak so}}
\def\SO{{\rm SO}}
\def\Spin{{\rm Spin}}
\def\NSNS{{\rm NS\hbox{--}NS}}
\def\RR{{\rm R\hbox{--}R}}
\def\symtwo{{\rm Sym}^2}
\def\mathsf#1{{\rm #1}}\def\SUS{{\rm S}}
\def\arxiv#1{\href{https://arxiv.org/abs/#1}{{\tt #1}}}
\def\cdelta{{\widehat\delta}}
\def\irrep#1{{\bf#1}}

\title Massive amplitude relations in type IIB superstring theory

\author Carlos R. Mafra\email{{}}{c.r.mafra@soton.ac.uk}

\address
Mathematical Sciences and STAG Research Centre, University of Southampton,
Highfield, Southampton, SO17 1BJ, UK

\abstract
We derive new relations between the tree-level and
one-loop kinematic factors of four-point amplitudes
involving one first-massive-level state and three
massless states of type IIB superstring theory.
We show that the polarization dependence of previously
observed amplitude relations is a consequence of the
charge content of the external states and the charge
dependence of the amplitude relations. We determine
the charge content of the complete first-massive
bosonic spectrum and explain the orthogonality of
the massive polarizations selected by the original
amplitude relation.
The supersymmetry Ward identities imply that the ratio
of the appropriately dressed tree-level and one-loop
kinematic factors depends only on the total charge
and the Mandelstam invariants. We determine this ratio
in the charged sector and use the charge assignments
to derive new identities involving both NS--NS and
R--R polarizations. We construct compact covariant expressions for
all irreducible massive R--R polarizations and establish nonvanishing
examples of the amplitude identities by explicit component calculations.

\Date{December 2026}

\lref\GreenVanhoveFour{
M.~B.~Green and P.~Vanhove,
``The low energy expansion of the one-loop type II superstring amplitude,''
Phys. Rev. D {\bf61}, 104011 (2000),
\arxiv{hep-th/9910056}.
}

\lref\MasslessFourFactors{
C.~R.~Mafra,
``Pure spinor superspace identities for massless four-point kinematic factors,''
JHEP {\bf04} (2008) 093,
\arxiv{0801.0580}.
}

\lref\BerkovitsChandiaMassive{
N.~Berkovits and O.~Chandia,
``Massive superstring vertex operator in $D=10$ superspace,''
JHEP {\bf08} (2002) 040,
\arxiv{hep-th/0204121}.
}

\lref\ICTP{
	N.~Berkovits,
	``ICTP lectures on covariant quantization of the superstring,''
	ICTP Lect. Notes Ser. {\bf 13}, 57--107 (2003)
	[\arXiv:hep-th/0209059].
}

\lref\CKVeom{
	S.~Chakrabarti, S.~P.~Kashyap and M.~Verma,
	``Theta expansion of first massive vertex operator in pure spinor,''
	JHEP {\bf 01}, 019 (2018)
	[\arXiv:1706.01196 [hep-th]].
}

\lref\MinahanShort{
J.~A.~Minahan,
``Holographic three-point functions for short operators,''
JHEP {\bf07} (2012) 187,
\arxiv{1206.3129}.
}

\lref\BargheerMinahanPereira{
T.~Bargheer, J.~A.~Minahan and R.~Pereira,
``Computing three-point functions for short operators,''
JHEP {\bf03} (2014) 096,
\arxiv{1311.7461}.
}

\lref\hansenI{
	M.S.~Costa, T.~Hansen, J.~Penedones and E.~Trevisani,
	``Projectors and seed conformal blocks for traceless mixed-symmetry tensors,''
	JHEP \textbf{07}, 018 (2016)
	[\arXiv:1603.05551 [hep-th]].
}
\lref\hansenII{
	M.S.~Costa and T.~Hansen,
	``Conformal correlators of mixed-symmetry tensors,''
	JHEP \textbf{02}, 151 (2015)
	[\arXiv:1411.7351 [hep-th]].
}

\lref\Samelson{
	H.~Samelson,
	{\it Notes on Lie Algebras},
	2nd edition, Universitext, Springer-Verlag,
	New York (1990).
}

\lref\Katz{
	M.G.~Katz and S. Shnider,
	``Cayley form, comass, and triality isomorphisms,''
	Israel Journal of Mathematics {\bf 178.1}, 187--208 (2010).
	[\arXiv:0801.0283 [math.DG]].
}

\lref\SchwarzWest{
	J.~H.~Schwarz and P.~C.~West,
	``Symmetries and transformations of chiral $N=2$, $D=10$ supergravity,''
	Phys. Lett. B {\bf 126}, 301--304 (1983).
}
\lref\SchwarzCovariant{
	J.H.~Schwarz,
	``Covariant Field Equations of Chiral N=2 D=10 Supergravity,''
	Nucl. Phys. B \textbf{226}, 269 (1983)
}
\lref\GreenInter{
	M.B.~Green,
	``Interconnections between type II superstrings, M theory and N=4 supersymmetric Yang-Mills,''
	Lect. Notes Phys. \textbf{525}, 22 (1999)
	[arXiv:hep-th/9903124 [hep-th]].
}

\lref\BarStrohmaier{
	C.~B\"ar and A.~Strohmaier,
	``An index theorem for Lorentzian manifolds with compact
	spacelike Cauchy boundary,''
	Amer.\ J.\ Math.\ {\bf 141} (2019) 1421--1455,
	[arxiv:1506.00959 [math.DG]].
}

\lref\psf{
	N.~Berkovits,
	``Super-Poincar\'e covariant quantization of the superstring,''
	JHEP {\bf 04}, 018 (2000)
	[\arXiv:hep-th/0001035].
}
\lref\dhokerfiveI{
	E.~D'Hoker, C.~R.~Mafra, B.~Pioline and O.~Schlotterer,
	``Two-loop superstring five-point amplitudes. Part I. Construction via chiral splitting and pure spinors,''
	JHEP {\bf 08}, 135 (2020)
	[\arXiv:2006.05270 [hep-th]].
}

\lref\dhokerfiveII{
	E.~D'Hoker, C.~R.~Mafra, B.~Pioline and O.~Schlotterer,
	``Two-loop superstring five-point amplitudes. Part II. Low energy expansion and S-duality,''
	JHEP {\bf 02}, 139 (2021)
	[\arXiv:2008.08687 [hep-th]].
}

\lref\motivic{
	O.~Schlotterer and S.~Stieberger,
  	``Motivic Multiple Zeta Values and Superstring Amplitudes,''
	J.\ Phys.\ A {\bf 46}, 475401 (2013).
	[arXiv:1205.1516].
}

\lref\GreenGutperleKwon{
M.~B.~Green, M.~Gutperle and H.~h.~Kwon,
``Sixteen-fermion and related terms in M-theory on $T^2$,''
Phys.\ Lett.\ B {\bf 421} (1998) 149--161,
\arxiv{hep-th/9710151}.
}

\lref\GreenSethi{
M.~B.~Green and S.~Sethi,
``Supersymmetry constraints on type IIB supergravity,''
Phys.\ Rev.\ D {\bf 59} (1999) 046006,
\arxiv{hep-th/9808061}.
}

\lref\BoelsOConnell{
R.~H.~Boels and D.~O'Connell,
``Simple superamplitudes in higher dimensions,''
JHEP {\bf06} (2012) 163,
\arxiv{1201.2653}.
}

\lref\BoelsMassive{
R.~H.~Boels,
``Three particle superstring amplitudes with massive legs,''
JHEP {\bf06} (2012) 026,
\arxiv{1201.2655}.
}

\lref\WangYin{
Y.~Wang and X.~Yin,
``Constraining higher derivative supergravity with
scattering amplitudes,''
Phys.\ Rev.\ D {\bf92} (2015) 041701,
\arxiv{1502.03810}.
}

\lref\GreenWen{
	M.~B.~Green and C.~Wen,
	``Modular forms and $SL(2,{\bf Z})$-covariance of type IIB superstring theory,''
	JHEP {\bf06} (2019) 087,
	\arxiv{1904.13394}.
}

\lref\ElvangFreedmanKiermaier{
H.~Elvang, D.~Z.~Freedman and M.~Kiermaier,
``Solution to the Ward Identities for Superamplitudes,''
JHEP {\bf10} (2010) 103,
\arxiv{0911.3169}.
}

\lref\Karigiannis{
S.~Karigiannis,
``Deformations of $G_2$ and Spin(7) Structures,''
Canad.\ J.\ Math.\ {\bf57} (2005) 1012--1055,
\arxiv{math/0301218}.
}

\lref\GarnirMandelstam{
C.R.~Mafra, work in preparation.
}

\lref\massweb{
\href{https://www.southampton.ac.uk/\string~crm1n16/massive.html}{{\tt https://www.southampton.ac.uk/\char126 crm1n16/massive.html}}
}

\lref\GoodmanWallach{
R.~Goodman and N.~R.~Wallach,
{\it Symmetry, Representations, and Invariants},
Graduate Texts in Mathematics {\bf255},
Springer (2009).
}

\lref\Axler{
	S.~Axler,
	``Linear Algebra Done Right,''
	4th edition, Springer (2024).
}

\lref\SchwarzReview{
J.~H.~Schwarz,
``Superstring theory,''
Phys.\ Rept.\ {\bf 89}, 223--322 (1982).
}

\lref\PolchinskiI{
J.~Polchinski,
``String Theory,'' Vol.~I:
An Introduction to the Bosonic String,
Cambridge University Press (1998).
}

\lref\Polchinski{
J.~Polchinski,
``String Theory,'' Vols.~I and II,
Cambridge University Press (1998).
}
\lref\Zwiebach{
B.~Zwiebach,
``A First Course in String Theory,''
2nd edition, Cambridge University Press (2009).
}
\lref\AngelantonjFlorakisParity{
C.~Angelantonj and I.~Florakis,
``A Lightning Introduction to String Theory,''
Handbook of Quantum Gravity, Springer (2023),
[\arXiv:2406.09508].
}
\lref\WeinbergSUSY{
S.~Weinberg,
``The Quantum Theory of Fields,''
Vol.~III: Supersymmetry,
Cambridge University Press (2000).
}
\lref\GreenMafraSchlotterer{
M. B. Green, C. R. Mafra and O. Schlotterer,
{\it Multiparticle one-loop amplitudes and S-duality in closed superstring
 theory}, [\arXiv:1307.3534 [hep-th]].
}
\lref\fivetwoloop{
	H.~Gomez, C.R.~Mafra and O.~Schlotterer,
	``Two-loop superstring five-point amplitude and $S$-duality,''
	Phys. Rev. D \textbf{93}, no.4, 045030 (2016)
	[arXiv:1504.02759 [hep-th]].
}
\lref\FORM{
	J.A.M.~Vermaseren,
	``New features of FORM,''
	arXiv:math-ph/0010025.
\semi
	M.~Tentyukov and J.A.M.~Vermaseren,
	``The multithreaded version of FORM,''
	arXiv:hep-ph/0702279.
}
\lref\AldayMaldacena{
L.F.~Alday and J.~Maldacena,
``Gluon scattering amplitudes at strong coupling,''
JHEP {\bf06}, 064 (2007), [\arXiv:0705.0303 [hep-th]].
}
\lref\massiveoneloop{
	C.R. Mafra, ``The massive one-loop four-point string amplitude
	 in pure spinor superspace,''
 	JHEP {\bf03}, 145 (2026),
 	[\arXiv:2508.09930 [hep-th]].
}
\lref\CardallSpatialEpsilon{
C. Y. Cardall, {\it A unified perspective on Poincar\'e and Galilei
relativity: I. Special relativity}, Symmetry {\bf16}, 214 (2024),
[\arXiv:2308.13529].
}
\lref\DuboisVioletteHenneaux{
M. Dubois-Violette and M. Henneaux,
{\it Tensor fields of mixed Young symmetry type and $N$-complexes},
Commun. Math. Phys. {\bf226}, 393--418 (2002),
[\arXiv:math/0110088 [math.QA]].
}
\lref\massivecohomology{
C. R. Mafra, {\it Towards massive field-theory amplitudes from the
 cohomology of pure spinor superspace}, [\arXiv:2407.11849 [hep-th]].
}
\lref\CKVamp{
S. Chakrabarti, S. P. Kashyap and M. Verma,
 {\it Amplitudes involving massive states using pure spinor formalism},
 [\arXiv:1808.08735 [hep-th]].
}
\lref\BBMScharges{
N. Beisert, M. Bianchi, J. F. Morales and H. Samtleben,
 {\it On the spectrum of AdS/CFT beyond supergravity},
 JHEP {\bf0402}, 001 (2004), [\arXiv:hep-th/0310292].
}

\lref\BoelsII{
	R.H.~Boels,
	{\it Maximal R-symmetry violating amplitudes in type IIB superstring
 	theory}, Phys. Rev. Lett. {\bf109}, 081602 (2012),
 	[\arXiv:1204.4208 [hep-th]].
}

\lref\MolevGT{
	A. I. Molev, {\it Gelfand--Tsetlin bases for classical Lie algebras},
 	Handbook of Algebra {\bf4}, 109--170 (2006),
 	[\arXiv:math/0211289].
}

\lref\HuangMafraMassTwo{
	C. Huang and C.R. Mafra, ``A spectrum-first construction of the
 	second massive open-string vertex in the pure spinor formalism'',
	[\arXiv:2611.37702 [hep-th]].
}

\lref\CompanionCharge{
	C.R.~Mafra,
	``Type IIB charge operators on pure spinor BRST cohomology,''
	\arxiv{2612.33514}.
}

\lref\LiE{
	M.A.A. van Leeuwen, A.M. Cohen and B. Lisser,
	``LiE, A Package for Lie Group Computations'', Computer Algebra Nederland, Amsterdam, ISBN 90-74116-02-7, 1992
	\semi
	{\tt http://wwwmathlabo.univ-poitiers.fr/\~{}maavl/LiE/}
}

\listtoc
\writetoc

\expandafter\def\csname secn@m\endcsname{0}
\newnewsec\introsec Introduction

In the computation of the one-loop four-point amplitude
involving one first-massive-level state and three massless
states using the pure spinor formalism \psf, it was observed
in \massiveoneloop\ that the validity of a relation between
the tree-level and one-loop kinematic factors of type IIB
superstring theory depends on the choice of external
polarizations. In particular, when an irreducible representation
of the massive little group occurs more than once, the amplitude
relation selected particular linear combinations of its embeddings.
The purpose of this article is to explain these observations
and to derive a generalization of the amplitude relation valid
for arbitrary external polarizations. As we shall see, the
$U(1)$ charge of the external states provides a unifying
description of these relations and singles out a natural
orthogonal basis of massive polarizations.

\paragraph{Conventions} Repeated spacetime vector indices appearing twice
in a monomial are summed with the spacetime metric understood, irrespective
of their position.
Furthermore, $s_{ij}=k_i\cdot k_j$,
and $k_1^2{=}-1/\ap{=}-M^2$. The other
three momenta satisfy $k_i^2{=}0$ for $i=2,3,4$. All polarization tensors carrying massive little-group
indices are transverse to $k_1$ and traceless, with the appropriate Young
symmetries. Tildes distinguish the right-moving open-string factors.

\newsubsec\motsec Motivation

In the massless five-point one-loop amplitude of type IIB superstring
theory, the contraction of the vector kinematic factors of the left- and
right-moving sectors can be expressed in terms of a bilinear of Yang--Mills
tree amplitudes \GreenMafraSchlotterer. The coefficient of this bilinear depends
on the total $U(1)$ charge $q$ of the external states. In the notation and
normalization of eq.~(3.35) of \GreenMafraSchlotterer, one has
\eqn\masslessrel{
\langle C^m_{1,2,3,4,5}\widetilde C^m_{1,2,3,4,5}\rangle
= (A_{\rm YM})^t S_0 M_3\widetilde A_{\rm YM}
\cases{1,&$q=0$;\cr -1/3,&$q=\pm2$.\cr}
}
Here $A_{\rm YM}$ and $\widetilde A_{\rm YM}$ are vectors of color-ordered
Yang--Mills tree amplitudes and $S_0$ and $M_3$ are matrices depending only
on the Mandelstam invariants \motivic. In particular, the same bilinear describes
both the $U(1)$-conserving and the $U(1)$-violating sectors, with a relative
coefficient of $-1/3$.
The distinction between the two charge sectors
is also relevant to the $S$-duality
\refs{\GreenGutperleKwon,\GreenSethi,\GreenWen}
properties of the massless amplitudes
\refs{\GreenMafraSchlotterer,\fivetwoloop,\dhokerfiveI,\dhokerfiveII}.

A related observation was made in the computation of the one-loop
four-point amplitude involving a first-massive-level state in the pure
spinor formalism \massiveoneloop. Denoting the massive state by leg 1, it was
found that for certain choices of external states in type IIB the
following identity holds:
\eqn\oldrel{
s_{12}s_{13}s_{14}\langle C^m_{1|2,3,4}\rangle\langle\widetilde C^m_{1|2,3,4}\rangle
=4s_{23}^2s_{24}^2s_{34}^2\cK^{\rm tree}_{1|2,3,4}
 \widetilde\cK^{\rm tree}_{1|2,3,4}.
}
We use the notation and normalization of eq.~(5.4) of \massiveoneloop,
with $s_{ij}=k_i\cdot k_j$. The brackets denote pure spinor superspace zero-mode
correlators \psf.
For four gravitons the same kinematic factor appears at tree level
and one loop (see e.g. equations (1.1) and (1.6) of \GreenVanhoveFour).
The corresponding pure spinor superspace identities hold for the
entire massless multiplet \MasslessFourFactors.
With one massive leg, however, the validity of \oldrel\ depends on
the choice of both massive and massless polarizations. Denote the massive closed-string polarization by $g$
and the massless graviton, real dilaton and NS--NS two-form by $h$,
$\phi$ and $b$, respectively. For example, \oldrel\ was found to hold
for $gh^3$ with a massive polarization in the ${\bf450}$ of the
little group $\SO(9)$, and for $gh^2\phi$ with a massive polarization
in the ${\bf126}$. Thus the massless external polarizations determine
which massive polarizations can satisfy the relation.

A further subtlety addressed in this paper is that the little-group representation of the
massive state does not always suffice to specify its polarization:
when the same irreducible representation occurs more than once,
\oldrel\ can select a particular linear combination of its embeddings.
Why does the relation depend on the massive and massless polarizations?
Is there a universal relation encompassing all external polarizations?
To formulate these questions more precisely, we first describe the
massive polarization space.

\newsubsec\wpsec Worldsheet parity and the massive polarization space

Let $g_{mn}$ and $b_{mnp}$ denote the first-massive open-string spin-two
and three-form polarizations. Their common bosonic state
space is $B={\bf44}\oplus{\bf84}$, and the fermionic polarization
space is $F={\bf128}_{[1001]}$ \BerkovitsChandiaMassive.
The closed-string NS--NS and R--R
polarizations belong to $B\otimes B$ and $F\otimes F$. The two factors in a product
such as $g\otimes\tilde b$ refer to the constituents of a single
closed-string state, not to different external particles. We use
$gg$, $gb$, $bg$ and $bb$ as abbreviations for the four ordered parent
sectors.

Worldsheet parity $\Omega$ interchanges the left- and right-moving
sectors of the closed string (see section 2.5 of \SchwarzReview\ and
sections 1.4 and 6.5 of \PolchinskiI). It is convenient to distinguish
the exchange operator $\mathsf P$ from worldsheet parity
$\Omega$, whose actions are given by
\eqnn\wsparity
$$\eqalignno{
 \mathsf P(u\otimes\tilde v)&=v\otimes\tilde u,
 &\wsparity\cr
 \Omega(u\otimes\tilde v)&=(-1)^{|u||v|}
 v\otimes\tilde u,\cr
}$$
where $|u|$ and $|v|$ denote the spacetime fermion parity
of the open-string states. Both operators square to the
identity. In particular, $\Omega=\mathsf P$ on the
NS--NS sector and $\Omega=-\mathsf P$ on the R--R sector.

Resolving the two polarization spaces into the eigenspaces
of $\mathsf P$ with eigenvalues $+1$ and $-1$,
we obtain
\eqnn\symdec
$$\eqalignno{
 B\otimes B&=B_{\rm s}\oplus B_{\rm a},\qquad
 B_{\rm s}={\rm Sym}^2 B,\quad
 B_{\rm a}={\rm Alt}^2 B,&\symdec\cr
 F\otimes F&={\cal F}_{\rm s}\oplus{\cal F}_{\rm a},\qquad
 {\cal F}_{\rm s}={\rm Sym}^2 F,\quad
 {\cal F}_{\rm a}={\rm Alt}^2 F.\cr
}$$
Throughout this article the subscripts ${\rm s}$ and
${\rm a}$ refer to the symmetry under $\mathsf P$ (the upright P,
not the Mandelstam product $P$ introduced below).
The worldsheet-parity eigenspaces of the complete
bosonic polarization space are therefore
\eqnn\bosonicparityspaces
$$\eqalignno{
 {\cal H}_B^{(+)}&=B_{\rm s}\oplus{\cal F}_{\rm a},
 &\bosonicparityspaces\cr
 {\cal H}_B^{(-)}&=B_{\rm a}\oplus{\cal F}_{\rm s}.\cr
}$$
In the NS--NS sector,
the individual tensor products decompose as \LiE
\eqnn\tpirreps
$$\eqalignno{
{\bf44}\otimes{\bf84}&={\bf84}\oplus{\bf231}\oplus{\bf924}\oplus{\bf2457},
&\tpirreps\cr
{\bf44}\otimes{\bf44}&={\bf1}\oplus{\bf36}\oplus{\bf44}\oplus{\bf450}
 \oplus{\bf495}\oplus{\bf910},\cr
{\bf84}\otimes{\bf84}&={\bf1}\oplus{\bf36}\oplus{\bf44}\oplus{\bf84}
 \oplus{\bf126}\oplus{\bf495}\oplus{\bf594}\cr
&\quad\oplus{\bf924}\oplus{\bf1980}\oplus{\bf2772}.\cr}$$
Resolving these products according to their eigenvalues under $\mathsf P$
gives \LiE
\eqnn\exchangesectors
$$\eqalignno{
 B_{\rm s}&=2({\bf1})\oplus2({\bf44})\oplus{\bf84}\oplus{\bf126}
 \oplus{\bf231}\oplus{\bf450}&\exchangesectors\cr
 &\quad\oplus2({\bf495})\oplus2({\bf924})\oplus{\bf1980}\oplus{\bf2457},\cr
 B_{\rm a}&=2({\bf36})\oplus2({\bf84})\oplus{\bf231}\oplus{\bf594}
 \oplus{\bf910}\oplus{\bf924}\oplus{\bf2457}\oplus{\bf2772}.\cr}$$
Their dimensions are $128\cdot129/2=8256$ and $128\cdot127/2=8128$,
respectively.
Notice that four representations occur twice in $B_{\rm s}$,
${\bf1},{\bf44},{\bf495},{\bf924}$, and two in $B_{\rm a}$,
${\bf36},{\bf84}$. The repeated ${\bf1},{\bf36},{\bf44},{\bf495}$
arise from $gg$ and $bb$, whereas the repeated ${\bf84}$ and
${\bf924}$ arise from the appropriate mixed sector and $bb$.

\paragraph{The implication for scattering amplitudes}
Why is it useful to resolve coefficient-exchange symmetry before
computing amplitudes? In type IIB, the two chiral kinematic factors
have identical functional dependence on the polarizations.
The product of the tree factors and the contraction of the vector
factors in \oldrel\ are separately invariant under simultaneous
coefficient exchange on {\it all} external legs: the left and right
factors are simply interchanged. For bosonic closed-string external
states, let $r$ denote the number of R--R legs. The corresponding
open-string factors vanish for odd $r$ by spacetime fermion parity.
Moreover, applying $\Omega$ on all legs differs from applying
$\mathsf P$ on all legs by $(-1)^r$, which is $+1$ for these
nonvanishing configurations. Thus both simultaneous exchanges
are symmetries of the bosonic kinematic factors.
In particular, let ${\cal A}(X_1,X_2,X_3,X_4)$ denote either kinematic
tensor and suppose $\mathsf P X_i=\sigma_i X_i$, with $\sigma_i=\pm1$.
Then
\eqn\lrselection{
 {\cal A}(X_1,X_2,X_3,X_4)=
 {\cal A}(\mathsf P X_1,\mathsf P X_2,
          \mathsf P X_3,\mathsf P X_4)=
 \sigma_1\sigma_2\sigma_3\sigma_4 {\cal A}(X_1,X_2,X_3,X_4).
}
If $\sigma_1\sigma_2\sigma_3\sigma_4=-1$ both kinematic factors
vanish. This selection rule uses the eigenvalues of $\mathsf P$,
not the individual worldsheet-parity eigenvalues of R--R states.

Recall that the massless graviton and dilaton are symmetric under
$\mathsf P$, whereas the NS--NS two-form $b$ is antisymmetric.
Therefore the ten possible types of massless NS--NS external
polarizations may be grouped according to the two exchange sectors
of \exchangesectors,
\eqn\lrchanneltable{\vcenter{\halign{\strut\hfil#\hfil\quad&
 \hfil#\hfil\quad&\hfil#\hfil\cr
 Massless states&$B_{\rm s}$&$B_{\rm a}$\cr
 \noalign{\hrule\smallskip}
 $h^3,\ h^2\phi,\ h\phi^2,\ \phi^3$&Allowed&Zero\cr
 $h^2b,\ h\phi b,\ \phi^2b$&Zero&Allowed\cr
 $hb^2,\ \phi b^2$&Allowed&Zero\cr
 $b^3$&Zero&Allowed\cr}}}
Here ``Allowed'' means only that coefficient exchange does not require
the amplitude to vanish.
Amplitudes with an odd number of
massless two-forms probe $B_{\rm a}$. We shall see that charge gives
further selection rules within each of these spaces.

\paragraph{Exchange symmetry of the mixed embeddings} In the earlier analysis of the mixed parent products in
\massiveoneloop, the two coefficient-exchange sectors were not treated
independently. In particular, the equality of the two mixed products
in (B.20) of \massiveoneloop\ restricted the ${\bf2457}$ to its symmetric copy, leaving
its antisymmetric copy unexplored. While the symmetric copy is
appropriate for amplitudes with three gravitons, an odd number of
massless NS--NS two-forms probes the antisymmetric sector. In the
present work we retain both coefficient-exchange sectors and give their
polarization embeddings in appendix~\embedapp. We examine the
antisymmetric ${\bf2457}$
in section~\selectionsec.

Using the Garnir identities of the corresponding Young
tableau, one can show that the embedding of the
${\bf2772}$ given in \massiveoneloop\ is antisymmetric
under $\mathsf P$ (see \GarnirMandelstam).

\newsubsec\polselectsec Irreducible polarizations and amplitude-selected directions

We denote an {\it irreducible closed-string polarization tensor} in the
representation $\bf R$ by $g^{(R)}$, where the superscript in parentheses
specifies the dimension of the representation (as for the irreducible
superfields at the second massive level in \HuangMafraMassTwo). Thus
$g^{(1)}$ is a scalar, $g^{(44)}_{mn}$ is a symmetric traceless tensor $\yng(2)$,
$g^{(495)}_{mn,pq}$ has traceless Riemann symmetries $\yng(2,2)$, and
$g^{(924)}_{mnpq;r}$ is a traceless hook tensor $\yng(2,1,1,1)$. These closed-string
polarizations should not be confused with the open-string polarizations
$g_{mn}$ and $b_{mnp}$.

For the repeated representations in $B_{\rm s}$, let
$U_R(g^{(R)})$ and $V_R(g^{(R)})$ denote the two embeddings of the
same irreducible tensor into the closed-string polarization space.
In the singlet, ${\bf44}$ and ${\bf495}$ spaces these maps embed the
target into the $gg$ and $bb$ sectors, respectively; for the ${\bf924}$
they embed it into the exchange-symmetric mixed sector and into $bb$.
The definitions of the maps are collected in appendix~\embedapp.
Their dimensionful normalization factors and phases are included in
the maps themselves.

When an irreducible representation $R$ occurs twice
in a given coefficient-exchange sector, the two copies span
a subspace isomorphic to
\eqn\multiplicityspace{
 R\oplus R\simeq R\otimes{\bf C}^2.
}
The little group acts on the first factor, while the
second factor distinguishes the two copies of $R$
and is called the {\it multiplicity space} (see
section 4.2.1 of \GoodmanWallach).
The embeddings $U_R$ and $V_R$ provide a basis of
this two-dimensional space, so that a linear
combination $xU_R+yV_R$ specifies a direction in
the multiplicity space.

\paragraph{Amplitude-selected direction}
A direction in a multiplicity space is called {\it amplitude-selected} if
it is singled out by requiring the validity of \oldrel\ for a
specified configuration $X$ of external states, i.e.
\eqn\oldrelX{
s_{12}s_{13}s_{14}\langle C^m_{1|2,3,4}\rangle\langle\widetilde C^m_{1|2,3,4}\rangle\Big|_X
=4s_{23}^2s_{24}^2s_{34}^2\cK^{\rm tree}_{1|2,3,4}
 \widetilde\cK^{\rm tree}_{1|2,3,4}\Big|_X.
}
For the cases considered here, $X=g u_2u_3u_4$, where $g$ is a
massive polarization and $u_2,u_3,u_4$ are massless polarizations
of type IIB superstring theory.
For $R=44,495,924$ the two parent embeddings occur with a
relative dimensionless coefficient $z_R^{(i)}$ determined by amplitude
selection; $i=1$ refers to $gh^3$ and $i=2$ to $gh^2\phi$.

Let us first illustrate amplitude selection explicitly in the
three-graviton channel. Denote by $\Pi^{mn}_{pq}$ and $\Pi^{mnp}_{abc}$ the
symmetric traceless and unit-weight three-form projectors in the space
transverse to the massive momentum, defined in \littleprojectors.
We denote by $\mathsf g_{ij}$ and $\mathsf b_{ijk}$ the elementary
physical open-string polarizations with components
\eqn\elementarypols{(\mathsf g_{ij})_{mn}=\Pi^{mn}_{ij},\qquad
 (\mathsf b_{ijk})_{mnp}=\Pi^{mnp}_{ijk}.}
These projected tensors span their respective polarization spaces;
they need not be independent or orthonormal. The corresponding
right-moving polarizations carry a tilde. For example,
$(\mathsf g_{11})_{mn}=\delta_{m1}\delta_{n1}-\delta_{mn}/9$ in the
rest frame. We use tensor products of these physical polarizations
to define the embeddings. Their components are the polarization
substitutions used in the amplitude calculations.

For the ${\bf44}$, it was found in \massiveoneloop\ that requiring \oldrel\ to be satisfied for $gh^3$ selects
$z_{44}^{(1)}=13/2$. In the conventions of appendix~\embedapp,
the corresponding state is
\eqn\gtwolc{
 v_{44}^{(1)}=g^{(44)}_{uv}\,\mathsf g_{au}\otimes
 \widetilde{\mathsf g}_{av}
 +{13\ap\over2}g^{(44)}_{uv}\,\mathsf b_{abu}\otimes
 \widetilde{\mathsf b}_{abv}.
}
Its two terms are the $gg$ and $bb$ embeddings of the same
irreducible target, with relative coefficient $13/2$.
Similarly, for the ${\bf495}$ it was found \massiveoneloop
\eqn\gztlc{
 v_{495}^{(1)}=2g^{(495)}_{ac,db}\,\mathsf g_{ab}\otimes
 \widetilde{\mathsf g}_{cd}
-{27\ap\over5}g^{(495)}_{uv,xy}\,\mathsf b_{auv}\otimes
\widetilde{\mathsf b}_{axy}.
}
For the ${\bf924}$ the second embedding uses a nine-dimensional epsilon
tensor, indicated but not constructed in Table~1 of \massiveoneloop.
After constructing it,
the $gh^3$ channel selects the state
\eqn\introhook{
 v_{924}^{(1)}=2g^{(924)}_{iklm;j}\big(\mathsf g_{ij}\otimes
 \widetilde{\mathsf b}_{klm}+\mathsf b_{klm}\otimes
 \widetilde{\mathsf g}_{ij}\big)
+5iM\ap H_{abcde;f}\,\mathsf b_{abc}\otimes
 \widetilde{\mathsf b}_{def},
}
where $H$ is the transverse Hodge dual defined in \hodgemap.
Denoting the two embeddings in each case by $U_R$ and $V_R$, including their dimensionful factors but not the relative
coefficient, we can now write these states in the concise form
\eqn\amplitudelines{v_R^{(i)}(g^{(R)})=
 U_R(g^{(R)})+z_R^{(i)}V_R(g^{(R)}),\qquad i=1,2.}
For $i=1$ the coefficients are $13/2,-27/5$ and $5$, for $\bf44$, $\bf495$ and $\bf924$ respectively.

Repeating the amplitude selection with other
massless external states gives the following values of $z_R$ in
\amplitudelines, obtained from component expansions of the expressions
of \massiveoneloop\ using FORM \FORM:
\smallskip
\eqn\results{\vcenter{\halign{
 \strut\hfil$#$\hfil\quad&
 \hfil$#$\hfil\quad&
 \hfil$#$\hfil\quad&
 \hfil$#$\hfil\cr
 \hbox{Channel}&{\bf44}&{\bf495}&{\bf924}\cr
 \noalign{\hrule\smallskip}
 gh^3&13/2&-27/5&5\cr
 gh^2\phi&-3/2&9&-3\cr
 gh\phi^2&13/2&-27/5&{\rm all}\cr
 g\phi^3&-3/2&{\rm all}&{\rm all}\cr}}}
\noindent
When a single number occurs in the table the solution
is unique in its multiplicity space, whereas ``all''
denotes the absence of a restriction on the relative
coefficient. At this stage, satisfying the relation does not distinguish
a nonzero amplitude from a common zero of both kinematic factors.
We shall see that this distinction is important in interpreting the table. The first two rows thus determine the
amplitude-selected coefficients $z_R^{(1)}$ and
$z_R^{(2)}$ in \amplitudelines. The two singlets $\bf1$
are not distinguished by the original relation in the $gh^3$
and $gh\phi^2$ channels, as explained in section~\scalarfuncsec.

The two-dimensionality of the multiplicity space in each of
these examples follows from the occurrence of the same
irreducible representation in different parent tensor
products, after resolving the coefficient-exchange sectors \exchangesectors.
Although the space admits infinitely many directions,
the amplitude relations in the channels considered above
select only two of them. We will show that these two
directions are precisely the eigendirections of the
charge-squared operator in the multiplicity space.
Their orthogonality with respect to the physical inner
product then follows from the self-adjointness of this
operator, while the charge content of the external
states explains which direction is selected by a given
scattering channel.

\newsubsec\summsec Summary of results

\paragraph{The charge operator}
Beisert et al.\ \BBMScharges\ suggested inferring the $U(1)$ charges
of massive string states from their decays into two supergravity
states. Here we determine these charges directly from the action
of the charge operator on the embeddings of the irreducible
$\so(9)$ representations, independently of the worldsheet formalism.
In \CompanionCharge\ we construct the charge operator from the
left- and right-moving spacetime supersymmetry charges and show
that it commutes with the BRST charge.
For massive momentum $k$ it is given by
\eqn\introq{
 q(k)={k^m\over2k^2}\gamma^{\a\b}_m
 \SUS^L_\alpha\otimes\SUS^R_\beta,
}
where $\SUS^L_\alpha$ and $\SUS^R_\beta$ are the spacetime
supersymmetry charges of the left- and right-moving sectors.
When $k^2=0$ we use the construction in \CompanionCharge.
The charge operator is self-adjoint with respect to the physical inner
product derived in section~\physinnersec. Its square preserves
the NS--NS and R--R sectors separately, and eigenstates of $q^2$
with distinct eigenvalues are orthogonal with respect to this inner
product, see~\figref\figmultiplicity.
On the bosonic polarization space the exchange operators of \wsparity\
obey
\eqnn\paritychargealgebra
$$\eqalignno{
 [\mathsf P,q]&=0,\qquad \{\Omega,q\}=0,&\paritychargealgebra\cr
 [\mathsf P,q^2]&=0,\qquad [\Omega,q^2]=0.\cr}$$
These identities are derived in section 2 of \CompanionCharge.
Thus $q$ preserves coefficient-exchange symmetry but reverses
worldsheet parity, whereas $q^2$ preserves both.

\ifig\figmultiplicity{
Schematic representation of the two-dimensional
multiplicity space for a repeated irreducible representation
within a fixed coefficient-exchange sector.
The charge-squared operator
$q^2$ selects two orthogonal eigendirections. The amplitudes
considered in this paper select precisely these same directions.
}{
\epsfxsize=0.60\hsize
\epsfbox{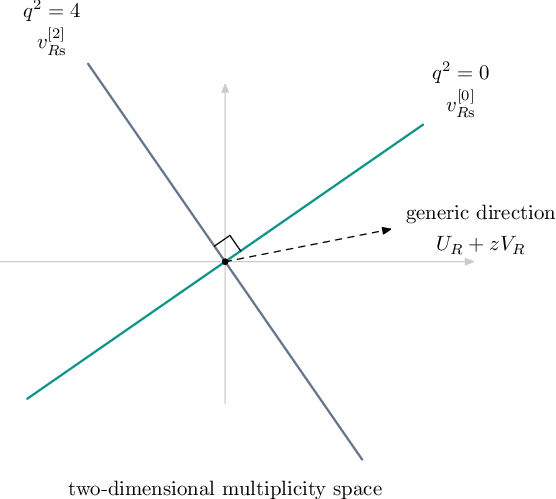}
}
Since the charge-squared operator commutes with the
little group and with $\mathsf P$, each of its blocks between two
equivalent irreducible representations is an intertwiner.
By Schur's lemma, each such intertwiner is proportional
to the identity on the irreducible representation $R$.
Consequently, on the space \multiplicityspace\ we have
\eqn\schuraction{
 \left.q^2\right|_{R\otimes{\bf C}^2}
 ={\bf1}_R\otimes M_R,
}
where $M_R$ is a two-by-two matrix acting on the
multiplicity space. Its entries are independent of
the polarization within the irreducible representation.
For example, although the two symmetric
copies of the ${\bf924}$ contain 1848 physical
polarizations, determining their charge eigenstates
requires diagonalizing only a two-dimensional
operator.

\paragraph{The massive charge spectrum} The massive charge operator can be applied to the two embeddings
without input from the scattering amplitudes. For the three exchange-symmetric
nonsinglet multiplicity spaces, diagonalizing its square reproduces
exactly the two directions in \amplitudelines\ selected by the first
two rows of \results. In section~\chargesec\ we extend this calculation
to both exchange sectors and obtain the complete NS--NS charge classification.
On the first-massive bosonic space the relation between
absolute charge $Q$ and coefficient exchange is particularly simple,
\eqn\discretecoefficientexchange{
 q^2v=Q^2v\qquad\Longrightarrow\qquad
 \mathsf P v=(-1)^Qv.
}
Indeed, the symmetric columns of \tabref\NSNStable\ and
\tabref\RRtable\ contain only $q^2=0,4,16$, and the antisymmetric
columns contain only $q^2=1,9$. This also follows from the
identity $\mathsf P=e^{i\pi q}$ derived in section 2 of
\CompanionCharge, since the two charges $\pm Q$ give the same
phase. On NS--NS states $\Omega=\mathsf P$, whereas on R--R
states $\Omega=-\mathsf P$.
We label the resulting NS--NS irreducible polarizations by
$v_{R{\rm s}}^{[Q]}$ and $v_{R{\rm a}}^{[Q]}$, where $R$ is the
little-group representation, ${\rm s}$ and ${\rm a}$ denote symmetric
and antisymmetric coefficient exchange, and $Q$ is the absolute
charge (so $q^2v_{R\epsilon}^{[Q]}=Q^2v_{R\epsilon}^{[Q]}$ for
$\epsilon={\rm s},{\rm a}$). The complete list of the 24 irreducible NS--NS copies is
\eqnn\introchannels
$$\eqalignno{
 &v_{1{\rm s}}^{[0]},\ v_{1{\rm s}}^{[4]},\ v_{44{\rm s}}^{[0]},\ v_{44{\rm s}}^{[2]},\ v_{84{\rm s}}^{[0]},\ v_{126{\rm s}}^{[2]},\ v_{231{\rm s}}^{[2]},&\introchannels\cr
 &v_{450{\rm s}}^{[0]},\ v_{495{\rm s}}^{[0]},\ v_{495{\rm s}}^{[2]},\ v_{924{\rm s}}^{[0]},\ v_{924{\rm s}}^{[2]},\ v_{1980{\rm s}}^{[0]},\ v_{2457{\rm s}}^{[0]},\cr
 &v_{36{\rm a}}^{[1]},\ v_{36{\rm a}}^{[3]},\ v_{84{\rm a}}^{[1]},\ v_{84{\rm a}}^{[3]},\ v_{231{\rm a}}^{[1]},\ v_{594{\rm a}}^{[1]},\cr
 &v_{910{\rm a}}^{[1]},\ v_{924{\rm a}}^{[1]},\ v_{2457{\rm a}}^{[1]},\ v_{2772{\rm a}}^{[1]}.\cr
}$$
We use the analogous notation $\rho_{R\epsilon}^{[Q]}$ for the R--R
polarizations, with the same meaning of $\epsilon={\rm s},{\rm a}$
as in \symdec. The complete list of the 22 irreducible
R--R copies is
\eqnn\introRRchannels
$$\eqalignno{
 &\rho_{1{\rm s}}^{[4]},\ \rho_{9{\rm s}}^{[0]},\ \rho_{44{\rm s}}^{[2]},\ \rho_{126{\rm s}}^{[0]},\ \rho_{126{\rm s}}^{[2]},\ \rho_{156{\rm s}}^{[0]},&\introRRchannels\cr
 &\rho_{231{\rm s}}^{[2]},\ \rho_{495{\rm s}}^{[2]},\ \rho_{594{\rm s}}^{[0]},\ \rho_{924{\rm s}}^{[2]},\ \rho_{1650{\rm s}}^{[0]},\ \rho_{3900{\rm s}}^{[0]},\cr
 &\rho_{36{\rm a}}^{[1]},\ \rho_{36{\rm a}}^{[3]},\ \rho_{84{\rm a}}^{[1]},\ \rho_{84{\rm a}}^{[3]},\ \rho_{231{\rm a}}^{[1]},\ \rho_{594{\rm a}}^{[1]},\cr
 &\rho_{910{\rm a}}^{[1]},\ \rho_{924{\rm a}}^{[1]},\ \rho_{2457{\rm a}}^{[1]},\ \rho_{2772{\rm a}}^{[1]}.\cr
}$$
The two spectra are summarized in \tabref\NSNStable\ and
\tabref\RRtable. In section~\rrpartnerapp\ we construct
the R--R charge partners. In appendix~\embedapp\ we give the
explicit NS--NS embeddings, compact expressions for all twenty-two
R--R polarizations, and explain how supersymmetry determines
the dimensions of the $q^2$ eigenspaces in the two sectors.

For $R=44,495,924$, the amplitude-selected directions $v_R^{(1)}$
and $v_R^{(2)}$ of \amplitudelines\ are identified with
$v_{R{\rm s}}^{[0]}$ and $v_{R{\rm s}}^{[2]}$.
The symmetric ${\bf84}$, ${\bf450}$, ${\bf1980}$ and ${\bf2457}$ are
neutral, whereas the symmetric ${\bf126}$ and ${\bf231}$ have absolute
charge two. These assignments follow from the charge operator alone.

\paragraph{Supersymmetry Ward identities} The charge spectrum of the
external states becomes predictive when combined with the Ward identities
satisfied separately by the tree-level and one-loop kinematic factors.
For the massless states the graviton has charge zero, the real dilaton
has charge content $\pm2$, and the NS--NS two-form has charge content
$\pm1$ (see \CompanionCharge). In section~\wardsec\ we show
that the Ward identities leave eight independent Grassmann variables
after factoring out the sixteen supercharge factors. At generic
four-point kinematics these variables transform in the spinor
representation of the common momentum stabilizer $\Spin(7)$.
The invariant exterior powers of this representation occur at degrees
zero, four and eight. Consequently there is precisely one scalar Ward
tensor in each of the total-charge sectors $0,\pm2$, and none in the
other sectors. Both kinematic factors must therefore be proportional
to the same tensor in each allowed sector. Their ratio depends on the
Mandelstam invariants but not on the external polarizations.
The left-moving fermion parity interchanges the two charged sectors
and implies equality of their ratios.

\paragraph{Charge-dependent relations} Define the following shorthands,
\eqnn\mandelstamproducts
\eqnn\defs
$$\eqalignno{
 P&=s_{12}s_{13}s_{14},\qquad
 S=s_{23}s_{24}s_{34},&\mandelstamproducts\cr
 \cL(X)&=P\langle C^m_{1|2,3,4}\rangle
    \langle\widetilde C^m_{1|2,3,4}\rangle\big|_X,&\defs\cr
 \cT(X)&=S^2\cK^{\rm tree}_{1|2,3,4}
 \widetilde\cK^{\rm tree}_{1|2,3,4}\big|_X.\cr
}$$
Here $X$ denotes the complete external state and both tensors are
multilinear in the external wavefunctions. The relation of
\massiveoneloop\ reads $\cL=4\cT$. We derive the following unified relation
from the Ward identities and the momentum polynomials determined below:
\eqn\master{S\cL(X)=4S\cT(X)+P\cT(q_{\rm tot}^2 X),\qquad
 q_{\rm tot}=\sum_{i=1}^4 q_i.}
Here $q_i=1\otimes\cdots\otimes q(k_i)\otimes\cdots\otimes1$ acts
on the $i$th closed-string state of $X=X_1\otimes X_2\otimes X_3\otimes X_4$,
not on the other external legs. We use juxtaposition as a shorthand
for this tensor product of external states in the channel labels.
In particular, projecting the external states onto total charge $q$,
\eqn\polyrel{
 P[\langle C^m_{1|2,3,4}\rangle\langle\widetilde C^m_{1|2,3,4}\rangle]_q
 =4[\cK^{\rm tree}_{1|2,3,4}\widetilde\cK^{\rm tree}_{1|2,3,4}]_q
 \cases{S^2,&$q=0$;\cr S(S+P),&$q=\pm2$.\cr}
}
The brackets with subscript $q$ denote projection of the complete
external closed-string states, not the charge of either chiral factor separately.
The two momentum polynomials require dynamical information. We fix them
with the pure spinor component expressions in
section~\scalarfuncsec.

\paragraph{Polarization selection rules} Amplitude selection is thus a
consequence of the charge content of the external states and the charge
dependence of the relations. In the $gh^3$ channel, massive states of
absolute charge zero and two contribute only to the neutral and charged
Ward sectors, respectively. In the $gh^2\phi$ channel the massive
states of absolute charge two contribute only to the neutral sector,
whereas those of absolute charge zero or four contribute only to the
charged sectors. In both examples the other massive charges give
common zeros. This explains the complementary directions in \results.
The charge assignments are consistent with the amplitude relations
observed in section 5.2 of \massiveoneloop.
Further zeros follow from the absence of a Lorentz-invariant contraction
or from the Grassmann structure of the Ward tensors. In
section~\twoformselectionsec\ we derive selection rules from
the Young diagrams of the massive polarizations. Of the 31 NS--NS
configurations selected exclusively by the charged sectors through
charge and coefficient-exchange counting, six are excluded by Lorentz
invariance and one by the additional restriction of the charged Ward
tensor. The remaining 24 have nonvanishing kinematic factors.

\paragraph{Component calculations} In section~\selectionsec\
we collect these 24 configurations, coupled NS--NS and R--R identities,
relations involving axions, and amplitudes with four R--R states.
We verify both coupled identities symbolically for seven
configurations with an even-charge massive state, and the two-axion
relations for all eight charge-one representations.
The charge assignments
determine the identities; the component calculations establish their
nonvanishing in the stated examples and provide independent checks of
the general derivation.

\newnewsec\physinnersec The physical inner product

As discussed in the introduction, the amplitude relations
select two distinguished directions in each of the
two-dimensional multiplicity spaces under consideration.
In this section we will show that these directions are
orthogonal with respect to the physical inner product.
It is important that the physical inner product is determined
independently of the amplitude relations.
To this end, we will use spacetime supersymmetry to determine
the relative normalization of the polarizations of the
first-massive open-string supermultiplet.

\newsubsec\openinnersec Supersymmetry and the open-string inner product

The two embeddings of one irreducible polarization are in orthogonal
parent sectors, but their squared norms are not equal. The physical
string-state metric induces an invariant Hermitian inner product on the
polarizations \refs{\Polchinski,\Zwiebach}.

A general bosonic polarization of the first-massive
open-string supermultiplet is denoted by $v=(g,b)$.
Since the ${\bf44}$ and ${\bf84}$ are inequivalent
irreducible representations of the massive little group,
they are orthogonal with respect to any invariant
Hermitian inner product by Schur's lemma
(see section 4.1.2 of \GoodmanWallach).
Furthermore, the restriction of the inner product to
each irreducible representation is unique up to an
overall normalization. Thus the most general
little-group-invariant Hermitian inner product is
\eqn\openmetricgeneral{
\langle(g,b),(g',b')\rangle=c_g g_{mn}^*g'_{mn}
+c_b b_{mnp}^*b'_{mnp},\qquad c_g,c_b>0.
}
The relative coefficient in \openmetricgeneral\ is determined by
spacetime supersymmetry. At fixed momentum, the covariant superspace
derivative $D_\a$ and the spacetime supersymmetry generator $S_\a$ acting on coefficient
superfields are, in the conventions of \CompanionCharge,
\eqn\normsusyder{
 D_\alpha=\partial_\alpha+{i\over2}k_m(\gamma_m\theta)_\alpha,\qquad
 \SUS_\alpha =\partial_\alpha-{i\over2}k_m(\gamma_m\theta)_\alpha,
}
where $\partial_\alpha$ is the left Grassmann derivative with respect to
$\theta^\alpha$. Their algebra is
\eqn\normsusyalg{
 \{D_\alpha,D_\beta\}=ik_m\gamma_{m\,\alpha\beta},\qquad
 \{\SUS_\alpha,\SUS_\beta\}=-ik_m\gamma_{m\,\alpha\beta},\qquad
 \{D_\alpha,\SUS_\beta\}=0.
}
Although the two operators are different, their action on the lowest
component of any superfield $\Phi$ agrees, since their difference is
proportional to $\theta$:
\eqn\normbottom{
 (\SUS_\alpha\Phi)|_{\theta=0}=(D_\alpha\Phi)|_{\theta=0}
 = (\partial_\alpha\Phi)|_{\theta=0}.}
Thus the superspace equations determine the component supersymmetry
transformations.

For a massive momentum the chiral bispinor $k_m\gamma^m_{\a\b}$
has rank sixteen. Indeed, the Clifford identity
$\gamma_{m\,\alpha\beta}\gamma_n^{\beta\delta}
+\gamma_{n\,\alpha\beta}\gamma_m^{\beta\delta}
=2\eta_{mn}\delta_\alpha{}^\delta$ gives
\eqn\normrank{
 (k_m\g^m_{\a\b})(k_n\gamma_n^{\beta\delta})
 =-M^2\delta_\alpha{}^\delta, \quad M\neq0.}
The inverse bispinor is $-k_m\gamma_m^{\alpha\beta}/M^2$.
As in appendix A of \CompanionCharge, we use a real
Majorana--Weyl basis with $\gamma^0_{\alpha\beta}=-\delta_{\alpha\beta}$
and $\gamma^{0\,\alpha\beta}=\delta^{\alpha\beta}$.
A positive-energy state at rest has
$k^m=(M,0,\ldots,0)$, i.e.\ $k^0=-k_0=M$.
Consequently, $k_m\gamma^m_{\alpha\beta}=M\delta_{\alpha\beta}$
and $k_m\gamma^{m\,\alpha\beta}=-M\delta^{\alpha\beta}$.
With the spinor index relabelled by $a=1,\ldots,16$,
the algebra and the physical adjoint of the supersymmetry
generators in section 2 of \CompanionCharge\ give
\eqnn\normrestsusy
$$\eqalignno{
 \{\SUS_a,\SUS_b\}&=-iM\delta_{ab},\qquad
 \SUS_a^\dagger=i\SUS_a,&\normrestsusy\cr
 \SUS_a^\dagger\SUS_a&=i\SUS_a^2={M\over2}
 \qquad(\hbox{no sum on }a).\cr}$$
It follows that the sum of the squared norms of the descendants
is fixed by the norm of the initial polarization,
\eqn\normdescendants{
 \sum_{a=1}^{16}\|\SUS_a v\|^2
 =\sum_{a=1}^{16}\langle v,\SUS_a^\dagger\SUS_a v\rangle
 =8M\|v\|^2.}
The descendants of the spin-two and three-form states both belong to the
same irreducible vector-spinor, whose invariant norm is unique up to a
common factor. We can thus determine $c_b/c_g$ from the lowest component
of the superspace equation for $H_{m\beta}$
\refs{\massiveoneloop,\CKVamp} (see also the superspace
relations in section 3 of \CKVeom\ in different conventions),
\eqn\dh{
 D_\alpha H_{m\beta}|=-{9\over2}g_{mn}\gamma_{n\,\alpha\beta}
 -{3i\over2}k_a b_{bcm}\gamma_{abc\,\alpha\beta}
 +{i\over4}k_a b_{bcd}\gamma_{mabcd\,\alpha\beta}.
}
Let $h_{m\alpha}=H_{m\alpha}|_{\theta=0}$ denote the fermionic
polarization, subject to $k_m h_{m\alpha}=0$ and
$\gamma_m^{\alpha\beta}h_{m\beta}=0$. In the rest-frame gamma-matrix basis
its physical inner product is
\eqn\fermionnormrest{
 \langle h,h'\rangle_{\rm open}
 =c_H\sum_{m=1}^{9}\sum_{\alpha=1}^{16}
 (h_{m\alpha})^*h'_{m\alpha},\qquad c_H>0.}
The expression \fermionnormrest\ is invariant under the
massive little group but is not manifestly Lorentz invariant.
In a general Lorentz frame, the inner product is therefore
given by \BarStrohmaier
\eqn\fermionnormcov{
 \langle h,h'\rangle_{\rm open}
 =c_H(h_{m\alpha})^*K^{\alpha\beta}h'_{m\beta},
}
where
\eqn\normspinmetric{
 K^{\alpha\beta}=-{k_m\gamma^{m\,\alpha\beta}\over M},
 \qquad
 (K^{-1})_{\alpha\beta}={k_m\gamma^m_{\alpha\beta}\over M}.
}
In the gamma-matrix basis specified above,
$K^{\alpha\beta}$ reduces to $\delta^{\alpha\beta}$
in the rest frame. Since the ${\bf128}$ is irreducible,
its invariant Hermitian inner product is unique up to
the overall normalization $c_H$.

Let $v=(g,b)$ and $v'=(g',b')$ denote two bosonic
polarizations. Using \normrestsusy\ for two different polarizations gives
\eqn\normdescF{
 \langle v,v'\rangle_{\rm open}
 ={1\over8M}\sum_{a=1}^{16}
    \langle \SUS_a v,\SUS_a v'\rangle_{\rm open}.}
Let $A_{m\alpha\beta}(v)$ denote the right-hand side
of \dh. By \normbottom, the fermionic polarization of
$\SUS_a v$ in the rest frame is $A_{ma\beta}(v)$.
Substituting these polarizations into the fermionic
inner product \fermionnormcov, we obtain the
Lorentz-covariant expression
\eqn\normFcov{
 \langle v,v'\rangle_{\rm open}
 ={c_H\over8M}
 (A_{m\alpha\beta}(v))^*
 K^{\alpha\rho}K^{\beta\sigma}
 A_{m\rho\sigma}(v').
}
The two factors of $K$ account for the contraction of
the supersymmetry spinor indices and the vector-spinor
polarization indices, respectively.

To evaluate \normFcov\ using the Clifford algebra,
we introduce the transverse gamma matrices
\eqn\normcliffdef{
 (\Gamma_m)_\alpha{}^\beta
 =\widehat\delta_{mn}\gamma_{n\,\alpha\rho}
 K^{\rho\beta},
 \qquad
 \{\Gamma_m,\Gamma_n\}
 =2\widehat\delta_{mn}{\bf1}.
}
The last identity follows by anticommuting the transverse
gamma matrices through the momentum slash and using
$k^2=-M^2$.
Multiplying \dh\ by $K$ on its second spinor index
and using the transversality of $g_{mn}$ and $b_{mnp}$
gives
\eqnn\normcliffA
$$\eqalignno{
 A_{m\alpha\gamma}(v)K^{\gamma\beta}
 &=-{9\over2}g_{mn}(\Gamma_n)_\alpha{}^\beta
 &\normcliffA\cr
 &\quad-{3iM\over2}b_{bcm}
             (\Gamma_{bc})_\alpha{}^\beta
 -{iM\over4}b_{bcd}
             (\Gamma_{mbcd})_\alpha{}^\beta.\cr
}$$
Here $\Gamma_{m_1\ldots m_r}
=\Gamma_{[m_1}\cdots\Gamma_{m_r]}$,
with unit-weight antisymmetrization.

In matrix notation the contraction in \normFcov\
can be written as a trace on the chiral spinor space,
so that
\eqn\norminnertrace{
 \langle v,v'\rangle_{\rm open}
 ={2c_H\over M}{1\over16}
 {\rm tr}\big[(A_m(v)K)^\ddagger
              (A_m(v')K)\big],
}
where the Hermitian conjugate of an operator
$X_\alpha{}^\beta$ acts on the dual spinor space,
\eqn\spinorhermitian{
 (X^\dagger)^\beta{}_\alpha
 =(X_\alpha{}^\beta)^*.
}
The adjoint with respect to the spinor metric $K$
is therefore defined by
\eqn\spinoradjoint{
 (X^\ddagger)_\alpha{}^\beta
 =(K^{-1})_{\alpha\rho}
 (X^\dagger)^\rho{}_\sigma K^{\sigma\beta}.
}
In matrix notation this reads
$X^\ddagger=K^{-1}X^\dagger K$.
In particular, $\Gamma_m^\ddagger=\Gamma_m$.

For the ranks $r,s=1,2,4$ appearing in \normcliffA,
the Clifford trace identity is
\eqn\normclifftrace{
 {1\over16}{\rm tr}
 \big(\Gamma_{m_1\ldots m_r}^\ddagger
      \Gamma_{n_1\ldots n_s}\big)
 =\delta_{rs}\,r!\,
 \widehat\delta_{m_1[n_1}\cdots
 \widehat\delta_{m_r n_r]}.
}
The different Clifford ranks in \normcliffA\
are therefore orthogonal. In the four-index
contraction, tracing over the vector index $m$
gives a factor of $9-3{=}6$, since
$\widehat\delta_{mm}=9$.

Substituting \normcliffA\ into \norminnertrace\
and evaluating the traces using \normclifftrace,
we obtain
\eqnn\supernorm
$$\eqalignno{
 \langle v,v'\rangle_{\rm open}
 &={2c_H\over M}\bigg[
 {81\over4}g_{mn}^*g'_{mn}
+M^2\left({9\over4}\,2!
 +{6\over16}\,3!\right)
 b_{mnp}^*b'_{mnp}\bigg]&\supernorm\cr
 &={81c_H\over2M}g_{mn}^*g'_{mn}
 +{27Mc_H\over2}b_{mnp}^*b'_{mnp}.\cr
}$$
Comparing this result with \openmetricgeneral,
we find
\eqn\relativebosonnorm{
 c_g={81c_H\over2M},\qquad
 c_b={27Mc_H\over2},\qquad
 {c_b\over c_g}={M^2\over3}.
}
Choosing the overall normalization $c_g=1$ fixes
$c_H=2M/81$. With $M^2=1/\ap$, the open-string
inner product in our conventions
is therefore
\eqn\metric{
 \langle(g,b),(g',b')\rangle_{\rm open}
 =g_{mn}^*g'_{mn}
 +{1\over3\ap}b_{mnp}^*b'_{mnp}.
}
The same normalization fixes the fermionic inner product
\fermionnormcov\ to be
\eqn\physicalfermionmetric{
 \langle h,h'\rangle_{\rm open}
 ={2M\over81}(h_{m\alpha})^*K^{\alpha\beta}h'_{m\beta},
}
where $K^{\alpha\beta}$ is given in \normspinmetric. Both
inner products are obtained independently of the
amplitude-selected coefficients.

\newsubsec\closedinnersec The closed-string inner product

The closed-string inner product is induced by the
inner products of the left- and right-moving open-string
polarizations. On elementary tensors it is given by
\eqn\tensorinner{
\langle x\otimes\tilde x,y\otimes\tilde y\rangle_{\rm closed}
 =\langle x,y\rangle_{\rm open}
  \langle\tilde x,\tilde y\rangle_{\rm open}.
}
Extending this definition sesquilinearly, we see that the four parent
sectors $gg$, $gb$, $bg$ and $bb$ are mutually orthogonal. In each
sector the ordered tensor contraction must be multiplied by
the appropriate product of the weights in \metric. These weights
are respectively
\eqn\closedweights{\vcenter{\halign{\strut\hfil$#$\hfil\qquad&
 \hfil$#$\hfil\qquad&\hfil$#$\hfil\qquad&\hfil$#$\hfil\cr
 gg&gb&bg&bb\cr\noalign{\hrule\smallskip}
 1&1/(3\ap)&1/(3\ap)&1/(9\ap^2)\cr}}}
More explicitly, if $X_{gg},X_{gb},X_{bg},X_{bb}$ denote the four
parent-sector components of a closed-string polarization $X$, its
physical squared norm is
\eqnn\weightednorm
$$\eqalignno{
 \|X\|^2&=\langle X,X\rangle_{\rm closed}&\weightednorm\cr
 &=\|X_{gg}\|_{\rm tensor}^2
 +{\|X_{gb}\|_{\rm tensor}^2+\|X_{bg}\|_{\rm tensor}^2\over3\ap}
 +{\|X_{bb}\|_{\rm tensor}^2\over9\ap^2}.\cr}$$
Here $\|\cdot\|_{\rm tensor}^2$ denotes the ordered tensor
contraction with the complex conjugate, without the physical weights.
In the exchange-symmetric mixed sector both ordered products contribute.
Throughout the remainder of this section, an embedding norm without
the subscript ``tensor'' denotes its physical norm.
The norm $\|g^{(R)}\|^2$ of the irreducible target tensor is always its
ordered tensor norm.

\paragraph{Examples: norms of the irreducible embeddings}
Fix a nonzero target polarization $g^{(R)}$. We compute the unweighted
tensor norms of the embeddings $U_R(g^{(R)})$ and $V_R(g^{(R)})$
defined in appendix~\embedapp, including all their dimensionful
factors, before applying \weightednorm.

Consider first the ${\bf44}$ embeddings in \mapsfortyfour.
Using the tensor definitions, for example,
\eqn\normfortytensorproduct{
\|g^{(44)}_{uv}\mathsf g_{au}\otimes\widetilde{\mathsf g}_{av}\|_{\rm tensor}^2
=(g^{(44)}_{uv})^*g^{(44)}_{xy}
 \langle\mathsf g_{au},\mathsf g_{bx}\rangle_{\rm tensor}
 \langle\widetilde{\mathsf g}_{av},\widetilde{\mathsf g}_{by}\rangle_{\rm tensor}.
}
By the definition \elementarypols\ of the elementary
polarizations and the projector identities
\projectorproducts, we have
\eqnn\elementaryinnerproducts
$$\eqalignno{
 \langle\mathsf g_{au},\mathsf g_{bx}\rangle_{\rm tensor}
 &=\Pi^{au}_{bx},&\elementaryinnerproducts\cr
 \langle\mathsf b_{abu},\mathsf b_{cdx}\rangle_{\rm tensor}
 &=\Pi^{abu}_{cdx}.\cr
}$$
Consequently, the tensor norms of the two embeddings are
\eqnn\normfortyfourcontract
$$\eqalignno{
 \|U_{44}\|_{\rm tensor}^2
 &=(g^{(44)}_{uv})^*g^{(44)}_{xy}
 \Pi^{au}_{bx}\Pi^{av}_{by},
 &\normfortyfourcontract\cr
 \|V_{44}\|_{\rm tensor}^2
 &=\ap^2(g^{(44)}_{uv})^*g^{(44)}_{xy}
 \Pi^{abu}_{cdx}\Pi^{abv}_{cdy}.\cr
}$$
Substituting the transverse Kronecker delta expressions in
\littleprojectors\ and contracting the repeated indices yields
\eqnn\normfortyfourkernels
$$\eqalignno{
 \Pi^{au}_{bx}\Pi^{av}_{by}
 &={95\over36}\widehat\delta_{ux}\widehat\delta_{vy}
  -{1\over9}\widehat\delta_{uy}\widehat\delta_{vx}
  +{85\over324}\widehat\delta_{uv}\widehat\delta_{xy},
 &\normfortyfourkernels\cr
 \Pi^{abu}_{cdx}\Pi^{abv}_{cdy}
 &={7\over3}\widehat\delta_{ux}\widehat\delta_{vy}
  +{7\over9}\widehat\delta_{uv}\widehat\delta_{xy}.\cr}$$
The last term in each line vanishes upon contraction with the traceless
$g^{(44)}$ in \normfortyfourcontract. The first two terms of the first line give the same tensor
contraction because $g^{(44)}$ is symmetric, and the transverse metrics
act as the identity on it; $\cdelta_{ux}\cdelta_{vy}(g^{(44)}_{uv})^*g^{(44)}_{xy}=\|g^{(44)}\|^2$. Thus
\eqnn\normfortyfourtensor
$$\eqalignno{
 \|U_{44}\|_{\rm tensor}^2
 &=\left({95\over36}-{1\over9}\right)\|g^{(44)}\|^2
 ={91\over36}\|g^{(44)}\|^2,&\normfortyfourtensor\cr
 \|V_{44}\|_{\rm tensor}^2&={7\over3}\ap^2\|g^{(44)}\|^2.\cr}$$
The same tensor contractions for the remaining exchange-symmetric embeddings
in appendix~\embedapp\ give the following results, including the
${\bf44}$ just derived:
\eqn\normtable{\vcenter{\halign{\strut\hfil$#$\hfil\qquad&\hfil$#$\hfil\qquad&\hfil$#$\hfil\cr
R&\|U_R\|_{\rm tensor}^2/\|g^{(R)}\|^2&\|V_R\|_{\rm tensor}^2/\|g^{(R)}\|^2\cr\noalign{\hrule\smallskip}
{\bf1}&44&3024\ap^2\cr {\bf44}&91/36&7\ap^2/3\cr
{\bf495}&3&5\ap^2/9\cr {\bf924}&5&M^2\ap^2\cr}}}
The first entry for the ${\bf924}$ includes both ordered mixed
products.

We now convert the tensor norms in \normtable\ into physical norms
using \weightednorm. For $R=1,44,495$, $U_R$ lies in the $gg$
sector and $V_R$ in the $bb$ sector. Hence
\eqn\evennormconversion{
 {\|U_R\|^2\over\|g^{(R)}\|^2}
 = {\|U_R\|_{\rm tensor}^2\over\|g^{(R)}\|^2},\qquad
 {\|V_R\|^2\over\|g^{(R)}\|^2}
 = {1\over9\ap^2}{\|V_R\|_{\rm tensor}^2\over\|g^{(R)}\|^2}.
}
For the singlet ${\bf1}$,
\eqn\gramSinglet{
 {\|U_{1}\|^2\over\|g^{(1)}\|^2}=44,\quad
 {\|V_{1}\|^2\over\|g^{(1)}\|^2}={1\over9\ap^2}\times
 3024\ap^2=336,\qquad
 {\|U_{1}\|^2\over\|V_{1}\|^2}={11\over84}.
}
For the ${\bf44}$ we obtain
\eqn\examplegram{
 {\|U_{44}\|^2\over\|g^{(44)}\|^2}={91\over36},\quad
 {\|V_{44}\|^2\over\|g^{(44)}\|^2}={1\over9\ap^2}\times
 {7\ap^2\over3}={7\over27},\qquad
 {\|U_{44}\|^2\over\|V_{44}\|^2}={39\over4}.
}
Similarly, for the ${\bf495}$,
\eqn\gramfourNineFive{
 {\|U_{495}\|^2\over\|g^{(495)}\|^2}=3,\quad
 {\|V_{495}\|^2\over\|g^{(495)}\|^2}={1\over9\ap^2}\times
 {5\ap^2\over9}={5\over81},\qquad
 {\|U_{495}\|^2\over\|V_{495}\|^2}={243\over5}.
}
The ${\bf924}$ differs because $U_{924}$ lies in the sum
of the $gb$ and $bg$ sectors. The two contributions have
identical tensor norms and are orthogonal, so that
$ \|U_{924}\|_{\rm tensor}^2
 =2\times{5\over2}\|g^{(924)}\|^2
 =5\|g^{(924)}\|^2$.
Both sectors carry the same physical weight $1/(3\ap)$,
whereas $V_{924}$ belongs to the $bb$ sector with weight
$1/(9\ap^2)$. Using the mass-shell condition
$M^2=1/\ap$, we obtain
\eqn\gramnineTwoFour{
 {\|U_{924}\|^2\over\|g^{(924)}\|^2}={1\over3\ap}\times5
 ={5\over3\ap},\quad
 {\|V_{924}\|^2\over\|g^{(924)}\|^2}={1\over9\ap^2}\times
 M^2\ap^2={1\over9\ap},\qquad
 {\|U_{924}\|^2\over\|V_{924}\|^2}=15.
}

\newsubsec\orthogonalitysec Orthogonality of the amplitude-selected polarizations

Consider the three nonsinglet pairs $v_R^{(1)},v_R^{(2)}$ defined in
\amplitudelines, with their coefficients in \results. In the following
we suppress the common argument $g^{(R)}$.
Since the embeddings belong to
orthogonal parent sectors, their physical inner product is
\eqnn\lineinner
$$\eqalignno{
 &\langle U_R+z_R^{(1)}V_R,U_R+z_R^{(2)}V_R\rangle_{\rm closed}&\lineinner\cr
 &\hskip1cm=\|U_R\|^2+(z_R^{(1)})^*z_R^{(2)}\|V_R\|^2.\cr}$$
Hence two such lines are orthogonal if and only if
\eqn\orthcondition{
(z_R^{(1)})^*z_R^{(2)}=-{\|U_R\|^2\over\|V_R\|^2}.
}
The amplitude-selected directions for $\bf44$,$\bf495$ and $\bf924$ all satisfy the condition
\orthcondition\ and are therefore orthogonal. Indeed, the amplitude-select values in \results\ give
\eqnn\allorthos
$$\eqalignno{
(z_{44}^{(1)})^*z_{44}^{(2)}&= {13\over2}\Bigl(-{3\over2}\Big)=-{39\over4},&\allorthos\cr
(z_{495}^{(1)})^*z_{495}^{(2)}&=\Bigl(-{27\over5}\Big)9 = -{243\over5},\cr
(z_{924}^{(1)})^*z_{924}^{(2)}&=5(-3) = -15,
}$$
and these are precisely the negative of the
ratio of physical norms in \examplegram, \gramfourNineFive\ and
\gramnineTwoFour.

It is instructive to keep the relative normalization of the open-string
states arbitrary for a moment. Replace $1/3$ in \metric\ by $r$, so
that the weight of a three-form is $r/\ap$. Repeating the same
calculation with the amplitude-selected coefficients gives the following
inner products, with the target norm divided out:
\eqnn\orth
$$\eqalignno{
(U_{44}+z_{44}^{(1)}V_{44},U_{44}+z_{44}^{(2)}V_{44})&={91\over36}(1-9r^2),&\orth\cr
(U_{495}+z_{495}^{(1)}V_{495},U_{495}+z_{495}^{(2)}V_{495})&=3(1-9r^2),\cr
(U_{924}+z_{924}^{(1)}V_{924},U_{924}+z_{924}^{(2)}V_{924})&={5r\over\ap}(1-3r).\cr}$$
For a positive-definite metric $r>0$, all three inner products vanish
at the same value $r=1/3$, precisely the value derived from the open-string
supersymmetry transformations. Thus the amplitude relations select
orthogonal directions with respect to the physical inner product,
not a metric chosen after the fact to achieve orthogonality.
The next question is why these particular directions are selected.
We now address this question using the charge operator.

\newnewsec\chargesec $U(1)$ charges of the massive polarizations

Having established the orthogonality of the amplitude-selected
directions, we can ask whether the charge operator selects these
same directions independently of the scattering amplitudes.
We first apply the covariant transformations of section 4 of
\CompanionCharge\ to the two embeddings of the $\irrep{44}$.
We then determine the action of $q^2$ in all the multiplicity
spaces, classify the complete NS--NS spectrum and construct
the R--R charge partners.

\newsubsec\chargeaction The charge in the multiplicity spaces

Recall from \introq\ that the massive charge is
$q(k)=k^m\gamma^{\a\b}_m
(\SUS_\alpha^L\otimes\SUS_\beta^R)/(2k^2)$.
Its square acts on a product of open-string polarizations as
\eqn\covariantchargealgorithm{
 q^2(u\otimes\widetilde v)
 =-{k^mk^n\over4(k^2)^2}
 \gamma^{\alpha\beta}_m\gamma^{\gamma\delta}_n
 (\SUS^L_\alpha\SUS^L_\gamma u)\otimes
 (\SUS^R_\beta\SUS^R_\delta\widetilde v).
}
The minus sign comes from the graded tensor product.
The two successive supersymmetry transformations on each factor
are given in (4.6) of \CompanionCharge. We keep the same elementary polarizations
and projector conventions throughout.

\newsubsubsec\chargefortysec Example: the two embeddings of the $\irrep{44}$

Consider a transverse symmetric traceless polarization $g^{(44)}_{uv}$.
The two embeddings of the $\irrep{44}$ in the symmetric NS--NS
sector are
\eqnn\chargeexampleinput
$$\eqalignno{
 U_{44}&=g^{(44)}_{uv}\,\mathsf g_{au}\otimes
                  \widetilde{\mathsf g}_{av},&\chargeexampleinput\cr
 V_{44}&=\ap g^{(44)}_{uv}\,\mathsf b_{abu}\otimes
                  \widetilde{\mathsf b}_{abv}.\cr}$$
Here the elementary polarizations include the projectors
of \littleprojectors. Applying \covariantchargealgorithm\
to each embedding, we obtain
\eqnn\chargeexampleaction
$$\eqalignno{
 q^2U_{44}&=-{k_mk_n g^{(44)}_{uv}\over4(k^2)^2}
 \gamma^{m\alpha\beta}\gamma^{n\gamma\delta}
 (\SUS^L_\alpha\SUS^L_\gamma\mathsf g_{au})\otimes
 (\SUS^R_\beta\SUS^R_\delta\widetilde{\mathsf g}_{av}),
 &\chargeexampleaction\cr
 q^2V_{44}&=-{\ap k_mk_n g^{(44)}_{uv}\over4(k^2)^2}
 \gamma^{m\alpha\beta}\gamma^{n\gamma\delta}
 (\SUS^L_\alpha\SUS^L_\gamma\mathsf b_{abu})\otimes
 (\SUS^R_\beta\SUS^R_\delta\widetilde{\mathsf b}_{abv}).\cr}$$
Substituting (4.6) of \CompanionCharge\ in both factors and contracting
the spinor indices, we find that the two mixed products vanish
separately for each input. The remaining terms give
\eqnn\msfortyfullmix
$$\eqalignno{
 q^2\left(g^{(44)}_{uv}\mathsf g_{au}\otimes
 \widetilde{\mathsf g}_{av}\right)
 &= {13\over4}g^{(44)}_{uv}\mathsf g_{au}\otimes
 \widetilde{\mathsf g}_{av}
 -{39\ap\over8}g^{(44)}_{uv}\mathsf b_{abu}\otimes
 \widetilde{\mathsf b}_{abv},&\msfortyfullmix\cr
 q^2\left(\ap g^{(44)}_{uv}\mathsf b_{abu}\otimes
 \widetilde{\mathsf b}_{abv}\right)
 &=-{1\over2}g^{(44)}_{uv}\mathsf g_{au}\otimes
 \widetilde{\mathsf g}_{av}
 +{3\ap\over4}g^{(44)}_{uv}\mathsf b_{abu}\otimes
 \widetilde{\mathsf b}_{abv}.\cr}$$
The identities hold for arbitrary $g^{(44)}_{uv}$.
In the basis \chargeexampleinput\ the result reads
\eqnn\fortycharge
$$\eqalignno{
 q^2 U_{44}&={13\over4}U_{44}-{39\over8}V_{44},&\fortycharge\cr
 q^2 V_{44}&=-{1\over2}U_{44}+{3\over4}V_{44}.\cr}$$
The two eigendirections are therefore
\eqnn\msfortyeig
$$\eqalignno{
 q^2 v_{44{\rm s}}^{[0]}&=0,\qquad v_{44{\rm s}}^{[0]}=U_{44}+{13\over2}V_{44},&\msfortyeig\cr
 q^2 v_{44{\rm s}}^{[2]}&=4v_{44{\rm s}}^{[2]},\qquad v_{44{\rm s}}^{[2]}=U_{44}-{3\over2}V_{44}.\cr
}$$

\newsubsubsec\allrepeatedsec Action of $q^2$ on all repeated representations

We apply the same calculation to the tensorial embeddings
of appendix~\nsnsapp. In particular, if
$X=\sum_{I,J}c_{IJ}u_I\otimes\widetilde v_J$, we evaluate
\eqn\generalembedaction{
 q^2 X=-{k_mk_n\over4(k^2)^2}
 \gamma^{m\alpha\beta}\gamma^{n\gamma\delta}
 \sum_{I,J}c_{IJ}
 (\SUS^L_\alpha\SUS^L_\gamma u_I)\otimes
 (\SUS^R_\beta\SUS^R_\delta\widetilde v_J).}
Both terms of each mixed embedding enter with their original
relative sign. For the $\irrep{84}$ and $\irrep{924}$ the
epsilon tensor in \epsnine\ is essential, since the chiral gamma
trace couples the mixed products to the product of two three-forms.

The columns of the
following matrices give the coefficients of $q^2U_R$ and $q^2V_R$
in the ordered basis $(U_R,V_R)$. For the two antisymmetric pairs
we use \tensorthirtysix\ and \tensoreightyfour.
\eqn\qmatrices{\vcenter{\halign{
 \strut\hfil$#$\hfil\quad&\hfil$#$\hfil\qquad&\hfil$#$\hfil\cr
 R & [q^2]_R & (q^2,z)\cr
 \noalign{\hrule\smallskip}
 1_{\rm s}&\pmatrix{11/2&-21\cr-11/4&21/2\cr}&(0,11/42),\ (16,-1/2)\cr
 44_{\rm s}&\pmatrix{13/4&-1/2\cr-39/8&3/4\cr}&(0,13/2),\ (4,-3/2)\cr
 495_{\rm s}&\pmatrix{3/2&5/18\cr27/2&5/2\cr}&(0,-27/5),\ (4,9)\cr
 924_{\rm s}&\pmatrix{5/2&-1/2\cr-15/2&3/2\cr}&(0,5),\ (4,-3)\cr
 36_{\rm a}&\pmatrix{15/4&-7/6\cr-99/8&25/4\cr}&(1,33/14),\ (9,-9/2)\cr
 84_{\rm a}&\pmatrix{13/2&-5/2\cr-11/2&7/2\cr}&(1,11/5),\ (9,-1)\cr}}}
Here the subscript on $R$ denotes coefficient-exchange symmetry.

In particular, the two singlet eigendirections are
\eqnn\singletlines
$$\eqalignno{
 v_{1{\rm s}}^{[0]}&=U_1+{11\over42}V_1,\qquad q^2v_{1{\rm s}}^{[0]}=0,&\singletlines\cr
 v_{1{\rm s}}^{[4]}&=U_1-{1\over2}V_1,\qquad q^2v_{1{\rm s}}^{[4]}=16v_{1{\rm s}}^{[4]}.\cr}$$
In the repeated exchange-symmetric nonsinglet representations and in the two
antisymmetric multiplicity spaces, the eigenvectors in \qmatrices\ are written as
\eqnn\chargeeigenstates
$$\eqalignno{
 v_{R{\rm s}}^{[Q]}&=U_R+z_{R{\rm s}}^{[Q]}V_R,
 \qquad Q=0,2,\quad R=44,495,924,&\chargeeigenstates\cr
 v_{R{\rm a}}^{[Q]}&=U_R^{\rm a}+z_{R{\rm a}}^{[Q]}V_R^{\rm a},
 \qquad Q=1,3,\quad R=36,84.\cr}$$
The coefficients in the symmetric sector agree with those in \results.
Hence the amplitude-selected directions of \amplitudelines\ have the
physical interpretation
\eqn\amplitudechargeidentification{
 v_R^{(1)}=v_{R{\rm s}}^{[0]},\qquad
 v_R^{(2)}=v_{R{\rm s}}^{[2]},\qquad R=44,495,924.
}
These polarizations are eigenstates of $q^2$ with eigenvalue $Q^2$,
not necessarily of the signed charge. For a nonzero absolute charge
$Q$, the signed components of such an eigenstate $v$ are
$v_{\pm Q}=(v\pm qv/Q)/2$. In general the latter have R--R
components.

\newsubsec\fullbranchsec The complete NS--NS spectrum

The same tensorial calculation determines the eigenvalues of
the representations occurring only once in each coefficient-exchange
sector. To see the effect of the relative sign, consider the
mixed product entering the two copies of the $\irrep{231}$,
\eqn\hooktensor{E=6g^{(231)}_{vw;u}\,\mathsf g_{au}\otimes
 \widetilde{\mathsf b}_{avw}.}
Writing
\eqn\hookchargeparity{X_\sigma=E+\sigma\mathsf P E,\qquad
 \mathsf P X_\sigma=\sigma X_\sigma,\qquad\sigma=\pm1,}
we obtain from \generalembedaction
\eqn\hookchargeeigen{q^2X_\sigma={5+3\sigma\over2}X_\sigma,\qquad
 q^2X_+=4X_+,\qquad q^2X_-=X_-.}
The twelve multiplicity-one polarizations, including the two
hook polarizations, are
\eqnn\singletons
$$\eqalignno{
 &v_{84{\rm s}}^{[0]},\ v_{450{\rm s}}^{[0]},\
 v_{1980{\rm s}}^{[0]},\ v_{2457{\rm s}}^{[0]},\
 v_{126{\rm s}}^{[2]},\ v_{231{\rm s}}^{[2]},&\singletons\cr
 &v_{231{\rm a}}^{[1]},\ v_{594{\rm a}}^{[1]},\ v_{910{\rm a}}^{[1]},\
 v_{924{\rm a}}^{[1]},\ v_{2457{\rm a}}^{[1]},\ v_{2772{\rm a}}^{[1]}.\cr}$$
Together with the representations of multiplicity two
in \qmatrices, these results account for all
$128^2=16384$ NS--NS polarizations.

\newsubsec\rrpartnerapp R--R charge partners

\paragraph{Definition of the R--R charge partner} Recall from
\introq\ and \paritychargealgebra\ that the charge operator interchanges the
NS--NS and R--R sectors while preserving their $\mathsf P$ eigenvalues,
\eqnn\chargemapbosonic
$$\eqalignno{
 q:\quad B\otimes B&\longrightarrow F\otimes F,
 &\chargemapbosonic\cr
 q:\quad F\otimes F&\longrightarrow B\otimes B.\cr
}$$
Let $w\in B\otimes B$ be an NS--NS polarization of
nonzero absolute charge $Q$, satisfying
\eqn\chargednsnseigen{
 q^2w=Q^2w,\qquad Q>0.
}
We define its {\it R--R charge partner\/} by
\eqn\rrpartnerdef{
 \rho(w)=-{i\over Q}qw.
}
For the irreducible polarizations in \introchannels\ we write
\eqn\rrpartnerlabel{
 \rho_{R\epsilon}^{[Q]}=\rho(v_{R\epsilon}^{[Q]})
 =-{i\over Q}qv_{R\epsilon}^{[Q]},\qquad Q>0.
}
The common exchange label on the two sides of \rrpartnerlabel\
follows from $[\mathsf P,q]=0$. The corresponding NS--NS and R--R
partners have opposite worldsheet parity by $\{\Omega,q\}=0$.
The neutral R--R polarizations in \introRRchannels\ are independent
states, not charge images of neutral NS--NS polarizations.
It follows from \chargednsnseigen\ and \rrpartnerdef\
that the charge operator acts on these two polarizations as
\eqn\rrpartneraction{
 qw=iQ\rho(w),\qquad q\rho(w)=-iQw.
}
Consequently, the linear combinations of the NS--NS
polarization and its R--R charge partner are eigenstates
of $q$ with opposite charges,
\eqnn\rrpartnersigned
$$\eqalignno{
 q\big(w+i\rho(w)\big)&=Q\big(w+i\rho(w)\big),
 &\rrpartnersigned\cr
 q\big(w-i\rho(w)\big)&=-Q\big(w-i\rho(w)\big).\cr
}$$
Moreover, the normalization in \rrpartnerdef\ ensures
that the NS--NS polarization and its R--R charge partner
have equal physical norms. Indeed, using the self-adjointness
of the charge operator and \chargednsnseigen,
we obtain
\eqn\rrpartnernorm{
 \|\rho(w)\|^2
={1\over Q^2}\langle qw,qw\rangle
={1\over Q^2}\langle w,q^2w\rangle
=\langle w,w\rangle=\|w\|^2.
}
Since the NS--NS and R--R polarizations are orthogonal,
the two charge eigenstates of \rrpartnersigned\ have
equal norms,
\eqn\rrpartnersignednorm{
 \|w+i\rho(w)\|^2=\|w-i\rho(w)\|^2=2\|w\|^2.
}
In particular, if $w$ is normalized to unity, the
corresponding normalized charge eigenstates are
\eqn\rrpartnernormalized{
 w_\pm={1\over\sqrt2}\big(w\pm i\rho(w)\big),
 \qquad qw_\pm=\pm Qw_\pm.
}

\paragraph{Tensorial construction of the R--R polarizations} To obtain
the explicit expression for the R--R charge partner, we write the
NS--NS polarization as a linear combination of tensor products,
\eqn\nsnstensorpartner{
 w=\sum_I c_I u_I\otimes\widetilde v_I,
 \qquad u_I,v_I\in B.
}
Substituting the tensorial expression \introq\ of the charge
operator into \rrpartnerdef\ gives
\eqn\rrtensormap{
 \rho(w)={ik_m\gamma^{\a\b}_m\over2M^2Q}
 \sum_I c_I
 (\SUS^L_\alpha u_I)\otimes
 (\SUS^R_\beta\widetilde v_I).
}
The eigenvalue condition \chargednsnseigen\ is imposed on the
complete polarization $w$, not on each tensor product in its
expansion. The open fermion has polarization $h_{m\alpha}$ satisfying
$k_m h_{m\alpha}=\gamma_m^{\alpha\beta}h_{m\beta}=0$.
As in section 4.1 of \CompanionCharge, we use the elementary
vector-spinor polarizations
\eqn\elementaryfermionpols{
 (\mathsf h_m{}^\alpha)_{n\beta}=(\Pi_{nm})_\beta{}^\alpha,
}
with the projector of \littleprojectors. A physical R--R
polarization with coefficients $\rho_{m\beta,n\delta}$ is
therefore represented by the tensor
\eqn\rrcoefficienttensor{
 \rho=\rho_{m\beta,n\delta}\mathsf h_m{}^\beta\otimes
 \widetilde{\mathsf h}_n{}^\delta,
}
with transverse vector contractions. In terms of the linear maps
$A_{m\alpha\beta}(u)=D_\alpha H_{m\beta}|_u$ in
\dh, the components of \rrtensormap\ are
\eqn\appendrrpair{
 \rho_{m\beta,n\delta}(w)=
 {i k^p\gamma^{\a\g}_p\over2M^2Q}
 \sum_I c_I A_{m\alpha\beta}(u_I)A_{n\gamma\delta}(v_I).
}
Both factors obey the vector-spinor constraints. The spinor metric in
\normspinmetric\ gives the physical inner product in a general
timelike frame. For a mixed embedding $w=E-\mathsf P E$, the two
terms enter \appendrrpair\ with their original relative minus sign.

\paragraph{The three scalar charge eigenstates}
The singlet sector illustrates how a pair of NS--NS embeddings
and a single R--R polarization account for three different
signed charges. Set $g^{(1)}=1$ in \maps\ and let
$w=v_{1{\rm s}}^{[4]}=U_1-V_1/2$ as in \singletlines.
It suffices to evaluate $qU_1$. Indeed, the neutral direction
in \singletlines\ is annihilated by $q$ by Hermiticity, so that
$qV_1=-42qU_1/11$ and $qw=32qU_1/11$.

The spin-two term in \normcliffA\ gives a product of two
transverse gamma matrices contracted with the spin-two projector.
Using \normcliffdef\ and \littleprojectors\ we obtain
\eqnn\singletcontraction
$$\eqalignno{
 \Pi^{ms}_{nt}\Gamma_s\Gamma_t
 &={9\over2}\widehat\delta_{mn}{\bf1}
   +{1\over2}\Gamma_n\Gamma_m-{1\over9}\Gamma_m\Gamma_n
 &\singletcontraction\cr
 &={11\over2}\bigg(\widehat\delta_{mn}{\bf1}
                -{1\over9}\Gamma_m\Gamma_n\bigg).\cr}$$
The expression in parentheses is the vector-spinor projector.
Restoring the two factors of $-9/2$ from \normcliffA\ and
the factor $1/(2M)$ from $q(k)=K^{\alpha\beta}\SUS^L_\alpha\otimes\SUS^R_\beta/(2M)$ in \introq\ gives
\eqn\singletUaction{
 (qU_1)_{m\alpha,n\beta}={891\over16M}
 (\Pi_{mn})_\alpha{}^\lambda(K^{-1})_{\lambda\beta}.
}
It follows from $\rho(w)=-iqw/4$ that the R--R singlet is
\eqn\singletRRtensor{
 \rho_{1{\rm s}}^{[4]}=-{81i\over2M}\widehat\delta_{mn}
 (K^{-1})_{\alpha\beta}
 \mathsf h_m{}^\alpha\otimes\widetilde{\mathsf h}_n{}^\beta.
}
Here $K^{-1}$ is the spinor metric in \normspinmetric.
In the rest frame the magnitude of the prefactor is the inverse
of the fermionic weight in \physicalfermionmetric. Thus the
squared norm is the rank $128$ of the vector-spinor projector.

Writing $\rho=\rho_{1{\rm s}}^{[4]}$, we have $qw=4i\rho$
and $q\rho=-4iw$ by \rrpartneraction. Hence the action on
the three scalar polarizations is
\eqnn\dysingmat
$$\eqalignno{
 qU_1&={11i\over8}\rho,\qquad qV_1=-{21i\over4}\rho,
 &\dysingmat\cr
 q\rho&=-4iU_1+2iV_1.\cr}$$
This reproduces the singlet block of \qmatrices\ on squaring.
The three unit-normalized scalar eigenstates are consequently
\eqnn\dytwistnorm
$$\eqalignno{
 v_0&=\sqrt{21\over1408}\bigg(U_1+{11\over42}V_1\bigg),
 \qquad qv_0=0,&\dytwistnorm\cr
 v_{\pm}&={1\over16}\bigg(U_1-{1\over2}V_1\pm i\rho\bigg),
 \qquad qv_{\pm}=\pm4v_{\pm}.\cr}$$
The state $v_-$ is the Clifford vacuum of the first massive
closed-string supermultiplet. Just as for the dilaton and axion
in section 3 of \CompanionCharge, the two states of opposite
charge combine an NS--NS polarization with its R--R partner.

\paragraph{A nonsinglet R--R charge partner}
Applying \rrtensormap\ to the antisymmetric $\bf924$ in
\tensorninetwofour\ gives
\eqn\rrtensorexplicit{
 \rho_{924{\rm a}}^{[1]}
 ={81\over16}(g^{(924)}_{abcm;n}+g^{(924)}_{abcn;m})
 \gamma^{abc}_{\beta\delta}
 \mathsf h_m{}^\beta\otimes\widetilde{\mathsf h}_n{}^\delta.
}
The sum of the two tensors is symmetric in $m,n$. The antisymmetry
under coefficient exchange follows from the antisymmetry of
$\gamma^{abc}_{\beta\delta}$ in its spinor indices.
Taking the wavefunctions of the elementary vector-spinors gives
\eqn\appendrrodd{
 (\rho_{924{\rm a}}^{[1]})_{m\beta,n\delta}
 ={81\over16}(\Pi_{mr})_\beta{}^\eta(\Pi_{ns})_\delta{}^\zeta
 (g^{(924)}_{abcr;s}+g^{(924)}_{abcs;r})
 \gamma^{abc}_{\eta\zeta}.
}
The projectors in \appendrrodd\ are implicit in the elementary
states in \rrtensorexplicit. We use the latter notation for all
twenty-two R--R polarizations in appendix~\rrcatalogueapp.

\newnewsec\chargerelsec Charge-dependent relations at four points

The tree and one-loop kinematic factors in \defs\ are BRST invariant pure spinor superspace
expressions. The supersymmetry of the pure spinor zero-mode
prescription (see section 4 of \psf\ and the discussion following
(3.32) of \ICTP) implies that both kinematic tensors in \defs\
separately satisfy the spacetime supersymmetry Ward identities.

\newsubsec\wardsec Supersymmetry Ward identities and allowed charge sectors

\paragraph{Solving the Ward identities}
Following the on-shell superspace formulation of scattering amplitudes
\refs{\BoelsOConnell,\BoelsMassive,\WangYin}, we encode the dependence of
each kinematic factor on the external polarizations in a Grassmann
polynomial ${\cal A}(\eta_i)$. The Grassmann variables $\eta_i^a$
($a=1,\ldots,d_i$) on leg $i$ label the states obtained by acting with
fermionic creation operators on a Clifford vacuum. They are not the
superspace coordinates $\theta^\alpha$ of the pure spinor correlators.
The coefficient of a monomial of degree $n_i$ in the variables of leg
$i$ is the kinematic factor evaluated on the corresponding degree-$n_i$
state. The number $d_i$ of independent variables is the rank of the
momentum bispinor: $d_1=16$ for the massive leg and $d_j=8$ for each massless
leg $j=2,3,4$. In the charge convention of \CompanionCharge, the charge of such a
state\foot{See \refs{\SchwarzWest,\SchwarzCovariant,\GreenInter,\GreenWen}
for the relation between charge and Grassmann degree in the massless
case.}
is $q_i=\half(n_i-\half d_i)$ or in other words
\eqnn\chargegeneral
$$\eqalignno{
q_i&=\half(n_i-8),\quad\hbox{(massive)}&\chargegeneral\cr
q_i&=\half(n_i-4),\quad\hbox{(massless)}
}$$
Thus for one massive
and three massless states,
\eqn\wardcount{
 \sum_{i=1}^4 d_i=16+3\times8=40,\qquad
 q_{\rm tot}=\sum_{i=1}^4 q_i ={n-20\over2},\qquad n=\sum_{i=1}^4 n_i,
}
where $n$ is the total Grassmann degree and $q_{\rm tot}$ denotes the
charge of the external state whose kinematic factor is the coefficient
of that monomial.

The two sets of spacetime supercharges act on the generating polynomial
by multiplication and differentiation \GreenWen,
\eqn\wardcharges{
 Q^\alpha=\sum_{i,a}u^\alpha_{ia}\eta_i^a,\qquad
 \overline Q^\alpha=\sum_{i,a}v^{\alpha}_{ia}
 {\partial\over\partial\eta_i^a},\qquad \alpha=1,\ldots,16.
}
Here $u^\alpha_{ia}$ and $v^{\alpha}_{ia}$ are momentum-dependent
coefficients determined by the supersymmetry representation on each
leg, with the incoming-momentum conventions understood. We use
$Q^\alpha$ for a spacetime supercharge, not the pure spinor BRST operator.
On the polynomial the Ward identities and the consequence of momentum
conservation are \GreenWen
\eqn\wardconditions{
 Q^\alpha{\cal A}=\overline Q^\alpha{\cal A}=0,\qquad
 \{Q^\alpha,\overline Q^\beta\}=0.
}
Indeed, the anticommutator of the two supercharges is proportional to
the sum of the external momenta. Each set contains sixteen independent
operators because the momentum bispinor of the massive leg is invertible.

The multiplication Ward identities can be solved by factoring out the
fermionic delta function,
\eqn\warddelta{
{\cal A}=\delta^{16}(Q)F,\qquad
\delta^{16}(Q)={1\over16!}\epsilon_{\a_1\ldots\a_{16}}Q^{\a_1}\cdots Q^{\a_{16}}.
}
We complete the $Q^\alpha$ to a set of forty independent Grassmann
coordinates by choosing sixteen $\zeta^\alpha$ and eight $\xi^a$ such
that
\eqnn\wardspaces
$$\eqalignno{
 &Q^1,\ldots,Q^{16},\quad \zeta^1,\ldots,\zeta^{16},
 \quad \xi^1,\ldots,\xi^8,&\wardspaces\cr
 &\overline Q^\alpha={\partial\over\partial\zeta^\alpha}.\cr}$$
This choice is possible because the sixteen independent derivative
operators $\overline Q^\alpha$ annihilate every $Q^\beta$ by
\wardconditions. We can choose $F$ independent of the $Q^\alpha$, since
any term containing them vanishes when multiplied by $\delta^{16}(Q)$.
The differential Ward identities then require $F$ to be independent of
all sixteen $\zeta^\alpha$. We conclude that
\eqn\wardkernel{
{\cal A}=\delta^{16}(Q)F(\xi^1,\ldots,\xi^8),
}
The bounds on the Grassmann degree are now manifest:
\eqn\grassmannbound{
16\leq n\leq24.
}
Every monomial
contains the sixteen supercharge factors and may contain at most eight
additional Grassmann variables. This agrees with the general bounds for
massive and massless superamplitudes in eq.~(2.26) of \BoelsMassive.
Supersymmetry alone does not, however, determine which of these degrees
can contribute to a Lorentz scalar.

\paragraph{Lorentz invariance at fixed momenta}
At generic four-point kinematics the external momenta span a
nondegenerate three-dimensional spacetime subspace. In the massive rest
frame it contains the time direction and two spatial directions in the
scattering plane. The rotations of the seven orthogonal spatial
directions leave all momenta fixed; their spin group is $\Spin(7)$.
Since the kinematic factors are Lorentz scalars, their generating
polynomials must be invariant under these rotations.

Let ${\bf8}$ denote the spinor representation of $\so(7)$.
A ten-dimensional chiral
spinor decomposes into two copies of ${\bf8}$ under this group. The
sixteen Grassmann variables on the massive leg therefore transform as
two copies of ${\bf8}$, and the eight variables on each massless leg as
one copy of $\bf8$ each. The original forty variables thus transform as
$5({\bf8})$. The sixteen $Q^\alpha$ in \wardspaces\ account for two
copies, and the sixteen $\zeta^\alpha$ removed by the differential Ward
identities account for another two. Since these decompositions can be
chosen invariant under $\so(7)$, the eight remaining Grassmann
variables $\xi^a$ transform as a single spinor ${\bf8}$. The product
$\delta^{16}(Q)$ is invariant under $\so(7)$ because the representation
of the sixteen antisymmetric supercharges is the singlet of $\so(10)$, $\Lambda^{16}[00001] =
[00000]$. Hence it remains to
find the invariant polynomials $F$ in \wardkernel.

At degree $r$ in the $\xi$'s, their anticommutativity implies that the
coefficients of the polynomials are antisymmetric tensors in $r$ spinor
indices. The relevant decompositions of the exterior powers of the
spinor representation are (see section 4.2 of \Karigiannis)
\eqn\wardexterior{
 \Lambda^0\irrep8=\irrep1,\quad
 \Lambda^1\irrep8=\irrep8,\quad
 \Lambda^2\irrep8=\irrep7\oplus\irrep{21},\quad
 \Lambda^3\irrep8=\irrep8\oplus\irrep{48},\quad
 \Lambda^4\irrep8=\irrep1\oplus\irrep7\oplus\irrep{27}\oplus\irrep{35}.
}
The powers $\Lambda^{8-r}\irrep8$ have the same decompositions as
$\Lambda^r\irrep8$ by duality. There is thus precisely one singlet at
each of degrees zero, four and eight and none at any other degree.
Equivalently, the general scalar solution of the Ward identities takes
the form
\eqn\wardscalarpolynomial{
 {\cal A}=\delta^{16}(Q)\left(f_0+
 {f_4\over4!}\Phi_{abcd}\xi^a\xi^b\xi^c\xi^d
 +f_8\xi^1\cdots\xi^8\right),
}
where $\Phi_{abcd}$ is the invariant four-form of $\so(7)$ on its
spinor representation (the Cayley four-form \Katz). The three coefficients
$f_0,f_4,f_8$ depend on the momenta but not on the external polarizations.
The polarization dependence is encoded in the Grassmann
polynomials multiplying these coefficients. Expanding
them in terms of the original variables $\eta_i^a$
gives the component amplitudes, with a particular
choice of external polarizations corresponding to
the extraction of an appropriate linear combination
of Grassmann coefficients.

The three terms have total Grassmann degrees $n=16,20,24$; according to
\wardcount\ these give
\eqn\warddegrees{(r,n,q_{\rm tot})=(0,16,-2),\ (4,20,0),\ (8,24,2).}
We have thus obtained the selection rule
\eqn\ward{
\boxeqn{q_{\rm tot}=0,\ \pm2,\qquad\hbox{one scalar Ward tensor at each charge}.}
}

The two charged sectors in \warddegrees\ occur at the same
extremal Grassmann degrees, $16$ and $24$, as the maximally
$R$-symmetry violating sectors of the massless five-point amplitude
\BoelsII. In both cases the external states supply a total of
forty Grassmann variables.

\paragraph{Polarization independence of the ratios}
The one-dimensionality of the space of scalar Ward tensors at each
allowed charge in \ward\ is essential for our purposes. Let $W_q$
be a nonzero representative of this space at fixed generic momenta.
Since both kinematic functionals in \defs\ separately satisfy the
supersymmetry Ward identities and are Lorentz scalars, their
restrictions to external states $X_q$ of total charge $q$ must be
proportional to the same Ward tensor,
\eqnn\wardproportionality
$$\eqalignno{
 \cL(X_q)&=\ell_q W_q(X_q),&\wardproportionality\cr
 \cT(X_q)&=t_q W_q(X_q).\cr}$$
The coefficients $\ell_q$ and $t_q$ are independent of the external
polarizations. Consequently, the ratio
\eqn\ratio{
 R_q={\cL(X_q)\over\cT(X_q)}={\ell_q\over t_q},
 \qquad q=0,\ \pm2,
}
is independent of the choice of $X_q$ whenever $\cT(X_q)\ne0$.
The normalization of $W_q$ cancels in this ratio, which is a function
of the Mandelstam invariants only. Had there been more than one
independent scalar Ward tensor at a given charge, the ratio could
have depended on the polarizations.

\paragraph{Equality of the two charged ratios}
The Ward analysis by itself allows three different functions $R_q$.
To relate the two charged ones, let $\cP_L=(-1)^{F_L}$ denote the
simultaneous spacetime fermion parity of the left-moving constituents
of all four external states. It changes the sign of each left-moving
supersymmetry generator and leaves the right-moving ones unchanged.
From the left--right structure of the charge operator \introq\ (and its
massless counterpart in \CompanionCharge), it follows that
\eqn\wardreflection{
 \cP_L q_{\rm tot}\cP_L^{-1}=-q_{\rm tot},
 \qquad q_{\rm tot}(\cP_L X_q)=-q\,\cP_L X_q.
}
On the other hand, the chiral scalar tree factor and the chiral vector
one-loop factor vanish for an odd number of open-string fermions:
the central element of the spacetime spin group changes the sign of
spinorial polarizations but acts trivially on tensors. The left-right
products in \defs\ are therefore separately invariant under $\cP_L$,
\eqn\wardparityinv{
 \cL(\cP_L X_q)=\cL(X_q),\qquad
 \cT(\cP_L X_q)=\cT(X_q).
}
Using \ratio\ on the two states related by \wardreflection\ yields
\eqn\wardequalratios{
 R_{-q}={\cL(\cP_L X_q)\over\cT(\cP_L X_q)}
       ={\cL(X_q)\over\cT(X_q)}=R_q.
}
There are thus only two independent proportionality functions of the
Mandelstam invariants, $R_0$ and $R_{+2}=R_{-2}$. One nonzero component
in the neutral sector and one in the charged sectors suffice to
determine them. Neither this argument nor the Ward analysis assumes
continuous charge conservation.

\newsubsec\scalarfuncsec Determination of the momentum polynomials

Recall from \CompanionCharge\ that the charge operator acts on the
massless polarizations according to
\eqnn\masslesscharges
$$\eqalignno{
 qh&=0,\qquad q\phi=2ia,\qquad qa=-2i\phi,&\masslesscharges\cr
 q(b_0)_{mn}&=i(C_0)_{mn},\qquad q(C_0)_{mn}=-i(b_0)_{mn}.\cr}$$
Here $a$ and $(C_0)_{mn}$ denote the R--R partners of the dilaton and
NS--NS two-form, respectively, with equal physical norms within each
pair and the phases specified in appendix~\masslesspolapp.
In particular, the combinations $Z_\pm=(\phi\pm ia)/\sqrt2$
have charges $\pm2$.

We now determine the two polarization-independent ratios defined in
\ratio\ and related by \wardequalratios.
The neutral ratio $R_0$ is fixed to four by the nonvanishing all-graviton
massive-singlet amplitude of \massiveoneloop. To determine the charged
ratio, consider the $gg$ embedding $U_1$ of the massive singlet, two
gravitons and a dilaton on legs 2, 3 and 4, respectively.
Although $U_1$ is not an eigenstate of the charge-squared
operator, it is particularly convenient for determining
the charged momentum polynomial. Inverting \singletlines\ gives
\eqn\scalarUdecomp{
 U_1={21\over32}v_{1{\rm s}}^{[0]}+{11\over32}v_{1{\rm s}}^{[4]}.
}
The two singlets have absolute charges zero and four, so
$v_{1{\rm s}}^{[0]}h^2\phi$ has total charges $\pm2$ and
$v_{1{\rm s}}^{[4]}h^2\phi$ has total charges $\pm2,\pm6$.
The Ward identities \ward\ eliminate the latter $\pm6$ contributions.
Hence both polarizations contribute exclusively to the total-charge
sectors $q_{\rm tot}=\pm2$. By linearity, the same is true of $U_1h^2\phi$.
By \wardproportionality\ and \wardequalratios, the same ratio holds
for a superposition of states in the two charged sectors, provided
its tree functional is nonzero. We may therefore determine the common
ratio $R_{+2}=R_{-2}$ from this particular combination, simplifying
the component calculation.

We use the
bosonic component expansions of the tree-level kinematic factor
$\cK^{\rm tree}_{1|2,3,4}$ and the vectorial BRST invariant
$C^m_{1|2,3,4}$ of \massiveoneloop, available to download in \massweb. In the left-right products we make
the substitutions
\eqnn\chargedprobesubstitutions
$$\eqalignno{
 g_{mn}\otimes\widetilde g_{pq}&\longrightarrow \Pi^{mn}_{pq},
 &\chargedprobesubstitutions\cr
 e^2_m\otimes\widetilde e^2_n&\longrightarrow e_m e_n,\cr
 e^3_m\otimes\widetilde e^3_n&\longrightarrow f_m f_n,\cr
 e^4_m\otimes\widetilde e^4_n&\longrightarrow
 \eta_{mn}-k_{4m}\bar k_{4n}-k_{4n}\bar k_{4m}.\cr}$$
Here the scalar polarization is set to one and the other massive
parent products are set to zero. We choose the left and right graviton
polarization vectors equal, with $e_m e_m=f_m f_m=0$ and $e_m f_m=1$.
For simplicity we take both complex polarization vectors orthogonal
to all four momenta, rather than just to their own momenta\foot{Recall that the four
momenta generically span
a three-dimensional spacetime subspace. There are therefore
seven spatial directions orthogonal to all the momenta.
Choosing two orthonormal vectors $n_{1m}$ and $n_{2m}$ in
this complement, we can define
$$
 e_m={1\over\sqrt{2}}(n_{1m}+in_{2m}),\qquad
 f_m={1\over\sqrt{2}}(n_{1m}-in_{2m}).
$$
These polarization vectors automatically satisfy
$e\cdot e=f\cdot f=0$ and $e\cdot f=1$, as well as the
stronger transversality conditions
$k_i\cdot e=k_i\cdot f=0$ for $i=1,2,3,4$.}. The null
reference momentum satisfies $k_4\cdot\bar k_4=1$; for instance we may
choose $\bar k_4=k_2/s_{24}$. The overall dilaton normalization is omitted.
We use the notation $|\cK^{\rm tree}_{1|2,3,4}|^2$ and
$|\langle C^m_{1|2,3,4}\rangle|^2$ for the corresponding left-right
products, with the vector index contracted in the second expression;
the bars do not denote Hermitian norms.
Evaluating the left-right
products of the bosonic component expressions
with the polarization substitutions
\chargedprobesubstitutions\ gives
\eqnn\chargedprobe
$$\eqalignno{
 \left.|\cK^{\rm tree}_{1|2,3,4}|^2\right|_{U_1 h^2\phi}
 &={1\over409600\ap^2}{F\over s_{23}s_{24}s_{34}},
 &\chargedprobe\cr
 \left.|\langle C^m_{1|2,3,4}\rangle|^2\right|_{U_1 h^2\phi}
 &={1\over102400\ap^2}
 {(s_{23}s_{24}s_{34}+s_{12}s_{13}s_{14})F
 \over s_{12}s_{13}s_{14}},\cr
}$$
where
\eqn\Fpol{
F=s_{23}^2-8\ap s_{23}s_{24}s_{34}+36\ap^2 s_{24}^2s_{34}^2.
}
Using the definitions \mandelstamproducts\ and \defs, we therefore obtain
\eqn\chargedprobedressed{
\cT(U_1 h^2\phi)={1\over409600\ap^2}SF,\qquad
\cL(U_1 h^2\phi)={1\over102400\ap^2}(S+P)F.
}
Taking the ratio of the two expressions in \chargedprobedressed\
therefore gives
\eqn\chargedratio{R_{+2}=R_{-2}=
 {\cL(U_1h^2\phi)\over\cT(U_1h^2\phi)}
 =4\left(1+{P\over S}\right).}
Together with $R_0=4$ and \ward, this determines the relation on all
three scalar Ward tensors. Denoting the restrictions of $\cL$ and
$\cT$ to total charge $q$ by $\cL_q$ and $\cT_q$, respectively, we have
\eqn\ratios{\boxeqn{\cL_q=\cases{
 4\cT_q,&$q=0$;\cr
 4\left(1+{P\over S}\right)\cT_q,&$q=\pm2$.\cr}}}
This proves \polyrel\ at generic kinematics.
Since $q_{\rm tot}^2$ has eigenvalue zero on the neutral Ward sector
and eigenvalue four on the charged Ward sectors, the two relations
in \ratios\ can be combined into the single operator relation \master.
By linearity this relation holds for arbitrary external polarizations,
since both kinematic functionals vanish on all other charge sectors.

This also explains why the original relation \oldrel\ does not
select a direction in the singlet multiplicity space in the $gh^3$
and $gh\phi^2$ channels. In the former, the neutral singlet contributes
only at total charge zero, while the charge-four singlet gives only
forbidden total charges $\pm4$. In the latter, the two dilatons can
compensate the massive charge, and only total charge zero survives
for either singlet. Thus \oldrel\ holds for every linear combination
in both channels. With an odd number of dilatons, both singlets
instead have exclusively charged Ward support.


\newsubsec\twoformselectionsec Additional polarization selection rules

At fixed generic momenta, the kinematic factors must
be scalars under the stabilizer algebra ${\frak so}(7)$
of the four momenta.
Let $R$ denote the massive representation of
${\frak so}(9)$, and let $R_2,R_3,R_4$ denote the
massless representations of ${\frak so}(8)$.

For a nonvanishing amplitude, the tensor product
\eqn\stabilizersinglet{
 \left.R\right|_{\so(7)}
 \otimes\left.R_2\right|_{\so(7)}
 \otimes\left.R_3\right|_{\so(7)}
 \otimes\left.R_4\right|_{\so(7)}
}
must contain a singlet.
Equivalently, the branching of the massive
representation must contain at least one irreducible
representation dual to one appearing in the tensor
product of the three massless polarizations.
Since all irreducible representations of
${\frak so}(7)$ are self-dual\foot{The highest weight of the dual of an irreducible
representation of highest weight $\lambda$ is
$-w_0\lambda$, where $w_0$ is the longest Weyl group
element. For the Lie algebras of type $B_n$ one has
$w_0=-{\bf1}$, so all irreducible representations
are self-dual. See section 3.11 and Theorem E of \Samelson.}, this amounts to
requiring that the two decompositions have at least
one irreducible representation in common.
This is a necessary condition for a nonvanishing
amplitude, independently of the supersymmetry charge
selection rule \ward.

For the massless polarizations relevant to our
discussion, the branching rules from $\so(8)$
to $\so(7)$ are
\eqnn\masslessbranching
$$\eqalignno{
 \hbox{Dilaton:}\qquad
 \irrep1_{[0000]}&\longrightarrow
 \irrep1_{[000]},&\masslessbranching\cr
 \hbox{Graviton:}\qquad
 \irrep{35}_{[2000]}&\longrightarrow
 \irrep{27}_{[200]}\oplus\irrep7_{[100]}
 \oplus\irrep1_{[000]},\cr
 \hbox{Two-form:}\qquad
 \irrep{28}_{[0100]}&\longrightarrow
 \irrep{21}_{[010]}\oplus\irrep7_{[100]}.\cr
}$$
Consequently, for a nonvanishing amplitude with three
dilatons, the branching of the massive representation
must contain the singlet $\irrep1$. With one graviton
and two dilatons, it must contain at least one of the
representations $\irrep1$, $\irrep7$ or $\irrep{27}$,
whereas with one two-form and two dilatons it must
contain either $\irrep7$ or $\irrep{21}$.
For channels involving several gravitons or two-forms,
the analogous condition involves their tensor-product
decompositions under~${\frak so}(7)$.

For completeness, some explicit branching rules from $\so(9)$ to
$\so(7)$ are
\eqnn\branching
$$\eqalignno{
 \irrep1_{[0000]}&\longrightarrow
 \irrep1_{[000]},&\branching\cr
 \noalign{\smallskip}
 \irrep9_{[1000]}&\longrightarrow
 2(\irrep1_{[000]})\oplus\irrep7_{[100]},\cr
 \noalign{\smallskip}
 \irrep{44}_{[2000]}&\longrightarrow
 3(\irrep1_{[000]})\oplus2(\irrep7_{[100]})
 \oplus\irrep{27}_{[200]},\cr
 \noalign{\smallskip}
 \irrep{126}_{[0002]}&\longrightarrow
 3(\irrep{35}_{[002]})\oplus\irrep{21}_{[010]},\cr
 \noalign{\smallskip}
 \irrep{495}_{[0200]}&\longrightarrow
 \irrep1_{[000]}\oplus2(\irrep7_{[100]})
 \oplus\irrep{21}_{[010]}
 \oplus3(\irrep{27}_{[200]})\cr
 \noalign{\penalty10000}
 &\qquad\oplus2(\irrep{105}_{[110]})
 \oplus\irrep{168}_{[020]},\cr
 \noalign{\smallskip}
 \irrep{924}_{[1002]}&\longrightarrow
 2(\irrep{21}_{[010]})\oplus6(\irrep{35}_{[002]})
 \oplus\irrep{105}_{[110]}
 \oplus3(\irrep{189}_{[102]}),\cr
 \noalign{\smallskip}
 \irrep{2772}_{[0102]}&\longrightarrow
 \irrep{21}_{[010]}\oplus3(\irrep{35}_{[002]})
 \oplus2(\irrep{105}_{[110]})
 \oplus\irrep{168}_{[020]}\cr
 \noalign{\penalty10000}
 &\qquad\oplus6(\irrep{189}_{[102]})
 \oplus3(\irrep{378}_{[012]}).\cr
}$$

\newsubsubsec\Youngrulesec Selection rules from the Young diagram

We can infer
some of these restrictions without decomposing the massive representation
explicitly. Let $\lambda=(\lambda_1,\lambda_2,\lambda_3,\lambda_4)$
be its highest weight in orthogonal coordinates, so that the
$\lambda_i$ are the row lengths of its Young diagram (see Corollary 10.2.11 of \GoodmanWallach).
The successive
branchings $\so(9)\supset\so(8)\supset\so(7)$ are governed by
orthogonal interlacing \MolevGT. Denoting the intermediate $\so(8)$ and final $\so(7)$
highest weights by $\mu$ and $\nu$, respectively, we have
\eqnn\orthogonalinterlace
$$\eqalignno{
 \lambda_1&\geq\mu_1\geq\lambda_2\geq\mu_2
 \geq\lambda_3\geq\mu_3\geq\lambda_4\geq|\mu_4|,
 &\orthogonalinterlace\cr
 \mu_1&\geq\nu_1\geq\mu_2\geq\nu_2
 \geq\mu_3\geq\nu_3\geq|\mu_4|.\cr
}$$
\medskip
\item{$\bullet$}
For three dilatons $\phi^3$ the required representation of $\so(7)$ is the
singlet, $\nu=(0,0,0)$. The second line of \orthogonalinterlace\
then requires $\mu_2=\mu_3=\mu_4=0$, and the first line implies
$\lambda_3=0$. Conversely, if $\lambda_3=0$, we can choose
$\mu=(\lambda_2,0,0,0)$ and $\nu=(0,0,0)$. Therefore
\eqn\singletSevenCriterion{
 {\bf1}\subset\left.R\right|_{SO(7)}
 \quad\Longleftrightarrow\quad\lambda_3=0.
}
A necessary condition for a nonvanishing $\phi^3$ amplitude
is thus that the {\it Young diagram of the massive polarization have
at most two rows}.

For example, consider the massive representations
\eqn\threeDilatonYoung{
 \irrep{84}_{[0010]}=\yng(1,1,1),\qquad
 \irrep{924}_{[1002]}=\yng(2,1,1,1),\qquad
 \irrep{1980}_{[0020]}=\yng(2,2,2),\qquad
 \irrep{2457}_{[2010]}=\yng(3,1,1).
}
Each diagram has more than two rows, so neither kinematic factor
can be nonzero in the $\phi^3$ channel for any embedding of these
representations. In particular, for their neutral NS--NS copies,
\eqn\threeDilatonLorentzZeros{
 \cT(v_{R{\rm s}}^{[0]}\phi^3)=\cL(v_{R{\rm s}}^{[0]}\phi^3)=0,
 \qquad R=84,924,1980,2457.
}

\item{$\bullet$} For one graviton and two dilatons $h\phi^2$, the massless branching
\masslessbranching\ requires a massive component with
$\nu=(j,0,0)$ for $j=0,1,2$. The second line of
\orthogonalinterlace\ implies $\mu_3=\mu_4=0$ and
$j\geq\mu_2$, while the first requires
$\lambda_4=0$ and $\mu_2\geq\lambda_3$. Hence
$\lambda_3\leq2$ and $\lambda_4=0$. Conversely, when these
conditions hold, the choice $\mu=(\lambda_1,\lambda_3,0,0)$
and $\nu=(\lambda_3,0,0)$ satisfies both interlacing inequalities.
Thus
\eqn\oneGravitonCriterion{
 \left.R\right|_{\so(7)}\hbox{ contains }{\bf1},\ {\bf7}
 \hbox{ or }{\bf27}
 \quad\Longleftrightarrow\quad
 \lambda_4=0,\quad\lambda_3\leq2.
}
In particular, at the first massive level a {\it Young diagram with four
rows cannot contribute to $h\phi^2$}.

For example, the representations
\eqn\oneGravitonYoung{
 \irrep{126}_{[0002]}=\yng(1,1,1,1),\qquad
 \irrep{924}_{[1002]}=\yng(2,1,1,1)
}
both have four rows. The $h\phi^2$ channel therefore vanishes for
any embedding of either representation, without computing its branching.
In particular, for the two symmetric NS--NS polarizations of
absolute charge two,
\eqn\oneTwoSixZero{
 \cT(v_{R{\rm s}}^{[2]}h\phi^2)=\cL(v_{R{\rm s}}^{[2]}h\phi^2)=0,
 \qquad R=126,924.
}
These zeros follow from Lorentz invariance alone, even though the
charge selection rule allows the charged Ward sectors.

\noindent The criteria
\singletSevenCriterion\ and \oneGravitonCriterion\ determine whether
Lorentz invariance permits a contraction; they do not by themselves
ensure that a particular supersymmetric kinematic tensor realizes it.

\newsubsubsec\addwardsec Additional restrictions from the charged Ward tensors

The preceding discussion tells us that the $\irrep{495}=\yng(2,2)$
can couple to three dilatons, as far as Lorentz invariance
is concerned, because its Young diagram contains two rows.
However, this does not tell us whether the amplitude
belongs to the neutral or charged Ward sector.
Nor does it distinguish the two massive polarizations
$v_{495{\rm s}}^{[0]}$ and $v_{495{\rm s}}^{[2]}$.

To answer these questions, we need to recall the
explicit form of the three Ward tensors derived in
section~\wardsec.
In particular, the Ward tensor of total charge $-2$
is proportional to $\delta^{16}(Q)$.
Its simple Grassmann structure imposes restrictions
beyond those obtained from the common momentum
stabilizer.

\paragraph{Three dilatons and the ${\bf495}$}
Consider the configuration
\eqn\fourNineFiveState{
 X=v_{495{\rm s}}^{[0]}\phi_2\phi_3\phi_4.
}
According to the general rule \chargegeneral, the neutral massive polarization has Grassmann degree
eight, while a real massless dilaton is a superposition of
states of degrees zero and eight accounting for its charge of ${\pm}2$.
The only contributions to the charged Ward tensor
$\delta^{16}(Q)$ therefore have Grassmann degrees
\eqn\fourNineFiveDegrees{
 (n_1,n_2,n_3,n_4)=(8,8,0,0),\quad
 (8,0,8,0),\quad (8,0,0,8).
}
In each case, only the massive leg and one dilaton
supply Grassmann variables to $\delta^{16}(Q)$.
Consequently, the polarization dependence of this
Ward tensor is determined by the spinor maps associated
with these two momenta. The remaining momenta can enter
the overall scalar coefficient function, but supply
no additional polarization tensors.
The relevant stabilizer algebra is therefore
${\frak so}(8)$, which leaves these two momenta
invariant, rather than ${\frak so}(7)$.

The eight Grassmann variables of the dilaton saturate
its eight-dimensional spinor subspace in $\delta^{16}(Q)$.
The remaining eight variables are supplied by the massive
state and transform as
\eqn\fourNineFiveExterior{
 \Lambda^8\irrep8_{s,c}=\irrep1.
}
Thus the charged Ward tensor can only probe an
$\so(8)$ singlet of the massive polarization\foot{
A similar analysis of the first line of
\orthogonalinterlace\ shows that an irreducible
representation of $\so(9)$ contains an $\so(8)$
singlet if and only if $\lambda_2=0$, i.e., its
Young diagram has at most one row.}.
However, the branching rule
\eqn\fourNineFiveBranching{
 \irrep{495}_{[0200]}\longrightarrow
 \irrep{300}_{[0200]}\oplus
 \irrep{160}_{[1100]}\oplus
 \irrep{35}_{[2000]}
}
contains no singlet, unlike its branching to $\so(7)$
in \branching.
The conjugate Ward tensor of degree twenty-four
vanishes for the same reason, whereas the neutral
Ward tensor of degree twenty is excluded by
Grassmann-degree counting. Thus both kinematic factors
vanish on $v_{495{\rm s}}^{[0]}\phi^3$.
Among the eight neutral massive NS--NS representations,
only the ${\bf1}$, ${\bf44}$ and ${\bf450}$ pass the
charged Ward-tensor criterion for three dilatons.

The situation is different for $v_{495{\rm s}}^{[2]}\phi^3$.
The massive polarization is now a superposition of
states of Grassmann degrees four and twelve. The only
allowed distributions, up to permutations of the
massless legs, are
\eqn\fourNineFiveChargedDegrees{
 (n_1,n_2,n_3,n_4)=(4,8,8,0),\qquad(12,8,0,0).
}
Hence only the neutral Ward tensor of degree twenty
can contribute. Unlike $\delta^{16}(Q)$, this tensor
contains the invariant four-form of the residual
$\so(7)$ spinor space in \wardscalarpolynomial.
The residual variables depend on the Ward algebra of
all four legs, so the preceding $\so(8)$ singlet restriction
does not apply.
In particular, the $\irrep{35}_{[2000]}$ in
\fourNineFiveBranching\ branches further as
\eqn\fourNineFiveSinglet{
 \irrep{35}_{[2000]}\longrightarrow
 \irrep{27}_{[200]}\oplus
 \irrep7_{[100]}\oplus
 \irrep1_{[000]}.
}
A scalar coupling to three dilatons is therefore not
excluded. This explains why the vanishing argument for
the neutral massive polarization does not extend to the
charged one, even though both have the same Young diagram.
It is consistent with the unrestricted entry for the
$\irrep{495}$ in the last row of \results: the neutral
amplitude relation holds for every linear combination,
with a common zero at $z_{495}=-27/5$.
In contrast, the corresponding unrestricted entry for
the $\irrep{924}$ arises because both kinematic factors
vanish for the entire multiplicity space.

\paragraph{Two dilatons and one two-form}
Having determined that the massive polarization
$g^{(2772)}$ of \massiveoneloop\ has absolute charge
$Q=1$, we now know that the configuration
$g^{(2772)}b_0\phi^2$ can in principle probe both
the neutral and charged Ward sectors, since
\eqn\twodilatontotalcharge{
 q_{\rm tot}=\pm1\pm1\pm2\pm2.
}
Why then was this configuration found to satisfy
the neutral relation in equation (5.5) of
\massiveoneloop?

The charged degree-sixteen Ward tensor can only probe
an $\so(8)$ adjoint of the massive polarization.
To see this, the allowed Grassmann degrees on the
four legs are
\eqn\bdilatondegrees{
 (n_1,n_2,n_3,n_4)=(6,2,8,0),\quad
 (6,2,0,8),\quad(10,6,0,0).
}
In the first two cases the eight variables of one dilaton
saturate its rank-eight spinor subspace in
$\delta^{16}(Q)$. The six massive variables are projected
onto the remaining eight-dimensional spinor space of the
$\so(8)$ fixing the dilaton momentum. In the last case,
Hodge duality in the sixteen-dimensional massive spinor
space reduces the degree-ten coefficient to the exterior
product of the six two-form variables, for the $\so(8)$
fixing its momentum. In both cases the representation
probed is
\eqn\bdilatonspinorexterior{
 \Lambda^6{\bf8}_{s,c}\simeq
 \Lambda^2{\bf8}_{s,c}\simeq{\bf28}.
}
The highest weight of the ${\bf2772}$ is $(2,2,1,1)$.
The interlacing rule \orthogonalinterlace\ requires
$\lambda_3\geq\mu_3\geq\lambda_4$, hence $\mu_3=1$.
The ${\bf2772}$ cannot therefore contain the $\so(8)$
adjoint of highest weight $(1,1,0,0)$. Consequently,
the charged Ward tensor of degree sixteen vanishes,
as does its conjugate of degree twenty-four. This
explains why only the neutral relation survives.

Interestingly, the same argument applies to the
antisymmetric ${\bf924}$ of highest weight $(2,1,1,1)$,
predicting an additional configuration satisfying the
neutral relation which was absent from equation (5.5)
of \massiveoneloop.

Both configurations are allowed by Lorentz invariance.
Indeed, by \masslessbranching\ the massless two-form
branches under $\so(7)$ as
${\bf28}\to{\bf21}\oplus{\bf7}$, while \branching\
shows that the ${\bf2772}$ and ${\bf924}$ contain
one and two copies of the adjoint ${\bf21}$,
respectively. Since ${\bf21}\otimes{\bf21}$ contains
a singlet and the two dilatons are themselves singlets,
neither amplitude is required to vanish by Lorentz
invariance.

\newsubsubsec\chargedcompletenesssec Classification of the exclusively charged NS--NS channels

Combining the 24 massive polarizations in \introchannels\
with the ten massless configurations in \lrchanneltable\
and imposing the coefficient-exchange selection rule
\lrselection\ and the charge selection rule \ward,
we find 31 configurations for which only the charged
Ward sectors can contribute, counting massless
configurations up to simultaneous relabelling.
Of these, seven give identically vanishing kinematic
factors: six are excluded by Lorentz invariance according
to the Young-diagram criteria of section~\Youngrulesec,
and the seventh, $v_{495{\rm s}}^{[0]}\phi^3$, is excluded
by the absence of an $\so(8)$ singlet in
\fourNineFiveBranching.
The complete enumeration is given in
\tabref\chargedcandidates.

\midtable\chargedcandidates{
\halign{\strut\hfil$#$\hfil\quad&\hfil$#$\hfil\quad&
 $#$\hfil\quad&$#$\hfil\quad&\hfil$#$\hfil\cr
 \hbox{Massless}&Q&\hbox{Candidate }R&\hbox{Excluded }R&
 \hbox{Remaining}\cr
 \noalign{\hrule\smallskip}
 h^3&2&44,126,231,495,924&\hbox{--}&5\cr
 h^2\phi&0&1,44,84,450,495,924,1980,2457&\hbox{--}&8\cr
 h^2\phi&4&1&\hbox{--}&1\cr
 h\phi^2&2&44,126,231,495,924&126,924&3\cr
 \phi^3&0&1,44,84,450,495,924,1980,2457&84,495,924,1980,2457&3\cr
 \phi^3&4&1&\hbox{--}&1\cr
 h^2b_0&3&36,84&\hbox{--}&2\cr
 hb_0^2&4&1&\hbox{--}&1\cr
 \noalign{\smallskip\hrule\smallskip}
 \multispan4\hfil\hbox{Total}\hfil&24\cr
 }
}{
 The 31 NS--NS configurations selected exclusively by the charged
 Ward sectors by coefficient-exchange symmetry and charge counting. The massive
 polarization is $v_{R{\rm s}}^{[Q]}$ in every row except $h^2b_0$,
 where it is $v_{R{\rm a}}^{[3]}$. The excluded representations give
 identically vanishing kinematic factors: six exclusions follow from
 the $\so(7)$ branching criteria, and $v_{495{\rm s}}^{[0]}\phi^3$
 is excluded by the charged Ward tensor. The 24 remaining configurations
 have nonvanishing components.
}
\noindent The preceding arguments explain all seven zeros without
evaluating the pure spinor brackets. The nonvanishing of
the remaining 24 configurations is established by the
component calculations in section~\chargedchecksec.
Channels allowing both neutral and charged total charges
are not included in this classification.

\newnewsec\selectionsec New amplitude relations

The central consequence of \master\ is that the
proportionality between the tree-level and one-loop
kinematic factors extends beyond the polarization
configurations satisfying the original relation
\oldrel. While the momentum polynomial in \oldrel\
is appropriate to the neutral sector, a different
polynomial is required in the charged sector.
The remarkable feature is that this polynomial
is universal throughout the charged sector,
independently of the external polarizations.

Knowing the charges of the external states allows us to
determine which of the two relations in \ratios\ the
kinematic factors of a configuration selected exclusively
by one Ward sector must satisfy. However, the relation
may be satisfied trivially if both kinematic factors
vanish identically. In fact, we have shown in
section~\chargedcompletenesssec\ that seven of the
31 exclusively charged NS--NS configurations give rise
to such common zeros. It remains to establish that the
relation is nontrivial for each of the remaining
24 configurations by explicitly computing their
kinematic factors. This is the subject of the following
subsection.

\newsubsec\chargedchecksec Neutral and charged relations for NS--NS amplitudes

The 24 exclusively charged NS--NS configurations surviving
the selection rules in \chargedcandidates\ have nonvanishing
kinematic factors, as established by explicit component calculations.
\midtable\chargedchecks{
\halign{\strut
 \hfil$#$\hfil\qquad&$#$\hfil\cr
 \hbox{Massless polarizations}&\hbox{Massive polarizations}\cr
 \noalign{\hrule\smallskip}
 h^3&v_{44{\rm s}}^{[2]},\ v_{126{\rm s}}^{[2]},\ v_{231{\rm s}}^{[2]},\ v_{495{\rm s}}^{[2]},\ v_{924{\rm s}}^{[2]}\cr
 \noalign{\smallskip}
 h^2\phi&v_{1{\rm s}}^{[0]},\ v_{44{\rm s}}^{[0]},\ v_{84{\rm s}}^{[0]},\ v_{450{\rm s}}^{[0]},\ v_{495{\rm s}}^{[0]},\cr
 &v_{924{\rm s}}^{[0]},\ v_{1980{\rm s}}^{[0]},\ v_{2457{\rm s}}^{[0]},\ v_{1{\rm s}}^{[4]}\cr
 \noalign{\smallskip}
 h\phi^2&v_{44{\rm s}}^{[2]},\ v_{231{\rm s}}^{[2]},\ v_{495{\rm s}}^{[2]}\cr
 \noalign{\smallskip}
 \phi^3&v_{1{\rm s}}^{[0]},\ v_{44{\rm s}}^{[0]},\ v_{450{\rm s}}^{[0]},\ v_{1{\rm s}}^{[4]}\cr
 \noalign{\smallskip}
 h^2b_0&v_{36{\rm a}}^{[3]},\ v_{84{\rm a}}^{[3]}\cr
 \noalign{\smallskip}
 hb_0^2&v_{1{\rm s}}^{[4]}\cr
 }
}{
 NS--NS polarization configurations nontrivially satisfying the charged
 relation \chargedrelation. The nonvanishing of both kinematic
 factors has been established by explicit component calculations.
}
\noindent For every configuration $X$ in \chargedchecks, we find
the charged relation
\eqn\chargedrelation{
S\cL(X)=4(S+P)\cT(X).
}
To extend the classification of polarizations in (5.5) of
\massiveoneloop, we apply the same reasoning to the neutral
relation
\eqn\neutralrelation{
\cL(X)=4\cT(X).
}
Charge counting and coefficient-exchange symmetry
select 27 configurations for which only the neutral Ward
sector can contribute. Of these,
$v_{924{\rm s}}^{[0]}h\phi^2$, $v_{126{\rm s}}^{[2]}\phi^3$
and $v_{924{\rm s}}^{[2]}\phi^3$ vanish by the Young-diagram
criteria of section~\Youngrulesec, leaving 24 nonvanishing
configurations.

Two additional configurations,
$v_{924{\rm a}}^{[1]}\phi^2b_0$ and
$v_{2772{\rm a}}^{[1]}\phi^2b_0$, admit both neutral and
charged contributions by charge counting. However, as
explained in section~\addwardsec, their charged contributions
vanish. We therefore obtain a total of 26 nonvanishing
configurations satisfying the neutral relation,
collected in \tabref\neutralchecks.
\midtable\neutralchecks{
\halign{\strut
 \hfil$#$\hfil\qquad&$#$\hfil\cr
 \hbox{Massless polarizations}&\hbox{Massive polarizations}\cr
 \noalign{\hrule\smallskip}
 h^3&v_{1{\rm s}}^{[0]},\ v_{44{\rm s}}^{[0]},\ v_{84{\rm s}}^{[0]},\ v_{450{\rm s}}^{[0]},\ v_{495{\rm s}}^{[0]},\cr
 &v_{924{\rm s}}^{[0]},\ v_{1980{\rm s}}^{[0]},\ v_{2457{\rm s}}^{[0]}\cr
 \noalign{\smallskip}
 h^2\phi&v_{44{\rm s}}^{[2]},\ v_{126{\rm s}}^{[2]},\ v_{231{\rm s}}^{[2]},\ v_{495{\rm s}}^{[2]},\ v_{924{\rm s}}^{[2]}\cr
 \noalign{\smallskip}
 h\phi^2&v_{1{\rm s}}^{[0]},\ v_{44{\rm s}}^{[0]},\ v_{84{\rm s}}^{[0]},\ v_{450{\rm s}}^{[0]},\ v_{495{\rm s}}^{[0]},\cr
 &v_{1980{\rm s}}^{[0]},\ v_{2457{\rm s}}^{[0]},\ v_{1{\rm s}}^{[4]}\cr
 \noalign{\smallskip}
 \phi^3&v_{44{\rm s}}^{[2]},\ v_{231{\rm s}}^{[2]},\ v_{495{\rm s}}^{[2]}\cr
 \noalign{\smallskip}
 \phi^2b_0&v_{924{\rm a}}^{[1]},\ v_{2772{\rm a}}^{[1]}\cr
 }
}{
NS--NS polarization configurations nontrivially satisfying the
neutral relation \neutralrelation. These results complete the analysis
initiated in equation (5.5) of \massiveoneloop.
}

\newsubsec\mixedchecks Relations coupling NS--NS and R--R amplitudes

An external state need not belong exclusively to a single total-charge
sector. In such cases \master\ predicts relations involving amplitudes
with different external polarizations.

Let $X$ be an NS--NS configuration
with an even number of odd-charge legs, and let $Y$ be obtained by
replacing all these legs by their R--R partners, keeping all momenta
and tensor polarizations fixed. For a massive leg $w$ of absolute
charge $Q$ the partner is defined in \rrpartnerdef; for the massless
two-form it is $C_0$ as in \masslesscharges. Their covariant expressions
are given in section~\rrpartnerapp\ and appendix~\masslesspolapp,
respectively. The replacement of each odd-charge leg preserves its
$\mathsf P$ eigenvalue by \paritychargealgebra, so $X$ and $Y$
have the same simultaneous coefficient-exchange eigenvalue.
Their total worldsheet parity also agrees, since the number of
replaced legs is even.

On the Ward support the rotation $e^{i\pi q_{\rm tot}/2}$ has eigenvalues
$+1$ in the neutral sector and $-1$ in the charged sector. On an
absolute-charge-one (three) NS--NS state it produces minus (plus) its
R--R partner, on an absolute-charge-two state it gives a minus sign,
and on absolute-charge-zero or four states it is the identity. Thus
\eqn\mixedrotation{e^{i\pi q_{\rm tot}/2}X=\sigma Y,\qquad
 \sigma=(-1)^{n_1+n_2},}
where $n_j$ counts legs of absolute charge $j$. On the Ward support the neutral and charged
projections are represented by
\eqn\Xsdefs{X_{\rm n}={1\over2}(X+\sigma Y),\qquad
 X_{\rm c}={1\over2}(X-\sigma Y).}
By linearity, the new coupled relations arising from \ratios\ are consequently
\eqnn\rrmeasuredzero
$$\eqalignno{
 \cL(X)+\sigma\cL(Y)&=4[\cT(X)+\sigma\cT(Y)],&\rrmeasuredzero\cr
 S[\cL(X)-\sigma\cL(Y)]&=4(S+P)[\cT(X)-\sigma\cT(Y)].\cr}$$
These identities involve both tree-level and one-loop kinematic factors
of amplitudes in the two sectors. In particular, a single purely NS--NS
amplitude need not obey either of the simple proportionality relations.

\paragraph{Example: two gravitons and one two-form}
Take
\eqn\mixedtensorexample{X=w\otimes h_2\otimes h_3\otimes b_4,\qquad
 Y=\rho(w)\otimes h_2\otimes h_3\otimes C_4,}
with $q^2w=w$. Each factor here is a closed-string polarization,
itself a tensor product or a sum of tensor products of open-string
polarizations. The two charge-one legs contribute $2X$ to
$q_{\rm tot}^2X$, whereas the cross term is
\eqnn\mixedtensorcross
$$\eqalignno{
 2q_1q_4 X&=2(qw)\otimes h_2\otimes h_3\otimes(qb_4)
 &\mixedtensorcross\cr
 &=2(i\rho(w))\otimes h_2\otimes h_3\otimes(iC_4)=-2Y,
}$$
where we used \rrpartnerdef\ and \masslesscharges.
Therefore
\eqnn\mixedaction
$$\eqalignno{q_{\rm tot}^2X&=2X-2Y,&\mixedaction\cr
 q_{\rm tot}^2Y&=2Y-2X.\cr}$$
In this example the master \master\ relation becomes
\eqnn\mixedtest
$$\eqalignno{S\cL(X)&=(4S+2P)\cT(X)-2P\cT(Y),&\mixedtest\cr
 S\cL(Y)&=(4S+2P)\cT(Y)-2P\cT(X).\cr}$$

\paragraph{Nonvanishing coupled relations} We have generated the
fermionic components of the tree scalar and one-loop vector
from their pure spinor superspace expressions, for all even assignments
of fermions to the four open-string legs.
To form the closed factors we use the massive
polarization maps in section~\rrpartnerapp\ and the massless substitutions
in appendix~\masslesspolapp.
We use the
direct product of the two open-string wavefunctions on each leg,
both for the massive vector-spinors in \rrcoefficienttensor\ and
for the massless gluinos in \appendmasslessRR.

We first consider a massive state $w=v_{R{\rm s}}^{[Q]}$ with even
absolute charge and set
\eqn\evenmixedstates{
 X=w\otimes d_2\otimes b_3\otimes b_4,\qquad
 Y=w\otimes d_2\otimes C_3\otimes C_4,
}
where $d_2=h_2$ or $\phi_2$. The configurations in \tabref\evenmixedtable\
have both neutral and charged projections nonvanishing. For all seven
rows, the two expressions in \rrmeasuredzero\ are satisfied, non-trivially.
\midtable\evenmixedtable{
\halign{\strut\hfil$#$\hfil\qquad&\hfil$#$\hfil\qquad&\hfil$#$\hfil\cr
 w&d_2&\sigma\cr\noalign{\hrule\smallskip}
 v_{2457{\rm s}}^{[0]}&h_2&+1\cr
 v_{924{\rm s}}^{[0]}&h_2&+1\cr
 v_{2457{\rm s}}^{[0]}&\phi_2&-1\cr
 v_{924{\rm s}}^{[0]}&\phi_2&-1\cr
 v_{924{\rm s}}^{[2]}&h_2&-1\cr
 v_{924{\rm s}}^{[2]}&\phi_2&+1\cr
 v_{1{\rm s}}^{[4]}&\phi_2&-1\cr
}}{Coupled configurations \evenmixedstates\ with an even-charge massive
NS--NS state. Both relations in \rrmeasuredzero\ have been verified
symbolically, with nonzero neutral and charged components.}

For a massive state of odd absolute charge set
$w=v_{R{\rm a}}^{[Q]}$ and $\rho(w)=\rho_{R{\rm a}}^{[Q]}$.
The corresponding states $X,Y$ are specified in
\tabref\nsnstable. For all these twenty pairs, exact
component evaluations establish that neither side of
either equation in \rrmeasuredzero\ vanishes identically.

Taking linear combinations of the two equations in
\rrmeasuredzero, we obtain the equivalent system
\eqnn\mixedtreecheck
\eqnn\mixedloopcheck
$$\eqalignno{
 S\cL(X)&=(4S+2P)\cT(X)-2\sigma P\cT(Y),
 &\mixedtreecheck\cr
 S\cL(Y)&=(4S+2P)\cT(Y)-2\sigma P\cT(X).
 &\mixedloopcheck\cr}$$
The first relation involves only the R--R tree-level
kinematic factor and the two NS--NS kinematic factors.
For all twenty pairs in \tabref\nsnstable, we have verified
\mixedtreecheck\ symbolically for general kinematics and
\mixedloopcheck\ numerically at exact physical momentum
configurations.
\midtable\nsnstable{
\halign{\strut\hfil$#$\hfil\quad&\hfil$#$\hfil\quad&
 \hfil$#$\hfil\quad&\hfil$#$\hfil\cr
 Q&R&\hbox{Light states in }X&\sigma\cr
 \noalign{\hrule\smallskip}
 1&36,84,231,594,910,924,2457,2772&h^2b_0&+1\cr
 1&84,231,594,910,924,2457,2772&h\phi b_0&-1\cr
 1&2457&\phi^2b_0&+1\cr
 3&36,84&h\phi b_0&+1\cr
 3&36,84&\phi^2b_0&-1\cr
}}{Coupled configurations with $w=v_{R{\rm a}}^{[Q]}$ on the
massive leg of $X$ and $\rho_{R{\rm a}}^{[Q]}$ on the
massive leg of $Y$. The massless $b_0$ in $X$ is replaced
by its R--R partner $C_0$ in $Y$, while $h$ and $\phi$
are unchanged. For all twenty pairs, \mixedtreecheck\
has been verified symbolically and \mixedloopcheck\
numerically.}

\newsubsec\axionrelations Relations involving axions

\paragraph{Two axions and one two-form}
Consider the amplitudes with external polarizations
\eqn\axionpairtensor{
 v_{R{\rm a}}^{[1]}\phi_2\phi_3 b_4,\qquad
 v_{R{\rm a}}^{[1]}a_2a_3 b_4,
}
where $a_j$ denotes the R--R axion, and the two amplitudes have the
same momenta and massive and massless two-form polarizations.
The eight possible representations $R$ of the massive polarization are
${\bf36},{\bf84},{\bf231},{\bf594},{\bf910},{\bf924},{\bf2457}$ and
${\bf2772}$.
Why should the difference of these two amplitudes satisfy a simpler
relation than the individual amplitudes? By \masslesscharges,
the complex scalar polarizations $\phi\pm ia$ have charges $\pm2$.
In particular,
\eqn\axionpaircharge{
 \phi_2\phi_3-a_2a_3
 ={1\over2}\big[(\phi_2+ia_2)(\phi_3+ia_3)
             +(\phi_2-ia_2)(\phi_3-ia_3)\big].
}
Thus the difference carries only charges $\pm4$. Together with the
absolute charge one of both the massive state and the two-form,
its possible total charges are $\pm2,\pm4,\pm6$.
Of these only $\pm2$ are allowed by \ward. By multilinearity of
the kinematic factors and the charged relation in \ratios,
we therefore obtain the following prediction,
\eqn\rrAxionDifference{
 S\big[\cL(v_{R{\rm a}}^{[1]}\phi_2\phi_3 b_4)
       -\cL(v_{R{\rm a}}^{[1]}a_2a_3 b_4)\big]
=4(S+P)\big[\cT(v_{R{\rm a}}^{[1]}\phi_2\phi_3 b_4)
       -\cT(v_{R{\rm a}}^{[1]}a_2a_3 b_4)\big].
}
This relation holds for all eight representations,
\eqn\axionrelationreps{R=36,84,231,594,910,924,2457,2772.}
We have verified it symbolically using FORM by calculating the tree
and one-loop kinematic factors of the two amplitudes independently
and subtracting the two sides of \rrAxionDifference. The residual
vanishes for arbitrary physical polarization tensors and Mandelstam
invariants in each of the eight representations.
The relation is nontrivial for six of them: the component calculations
establish the following distinction, for both $F=\cT$ and $F=\cL$,
\eqnn\axiondifferencespectrum
$$\eqalignno{
 F(v_{R{\rm a}}^{[1]}\phi_2\phi_3 b_4)-F(v_{R{\rm a}}^{[1]}a_2a_3 b_4)
 &\not\equiv0,\quad\hbox{for }R=36,84,231,594,910,2457, &\axiondifferencespectrum\cr
 F(v_{R{\rm a}}^{[1]}\phi_2\phi_3 b_4)-F(v_{R{\rm a}}^{[1]}a_2a_3 b_4)
 &=0,\quad\hbox{for }R=924,2772.\cr}$$
In the last two cases the absence of the ${\bf28}$ in the branching
of the massive representation to $\so(8)$ explains the vanishing of the
charged difference, as shown in \bdilatonspinorexterior\ and
\orthogonalinterlace. The individual amplitudes do not vanish;
instead they obey the neutral relation. The component calculations give,
for $R=924,2772$,
\eqnn\axionneutralequality
$$\eqalignno{
 \cT(v_{R{\rm a}}^{[1]}\phi_2\phi_3 b_4)
 &=\cT(v_{R{\rm a}}^{[1]}a_2a_3 b_4),&\axionneutralequality\cr
 \cL(v_{R{\rm a}}^{[1]}\phi_2\phi_3 b_4)
 &=\cL(v_{R{\rm a}}^{[1]}a_2a_3 b_4)
 =4\cT(v_{R{\rm a}}^{[1]}\phi_2\phi_3 b_4).\cr}$$

\paragraph{Three scalar polarizations}
Consider either of the two massive singlets $v_{1{\rm s}}^{[0]}$ and
$v_{1{\rm s}}^{[4]}$ in \singletlines, together with three massless
scalars. For each of them we calculate the four amplitudes
with light polarizations $\phi_2\phi_3\phi_4$, $a_2a_3\phi_4$,
$a_2\phi_3a_4$ and $\phi_2a_3a_4$. Each amplitude is supported
only in the charged Ward sectors: the sum of the three light charges
is $\pm2$ or $\pm6$, and adding a massive charge zero or $\pm4$
cannot give total charge zero. Hence all eight configurations obey
the charged relation individually.

There is a further restriction on their linear combination
\eqn\axionDagain{
 D_F(v_{1{\rm s}}^{[Q]})=F(v_{1{\rm s}}^{[Q]}\phi_2\phi_3\phi_4)
 -F(v_{1{\rm s}}^{[Q]}a_2a_3\phi_4)
 -F(v_{1{\rm s}}^{[Q]}a_2\phi_3a_4)
 -F(v_{1{\rm s}}^{[Q]}\phi_2a_3a_4),
}
where $F=\cT,\cL$ and $Q=0,4$.
Indeed, the combination of massless polarizations is
\eqnn\threeaxioncharge
$$\eqalignno{
 &\phi_2\phi_3\phi_4-a_2a_3\phi_4-a_2\phi_3a_4-\phi_2a_3a_4
 &\threeaxioncharge\cr
 &\quad={1\over2}\big[(\phi_2+ia_2)(\phi_3+ia_3)(\phi_4+ia_4)
+(\phi_2-ia_2)(\phi_3-ia_3)(\phi_4-ia_4)\big].\cr}$$
This has only charges $\pm6$. For $v_{1{\rm s}}^{[0]}$ it cannot
contribute to any of the three Ward tensors. For $v_{1{\rm s}}^{[4]}$,
the massive charge $\mp4$ can compensate the light charge $\pm6$
to leave total charge $\pm2$. We therefore predict that
$D_{\cT}(v_{1{\rm s}}^{[0]})=D_{\cL}(v_{1{\rm s}}^{[0]})=0$,
whereas the differences for $v_{1{\rm s}}^{[4]}$ obey the charged
relation and are not excluded by charge counting.

\paragraph{Explicit scalar kinematic factors}
The four tree and four one-loop factors for each singlet can be computed
independently. To display the resulting polynomials, define
\eqn\axionMandelstams{
 x=-2\ap s_{23},\qquad y=-2\ap s_{24},\qquad z=-2\ap s_{34},
}
so that $x+y+z=1$. We use the two common symmetric polynomials
\eqnn\axionpolynomials
$$\eqalignno{
 f_0&=(1-xy-yz-zx)^2-4xyz,&\axionpolynomials\cr
 f_4&=(1-xy-yz-zx)^2+2xyz.\cr}$$
For the charge-zero massive singlet the tree factors are
\eqnn\axionindividualtrees
$$\eqalignno{
 \cT(v_{1{\rm s}}^{[0]}\phi_2\phi_3\phi_4)&={S\over38400\ap^4}f_0,&\axionindividualtrees\cr
 \cT(v_{1{\rm s}}^{[0]}a_2a_3\phi_4)&={S\over38400\ap^4}\big[f_0-(1-x)^4\big],\cr
 \cT(v_{1{\rm s}}^{[0]}a_2\phi_3a_4)&={S\over38400\ap^4}\big[f_0-(1-y)^4\big],\cr
 \cT(v_{1{\rm s}}^{[0]}\phi_2a_3a_4)&={S\over38400\ap^4}\big[f_0-(1-z)^4\big].\cr
}$$
The independent one-loop calculation gives
\eqnn\axionindividualloops
$$\eqalignno{
 \cL(v_{1{\rm s}}^{[0]}\phi_2\phi_3\phi_4)&={4(S+P)\over38400\ap^4}f_0,&\axionindividualloops\cr
 \cL(v_{1{\rm s}}^{[0]}a_2a_3\phi_4)&={4(S+P)\over38400\ap^4}\big[f_0-(1-x)^4\big],\cr
 \cL(v_{1{\rm s}}^{[0]}a_2\phi_3a_4)&={4(S+P)\over38400\ap^4}\big[f_0-(1-y)^4\big],\cr
 \cL(v_{1{\rm s}}^{[0]}\phi_2a_3a_4)&={4(S+P)\over38400\ap^4}\big[f_0-(1-z)^4\big].\cr
}$$
For the charge-four massive singlet the tree factors are
\eqnn\axionindividualtreesFour
$$\eqalignno{
 \cT(v_{1{\rm s}}^{[4]}\phi_2\phi_3\phi_4)&={S\over12800\ap^4}f_4,&\axionindividualtreesFour\cr
 \cT(v_{1{\rm s}}^{[4]}a_2a_3\phi_4)&={S\over12800\ap^4}\big[f_4-1-x^4\big],\cr
 \cT(v_{1{\rm s}}^{[4]}a_2\phi_3a_4)&={S\over12800\ap^4}\big[f_4-1-y^4\big],\cr
 \cT(v_{1{\rm s}}^{[4]}\phi_2a_3a_4)&={S\over12800\ap^4}\big[f_4-1-z^4\big].\cr
}$$
The independent one-loop calculation gives
\eqnn\axionindividualloopsFour
$$\eqalignno{
 \cL(v_{1{\rm s}}^{[4]}\phi_2\phi_3\phi_4)&={4(S+P)\over12800\ap^4}f_4,&\axionindividualloopsFour\cr
 \cL(v_{1{\rm s}}^{[4]}a_2a_3\phi_4)&={4(S+P)\over12800\ap^4}\big[f_4-1-x^4\big],\cr
 \cL(v_{1{\rm s}}^{[4]}a_2\phi_3a_4)&={4(S+P)\over12800\ap^4}\big[f_4-1-y^4\big],\cr
 \cL(v_{1{\rm s}}^{[4]}\phi_2a_3a_4)&={4(S+P)\over12800\ap^4}\big[f_4-1-z^4\big].\cr
}$$
These expressions use the unnormalized scalar polarizations of
\masslessdilatonsubstitution\ and \appendmasslessRR\ with unit scalar
coefficients. In particular the charged relation holds for each of the
eight pairs of tree and loop factors separately, not only for their
linear combinations.

Substitution into \axionDagain\ gives, using $x+y+z=1$,
\eqnn\axionpolysums
$$\eqalignno{
 (1-x)^4+(1-y)^4+(1-z)^4&=2f_0,&\axionpolysums\cr
 3+x^4+y^4+z^4&=2f_4+2.\cr}$$
Hence the explicit tree and loop differences are
\eqnn\axionsummary
$$\eqalignno{
 D_{\cT}(v_{1{\rm s}}^{[0]})&=D_{\cL}(v_{1{\rm s}}^{[0]})=0,&\axionsummary\cr
 D_{\cT}(v_{1{\rm s}}^{[4]})&={S\over6400\ap^4},\qquad
 D_{\cL}(v_{1{\rm s}}^{[4]})={S+P\over1600\ap^4}.\cr}$$
Thus the charge-zero singlet gives the predicted cancellation among
four generally nonzero amplitudes, while for the charge-four singlet
both differences are nonzero at generic kinematics. In particular,
\eqnn\axionchargedsinglet
$$\eqalignno{
 S\big[&\cL(v_{1{\rm s}}^{[4]}\phi_2\phi_3\phi_4)
       -\cL(v_{1{\rm s}}^{[4]}a_2a_3\phi_4)
       -\cL(v_{1{\rm s}}^{[4]}a_2\phi_3a_4)
       -\cL(v_{1{\rm s}}^{[4]}\phi_2a_3a_4)\big]&\axionchargedsinglet\cr
 =4(S+P)\big[&\cT(v_{1{\rm s}}^{[4]}\phi_2\phi_3\phi_4)
       -\cT(v_{1{\rm s}}^{[4]}a_2a_3\phi_4)
       -\cT(v_{1{\rm s}}^{[4]}a_2\phi_3a_4)
       -\cT(v_{1{\rm s}}^{[4]}\phi_2a_3a_4)\big].\cr}$$
The component calculations thus verify both the individual
relations and the additional prediction from the charge content of
the three-scalar combination.

\newsubsec\rrthreetwoforms Amplitude relations with up to four R--R polarizations

Consider the NS--NS amplitude with three massless two-forms,
$v_{R{\rm a}}^{[Q]}b_2b_3b_4$. The massive NS--NS polarizations in
this discussion are precisely those of odd absolute charge,
\eqnn\fourrreps
$$\eqalignno{
 Q=1:&\quad R=36,84,231,594,910,924,2457,2772,&\fourrreps\cr
 Q=3:&\quad R=36,84.\cr}$$
Applying the charge operator twice can convert the massive polarization
and one massless two-form into their R--R partners, or convert two of
the massless two-forms into their R--R partners. A further pair of charge transformations can reach an amplitude with four R--R polarizations. We will
therefore consider the following eight configurations, with the same
momenta and corresponding tensor coefficients in all of them:
\eqnn\rrfourlegstensor
$$\eqalignno{
 &v_{R{\rm a}}^{[Q]}b_2b_3b_4,
 \qquad\rho_{R{\rm a}}^{[Q]}C_2C_3C_4,&\rrfourlegstensor\cr
 &\rho_{R{\rm a}}^{[Q]}C_2b_3b_4,
 \qquad v_{R{\rm a}}^{[Q]}b_2C_3C_4,\cr
 &\rho_{R{\rm a}}^{[Q]}b_2C_3b_4,
 \qquad v_{R{\rm a}}^{[Q]}C_2b_3C_4,\cr
 &\rho_{R{\rm a}}^{[Q]}b_2b_3C_4,
 \qquad v_{R{\rm a}}^{[Q]}C_2C_3b_4.\cr}$$
Here $C_j$ denotes the R--R two-form partner of $b_j$.
Both $v_{R{\rm a}}^{[Q]}$ and $b_j$ are antisymmetric under
coefficient exchange by construction. Since $[\mathsf P,q]=0$,
their R--R partners have the same exchange eigenvalue $-1$.
The fourfold product therefore has eigenvalue $+1$.

\paragraph{Action of the square of the total charge}
To derive the amplitude relations, recall that
\eqnn\rrdoublets
$$\eqalignno{
 qv_{R{\rm a}}^{[Q]}&=iQ\rho_{R{\rm a}}^{[Q]},\qquad
 q\rho_{R{\rm a}}^{[Q]}=-iQv_{R{\rm a}}^{[Q]},&\rrdoublets\cr
 qb_j&=iC_j,\qquad qC_j=-ib_j.\cr}$$
The charge is an even operator, so the operators on different external
legs commute. Expanding the square in \master\ gives
\eqn\rrbbbsquare{
 q_{\rm tot}^2=q_1^2+q_2^2+q_3^2+q_4^2
 +2(q_1q_2+q_1q_3+q_1q_4+q_2q_3+q_2q_4+q_3q_4).
}
The four diagonal terms give $Q^2+3$ times the original polarization,
namely $4$ for $Q=1$ and $12$ for $Q=3$. For example, the term
$2q_1q_2$ acting on the purely NS--NS configuration gives
\eqnn\fourrrcross
$$\eqalignno{
 2q_1q_2(v_{R{\rm a}}^{[Q]}b_2b_3b_4)
 &=2(iQ\rho_{R{\rm a}}^{[Q]})(iC_2)b_3b_4
 =-2Q\rho_{R{\rm a}}^{[Q]}C_2b_3b_4,&\fourrrcross\cr
 2q_2q_3(v_{R{\rm a}}^{[Q]}b_2b_3b_4)
 &=2v_{R{\rm a}}^{[Q]}(iC_2)(iC_3)b_4
 =-2v_{R{\rm a}}^{[Q]}C_2C_3b_4.\cr}$$
If one of the two affected legs is already in its R--R partner, the
product of phases instead has positive sign, for example
\eqn\fourrrcrossmixed{
 2q_2q_3(\rho_{R{\rm a}}^{[Q]}C_2b_3b_4)
 =2\rho_{R{\rm a}}^{[Q]}(-ib_2)(iC_3)b_4
 =2\rho_{R{\rm a}}^{[Q]}b_2C_3b_4.
}
In particular the complete action on the purely NS--NS configuration is
\eqnn\fourrrqns
$$\eqalignno{
 q_{\rm tot}^2(v_{R{\rm a}}^{[Q]}b_2b_3b_4)
 &=(Q^2+3)v_{R{\rm a}}^{[Q]}b_2b_3b_4&\fourrrqns\cr
 &\quad-2Q(\rho_{R{\rm a}}^{[Q]}C_2b_3b_4
          +\rho_{R{\rm a}}^{[Q]}b_2C_3b_4
          +\rho_{R{\rm a}}^{[Q]}b_2b_3C_4)\cr
 &\quad-2(v_{R{\rm a}}^{[Q]}C_2C_3b_4
          +v_{R{\rm a}}^{[Q]}C_2b_3C_4
          +v_{R{\rm a}}^{[Q]}b_2C_3C_4).\cr}$$
Substituting this result into \master\ and using the linearity of
$\cT$ gives the first of the following amplitude relations. The
same calculation for the purely R--R configuration gives the second.
\eqnn\fourrrrel
$$\eqalignno{
 &S\cL(v_{R{\rm a}}^{[Q]}b_2b_3b_4)&\fourrrrel\cr
 &\quad=[4S+(Q^2+3)P]\cT(v_{R{\rm a}}^{[Q]}b_2b_3b_4)\cr
 &\qquad-2QP\big[\cT(\rho_{R{\rm a}}^{[Q]}C_2b_3b_4)+\cT(\rho_{R{\rm a}}^{[Q]}b_2C_3b_4)
+\cT(\rho_{R{\rm a}}^{[Q]}b_2b_3C_4)\big]\cr
 &\qquad-2P\big[\cT(v_{R{\rm a}}^{[Q]}C_2C_3b_4)+\cT(v_{R{\rm a}}^{[Q]}C_2b_3C_4)
+\cT(v_{R{\rm a}}^{[Q]}b_2C_3C_4)\big].\cr
}$$
\eqnn\fourrrrelRR
$$\eqalignno{
 &S\cL(\rho_{R{\rm a}}^{[Q]}C_2C_3C_4)&\fourrrrelRR\cr
 &\quad=[4S+(Q^2+3)P]\cT(\rho_{R{\rm a}}^{[Q]}C_2C_3C_4)\cr
 &\qquad-2QP\big[\cT(v_{R{\rm a}}^{[Q]}b_2C_3C_4)+\cT(v_{R{\rm a}}^{[Q]}C_2b_3C_4)
+\cT(v_{R{\rm a}}^{[Q]}C_2C_3b_4)\big]\cr
 &\qquad-2P\big[\cT(\rho_{R{\rm a}}^{[Q]}b_2b_3C_4)+\cT(\rho_{R{\rm a}}^{[Q]}b_2C_3b_4)
+\cT(\rho_{R{\rm a}}^{[Q]}C_2b_3b_4)\big].\cr
}$$
These equations couple the purely NS--NS and purely R--R amplitudes
separately to the same six amplitudes with two R--R legs. The factors
$Q^2+3$ and $2Q$ retain the distinction between the massive charge-one
and charge-three states. For the remaining six configurations, the
mixed signs illustrated in \fourrrcrossmixed\ give the following
relations. First, for the two configurations with R--R legs $1,2$
and $3,4$, respectively, we obtain
\eqnn\fourrrrelOneTwo
$$\eqalignno{
 &S\cL(\rho_{R{\rm a}}^{[Q]}C_2b_3b_4)&\fourrrrelOneTwo\cr
 &\quad=[4S+(Q^2+3)P]\cT(\rho_{R{\rm a}}^{[Q]}C_2b_3b_4)\cr
 &\qquad-2QP\big[\cT(v_{R{\rm a}}^{[Q]}b_2b_3b_4)-\cT(v_{R{\rm a}}^{[Q]}C_2C_3b_4)
 -\cT(v_{R{\rm a}}^{[Q]}C_2b_3C_4)\big]\cr
 &\qquad+2P\big[\cT(\rho_{R{\rm a}}^{[Q]}b_2C_3b_4)+\cT(\rho_{R{\rm a}}^{[Q]}b_2b_3C_4)
-\cT(\rho_{R{\rm a}}^{[Q]}C_2C_3C_4)\big].\cr
}$$
\eqnn\fourrrrelThreeFour
$$\eqalignno{
 &S\cL(v_{R{\rm a}}^{[Q]}b_2C_3C_4)&\fourrrrelThreeFour\cr
 &\quad=[4S+(Q^2+3)P]\cT(v_{R{\rm a}}^{[Q]}b_2C_3C_4)\cr
 &\qquad-2QP\big[\cT(\rho_{R{\rm a}}^{[Q]}C_2C_3C_4)-\cT(\rho_{R{\rm a}}^{[Q]}b_2b_3C_4)
 -\cT(\rho_{R{\rm a}}^{[Q]}b_2C_3b_4)\big]\cr
 &\qquad+2P\big[\cT(v_{R{\rm a}}^{[Q]}C_2b_3C_4)+\cT(v_{R{\rm a}}^{[Q]}C_2C_3b_4)
-\cT(v_{R{\rm a}}^{[Q]}b_2b_3b_4)\big].\cr
}$$
For R--R legs $1,3$ and $2,4$, the relations are
\eqnn\fourrrrelOneThree
$$\eqalignno{
 &S\cL(\rho_{R{\rm a}}^{[Q]}b_2C_3b_4)&\fourrrrelOneThree\cr
 &\quad=[4S+(Q^2+3)P]\cT(\rho_{R{\rm a}}^{[Q]}b_2C_3b_4)\cr
 &\qquad+2QP\big[\cT(v_{R{\rm a}}^{[Q]}C_2C_3b_4)-\cT(v_{R{\rm a}}^{[Q]}b_2b_3b_4)
+\cT(v_{R{\rm a}}^{[Q]}b_2C_3C_4)\big]\cr
 &\qquad+2P\big[\cT(\rho_{R{\rm a}}^{[Q]}C_2b_3b_4)-\cT(\rho_{R{\rm a}}^{[Q]}C_2C_3C_4)
+\cT(\rho_{R{\rm a}}^{[Q]}b_2b_3C_4)\big].\cr
}$$
\eqnn\fourrrrelTwoFour
$$\eqalignno{
 &S\cL(v_{R{\rm a}}^{[Q]}C_2b_3C_4)&\fourrrrelTwoFour\cr
 &\quad=[4S+(Q^2+3)P]\cT(v_{R{\rm a}}^{[Q]}C_2b_3C_4)\cr
 &\qquad+2QP\big[\cT(\rho_{R{\rm a}}^{[Q]}b_2b_3C_4)-\cT(\rho_{R{\rm a}}^{[Q]}C_2C_3C_4)
+\cT(\rho_{R{\rm a}}^{[Q]}C_2b_3b_4)\big]\cr
 &\qquad+2P\big[\cT(v_{R{\rm a}}^{[Q]}b_2C_3C_4)-\cT(v_{R{\rm a}}^{[Q]}b_2b_3b_4)
+\cT(v_{R{\rm a}}^{[Q]}C_2C_3b_4)\big].\cr
}$$
Finally, for R--R legs $1,4$ and $2,3$, we obtain
\eqnn\fourrrrelOneFour
$$\eqalignno{
 &S\cL(\rho_{R{\rm a}}^{[Q]}b_2b_3C_4)&\fourrrrelOneFour\cr
 &\quad=[4S+(Q^2+3)P]\cT(\rho_{R{\rm a}}^{[Q]}b_2b_3C_4)\cr
 &\qquad+2QP\big[\cT(v_{R{\rm a}}^{[Q]}C_2b_3C_4)+\cT(v_{R{\rm a}}^{[Q]}b_2C_3C_4)
-\cT(v_{R{\rm a}}^{[Q]}b_2b_3b_4)\big]\cr
 &\qquad-2P\big[\cT(\rho_{R{\rm a}}^{[Q]}C_2C_3C_4)-\cT(\rho_{R{\rm a}}^{[Q]}C_2b_3b_4)
-\cT(\rho_{R{\rm a}}^{[Q]}b_2C_3b_4)\big].\cr
}$$
\eqnn\fourrrrelTwoThree
$$\eqalignno{
 &S\cL(v_{R{\rm a}}^{[Q]}C_2C_3b_4)&\fourrrrelTwoThree\cr
 &\quad=[4S+(Q^2+3)P]\cT(v_{R{\rm a}}^{[Q]}C_2C_3b_4)\cr
 &\qquad+2QP\big[\cT(\rho_{R{\rm a}}^{[Q]}b_2C_3b_4)+\cT(\rho_{R{\rm a}}^{[Q]}C_2b_3b_4)
 -\cT(\rho_{R{\rm a}}^{[Q]}C_2C_3C_4)\big]\cr
 &\qquad-2P\big[\cT(v_{R{\rm a}}^{[Q]}b_2b_3b_4)-\cT(v_{R{\rm a}}^{[Q]}b_2C_3C_4)
-\cT(v_{R{\rm a}}^{[Q]}C_2b_3C_4)\big].\cr
}$$

\paragraph{Relations between complementary NS--NS and R--R configurations}
The eight identities just derived are not the only useful way to
present the amplitude relations. We can also pair the configurations
in \rrfourlegstensor\ as written on the same line, because they are
related by replacing every external polarization by its charge partner.
To see why this gives simpler relations, consider the rotation
$\exp(i\pi q/2)$ on a single leg. From \rrdoublets,
\eqnn\fourrrrotations
$$\eqalignno{
 e^{i\pi q/2}b_j&=-C_j,\qquad e^{i\pi q/2}C_j=b_j,&\fourrrrotations\cr
 e^{i\pi q/2}v_{R{\rm a}}^{[1]}&=-\rho_{R{\rm a}}^{[1]},\qquad
 e^{i\pi q/2}\rho_{R{\rm a}}^{[1]}=v_{R{\rm a}}^{[1]},\cr
 e^{i\pi q/2}v_{R{\rm a}}^{[3]}&=\rho_{R{\rm a}}^{[3]},\qquad
 e^{i\pi q/2}\rho_{R{\rm a}}^{[3]}=-v_{R{\rm a}}^{[3]}.\cr}$$
For example, the rotation of the full external state gives
\eqnn\fourrrrotated
$$\eqalignno{
 e^{i\pi q_{\rm tot}/2}(v_{R{\rm a}}^{[1]}b_2b_3b_4)
 &=\rho_{R{\rm a}}^{[1]}C_2C_3C_4,&\fourrrrotated\cr
 e^{i\pi q_{\rm tot}/2}(v_{R{\rm a}}^{[3]}b_2b_3b_4)
 &=-\rho_{R{\rm a}}^{[3]}C_2C_3C_4.\cr}$$
The sign is the same for the other complementary pairs, since each
configuration contains an even number of R--R legs. On the Ward support,
this rotation has eigenvalue $+1$ for total charge zero and $-1$ for
charges $\pm2$. Thus for massive charge one, adding the two
complementary configurations isolates the neutral contribution, and
subtracting them isolates the charged one. For massive charge three
these roles are interchanged. This argument concerns the contributions
to the kinematic factors: the other total-charge sectors are killed
by the Ward identities, not by the rotation itself.

Applying the two relations in \ratios\ to each pair therefore gives
the following relations for the eight massive charge-one representations
in \fourrreps. First, the purely NS--NS and purely R--R amplitudes satisfy
\eqnn\fourrrsimple
$$\eqalignno{
\cL(v_{R{\rm a}}^{[1]}b_2b_3b_4)+\cL(\rho_{R{\rm a}}^{[1]}C_2C_3C_4)
 &=4\big[\cT(v_{R{\rm a}}^{[1]}b_2b_3b_4)+\cT(\rho_{R{\rm a}}^{[1]}C_2C_3C_4)\big],&\fourrrsimple\cr
 S\big[\cL(v_{R{\rm a}}^{[1]}b_2b_3b_4)-\cL(\rho_{R{\rm a}}^{[1]}C_2C_3C_4)\big]
 &=4(S+P)\big[\cT(v_{R{\rm a}}^{[1]}b_2b_3b_4)-\cT(\rho_{R{\rm a}}^{[1]}C_2C_3C_4)\big].\cr
}$$
The three pairs of amplitudes with two R--R legs satisfy, respectively,
\eqnn\fourrrcomplementOneSecond
$$\eqalignno{
\cL(\rho_{R{\rm a}}^{[1]}C_2b_3b_4)+\cL(v_{R{\rm a}}^{[1]}b_2C_3C_4)
 &=4\big[\cT(\rho_{R{\rm a}}^{[1]}C_2b_3b_4)+\cT(v_{R{\rm a}}^{[1]}b_2C_3C_4)\big], &\fourrrcomplementOneSecond\cr
S\big[\cL(\rho_{R{\rm a}}^{[1]}C_2b_3b_4)-\cL(v_{R{\rm a}}^{[1]}b_2C_3C_4)\big]
 &=4(S+P)\big[\cT(\rho_{R{\rm a}}^{[1]}C_2b_3b_4)-\cT(v_{R{\rm a}}^{[1]}b_2C_3C_4)\big].\cr
}$$
\eqnn\fourrrcomplementOneThird
$$\eqalignno{
 \cL(\rho_{R{\rm a}}^{[1]}b_2C_3b_4)+\cL(v_{R{\rm a}}^{[1]}C_2b_3C_4)
 &=4\big[\cT(\rho_{R{\rm a}}^{[1]}b_2C_3b_4)+\cT(v_{R{\rm a}}^{[1]}C_2b_3C_4)\big], &\fourrrcomplementOneThird\cr
 S\big[\cL(\rho_{R{\rm a}}^{[1]}b_2C_3b_4)-\cL(v_{R{\rm a}}^{[1]}C_2b_3C_4)\big]
 &=4(S+P)\big[\cT(\rho_{R{\rm a}}^{[1]}b_2C_3b_4)-\cT(v_{R{\rm a}}^{[1]}C_2b_3C_4)\big].\cr
}$$
\eqnn\fourrrcomplementOneFourth
$$\eqalignno{
 \cL(\rho_{R{\rm a}}^{[1]}b_2b_3C_4)+\cL(v_{R{\rm a}}^{[1]}C_2C_3b_4)
 &=4\big[\cT(\rho_{R{\rm a}}^{[1]}b_2b_3C_4)+\cT(v_{R{\rm a}}^{[1]}C_2C_3b_4)\big], &\fourrrcomplementOneFourth\cr
 S\big[\cL(\rho_{R{\rm a}}^{[1]}b_2b_3C_4)-\cL(v_{R{\rm a}}^{[1]}C_2C_3b_4)\big]
 &=4(S+P)\big[\cT(\rho_{R{\rm a}}^{[1]}b_2b_3C_4)-\cT(v_{R{\rm a}}^{[1]}C_2C_3b_4)\big].\cr
}$$
For the massive charge-three representations $R=36,84$ the minus
combination is now neutral and the plus combination is charged:
\eqnn\fourrrcomplementThreeFirst
$$\eqalignno{
 \cL(v_{R{\rm a}}^{[3]}b_2b_3b_4)-\cL(\rho_{R{\rm a}}^{[3]}C_2C_3C_4)
 &=4\big[\cT(v_{R{\rm a}}^{[3]}b_2b_3b_4)-\cT(\rho_{R{\rm a}}^{[3]}C_2C_3C_4)\big], &\fourrrcomplementThreeFirst\cr
 S\big[\cL(v_{R{\rm a}}^{[3]}b_2b_3b_4)+\cL(\rho_{R{\rm a}}^{[3]}C_2C_3C_4)\big]
 &=4(S+P)\big[\cT(v_{R{\rm a}}^{[3]}b_2b_3b_4)+\cT(\rho_{R{\rm a}}^{[3]}C_2C_3C_4)\big].\cr
}$$
\eqnn\fourrrcomplementThreeSecond
$$\eqalignno{
 \cL(\rho_{R{\rm a}}^{[3]}C_2b_3b_4)-\cL(v_{R{\rm a}}^{[3]}b_2C_3C_4)
 &=4\big[\cT(\rho_{R{\rm a}}^{[3]}C_2b_3b_4)-\cT(v_{R{\rm a}}^{[3]}b_2C_3C_4)\big], &\fourrrcomplementThreeSecond\cr
 S\big[\cL(\rho_{R{\rm a}}^{[3]}C_2b_3b_4)+\cL(v_{R{\rm a}}^{[3]}b_2C_3C_4)\big]
 &=4(S+P)\big[\cT(\rho_{R{\rm a}}^{[3]}C_2b_3b_4)+\cT(v_{R{\rm a}}^{[3]}b_2C_3C_4)\big].\cr
}$$
\eqnn\fourrrcomplementThreeThird
$$\eqalignno{
 \cL(\rho_{R{\rm a}}^{[3]}b_2C_3b_4)-\cL(v_{R{\rm a}}^{[3]}C_2b_3C_4)
 &=4\big[\cT(\rho_{R{\rm a}}^{[3]}b_2C_3b_4)-\cT(v_{R{\rm a}}^{[3]}C_2b_3C_4)\big], &\fourrrcomplementThreeThird\cr
 S\big[\cL(\rho_{R{\rm a}}^{[3]}b_2C_3b_4)+\cL(v_{R{\rm a}}^{[3]}C_2b_3C_4)\big]
 &=4(S+P)\big[\cT(\rho_{R{\rm a}}^{[3]}b_2C_3b_4)+\cT(v_{R{\rm a}}^{[3]}C_2b_3C_4)\big].\cr
}$$
\eqnn\fourrrcomplementThreeFourth
$$\eqalignno{
 \cL(\rho_{R{\rm a}}^{[3]}b_2b_3C_4)-\cL(v_{R{\rm a}}^{[3]}C_2C_3b_4)
 &=4\big[\cT(\rho_{R{\rm a}}^{[3]}b_2b_3C_4)-\cT(v_{R{\rm a}}^{[3]}C_2C_3b_4)\big], &\fourrrcomplementThreeFourth\cr
 S\big[\cL(\rho_{R{\rm a}}^{[3]}b_2b_3C_4)+\cL(v_{R{\rm a}}^{[3]}C_2C_3b_4)\big]
 &=4(S+P)\big[\cT(\rho_{R{\rm a}}^{[3]}b_2b_3C_4)+\cT(v_{R{\rm a}}^{[3]}C_2C_3b_4)\big].\cr
}$$

\paragraph{Component checks of the coupled relations}
For each of the ten massive polarizations in \fourrreps\ we have
calculated the eight tree and eight one-loop factors of
\rrfourlegstensor\ independently, including the loop involving four
R--R states. The latter uses the four-fermion component of the vectorial
BRST invariant and is not inferred from the master relation.
All eight relations following from the square of the
total charge, as well as the neutral and charged
relations for each of the four pairs of polarizations
displayed in the four rows of \rrfourlegstensor,
have been verified numerically.
In particular, none of the 160 kinematic factors
nor any of their neutral and charged projections
vanishes identically.
We also tested the Ward support independently: since only total charges
$0,\pm2$ can contribute, the functionals $F=\cT,\cL$ must annihilate
$q_{\rm tot}^2(q_{\rm tot}^2-4)$ acting on any of the eight external
configurations. These identities are also satisfied at all the
kinematic configurations considered above.
The additional factor $q_{\rm tot}^2-4$ in this test is not a
second dynamical relation; the polynomial vanishes at eigenvalues zero and four, but is nonzero
at every other charge-squared eigenvalue. The test thus checks the
absence of the forbidden charge sectors in the computed functionals.

\paragraph{Relations involving only a massive NS--NS polarization}
A subset of the above calculation can be simplified further by
combining the three massless two-forms into states of definite total
light charge, without replacing the massive NS--NS polarization by
its R--R partner. This is useful because the resulting relations
can be verified symbolically using just the chiral components with
zero or two massless fermions, instead of the more demanding
four-fermion components.

In analogy with the axion combinations, $b_j\pm iC_j$ have charge
$\pm1$. The half-sum of the products with all three signs equal is
\eqnn\lightalignedstate
$$\eqalignno{
 &b_2b_3b_4-C_2C_3b_4-C_2b_3C_4-b_2C_3C_4&\lightalignedstate\cr
 &\quad={1\over2}\big[(b_2+iC_2)(b_3+iC_3)(b_4+iC_4)
+(b_2-iC_2)(b_3-iC_3)(b_4-iC_4)\big].\cr}$$
Its charge content is $\pm3$. For a massive charge-one polarization
this gives total charges $\pm2,\pm4$, leaving only the charged Ward
sectors. It follows that all eight representations with $Q=1$ in
\fourrreps\ satisfy the new relation
\eqnn\lightchargeidentities
$$\eqalignno{
 S\big[&\cL(v_{R{\rm a}}^{[1]}b_2b_3b_4)
       -\cL(v_{R{\rm a}}^{[1]}C_2C_3b_4)
       -\cL(v_{R{\rm a}}^{[1]}C_2b_3C_4)
       -\cL(v_{R{\rm a}}^{[1]}b_2C_3C_4)\big]&\lightchargeidentities\cr
 =4(S+P)\big[&\cT(v_{R{\rm a}}^{[1]}b_2b_3b_4)
       -\cT(v_{R{\rm a}}^{[1]}C_2C_3b_4)
       -\cT(v_{R{\rm a}}^{[1]}C_2b_3C_4)
       -\cT(v_{R{\rm a}}^{[1]}b_2C_3C_4)\big].\cr}$$
For $v_{36{\rm a}}^{[3]}$ and $v_{84{\rm a}}^{[3]}$, the same
combination gives total charges $0,\pm6$, so only the neutral
Ward sector contributes. The corresponding identity is, for $R=36,84$,
\eqnn\lightchargeneutral
$$\eqalignno{
 &\cL(v_{R{\rm a}}^{[3]}b_2b_3b_4)
       -\cL(v_{R{\rm a}}^{[3]}C_2C_3b_4)
 \quad-\cL(v_{R{\rm a}}^{[3]}C_2b_3C_4)
       -\cL(v_{R{\rm a}}^{[3]}b_2C_3C_4)&\lightchargeneutral\cr
 &=4\big[\cT(v_{R{\rm a}}^{[3]}b_2b_3b_4)
       -\cT(v_{R{\rm a}}^{[3]}C_2C_3b_4)
 -\cT(v_{R{\rm a}}^{[3]}C_2b_3C_4)
       -\cT(v_{R{\rm a}}^{[3]}b_2C_3C_4)\big].\cr}$$
There are three further independent combinations, obtained by
choosing the sign of one light charge opposite to the other two and
adding the charge-conjugate product. For example, the half-sum of
$(b_2-iC_2)(b_3+iC_3)(b_4+iC_4)$ and its opposite-sign counterpart
is $b_2b_3b_4+C_2C_3b_4+C_2b_3C_4-b_2C_3C_4$.
Each of these three light combinations carries only charges $\pm1$.
With a charge-three massive state they can contribute only to total
charge $\pm2$ on the Ward support. The three resulting charged
relations, for $R=36,84$, are
\eqnn\lightchargeoppositeTwo
$$\eqalignno{
 S\big[&\cL(v_{R{\rm a}}^{[3]}b_2b_3b_4)+\cL(v_{R{\rm a}}^{[3]}C_2C_3b_4)
 +\cL(v_{R{\rm a}}^{[3]}C_2b_3C_4)-\cL(v_{R{\rm a}}^{[3]}b_2C_3C_4)\big]&\lightchargeoppositeTwo\cr
 =4(S+P)\big[&\cT(v_{R{\rm a}}^{[3]}b_2b_3b_4)+\cT(v_{R{\rm a}}^{[3]}C_2C_3b_4)
 +\cT(v_{R{\rm a}}^{[3]}C_2b_3C_4)-\cT(v_{R{\rm a}}^{[3]}b_2C_3C_4)\big].\cr
}$$
\eqnn\lightchargeoppositeThree
$$\eqalignno{
 S\big[&\cL(v_{R{\rm a}}^{[3]}b_2b_3b_4)+\cL(v_{R{\rm a}}^{[3]}C_2C_3b_4)
 -\cL(v_{R{\rm a}}^{[3]}C_2b_3C_4)+\cL(v_{R{\rm a}}^{[3]}b_2C_3C_4)\big]&\lightchargeoppositeThree\cr
 =4(S+P)\big[&\cT(v_{R{\rm a}}^{[3]}b_2b_3b_4)+\cT(v_{R{\rm a}}^{[3]}C_2C_3b_4)
-\cT(v_{R{\rm a}}^{[3]}C_2b_3C_4)+\cT(v_{R{\rm a}}^{[3]}b_2C_3C_4)\big].\cr
}$$
\eqnn\lightchargeoppositeFour
$$\eqalignno{
 S\big[&\cL(v_{R{\rm a}}^{[3]}b_2b_3b_4)-\cL(v_{R{\rm a}}^{[3]}C_2C_3b_4)
 +\cL(v_{R{\rm a}}^{[3]}C_2b_3C_4)+\cL(v_{R{\rm a}}^{[3]}b_2C_3C_4)\big]&\lightchargeoppositeFour\cr
 =4(S+P)\big[&\cT(v_{R{\rm a}}^{[3]}b_2b_3b_4)-\cT(v_{R{\rm a}}^{[3]}C_2C_3b_4)
+\cT(v_{R{\rm a}}^{[3]}C_2b_3C_4)+\cT(v_{R{\rm a}}^{[3]}b_2C_3C_4)\big].\cr
}$$
The same three combinations for a charge-one massive state can in
general probe both neutral and charged Ward sectors, so we do not
claim the charged relation for them.

The eight relations \lightchargeidentities\ for massive charge one,
and the four relations for each of the two massive charge-three
representations, give sixteen identities in total. All sixteen have
been verified using component expansions.
Nonzero exact component evaluations establish that
these tests are nontrivial.

\newnewsec\discussionsec Conclusions

We have derived a unified relation \master\ between the tree-level
and one-loop kinematic factors of four-point amplitudes involving
one first-massive state and three massless states of the type IIB
superstring. The supersymmetry Ward identities allow precisely one
scalar Ward tensor in each of the total-charge sectors $0$ and $\pm2$.
Consequently the two kinematic factors are proportional in each of
these sectors, with a ratio independent of the external polarizations.
The original relation \oldrel\ of \massiveoneloop\ is recovered in the neutral sector,
whereas the charged sectors require the momentum polynomial $S(S+P)$
in place of $S^2$ in \polyrel.

The determination of the charges of the complete first-massive bosonic
spectrum makes this result predictive. In particular, the charge-squared
operator selects definite linear combinations of the embeddings of
irreducible representations of multiplicity two within a fixed
coefficient-exchange sector. The hermiticity of the charge explains the
orthogonality of the massive polarizations selected by the original
relation in the physical inner product. Additional selection rules,
obtained from the momentum stabilizer and the Grassmann structure of
the charged Ward tensors, explain why certain components vanish or receive
contributions only from the neutral Ward sector.

Knowing the charge assignments allows us to identify external states
for which the new charged relation holds without adjusting any
relative coefficients of the massive polarizations. Section~\selectionsec\
collects 24 nonvanishing NS--NS configurations obeying this relation.
Of the 31 configurations selected exclusively by the charged sectors
by charge and coefficient-exchange symmetry, the other seven are excluded by
Lorentz invariance or by the structure of the charged Ward tensor.
In particular, the Young-diagram criteria in
\singletSevenCriterion\ and \oneGravitonCriterion, together with
the absence of an $SO(8)$ singlet in \fourNineFiveBranching, explain
all these zeros without computing the individual kinematic factors.
The 26 NS--NS configurations satisfying the neutral relation are
collected in \tabref\neutralchecks. Their explicit component verification,
including the Young identities of the massive polarization tensors,
completes the analysis initiated in equation (5.5) of \massiveoneloop\
in terms of the charge eigenstates of the massive polarizations.

The charge-partner map preserves the eigenvalue of $\mathsf P$ and
reverses worldsheet parity by \paritychargealgebra. It provides compact
covariant expressions for all sixteen charged massive R--R polarizations.
We have
obtained general symbolic checks of the coupled relations for seven
configurations with an even-charge massive state and of the two-axion
relations for all eight charge-one representations. In the scalar
channels the individual tree and loop factors are compact Mandelstam
polynomials. We have also established sixteen light-charge projection
identities symbolically and tested the full eight-state coupled system
for all ten odd-charge massive polarizations at exact physical momentum
points. The nonvanishing examples illustrate the scope of the general
relation without requiring a full symbolic reduction of every component.
The reusable component expressions retain the freedom to choose arbitrary
physical external polarizations.

\paragraph{Classification of the Ward tensors} A systematic study
of the restriction of the three scalar Ward tensors to the
irreducible polarization spaces would be of interest.
Since the coefficient functions in the allowed charge sectors are
generically nonzero, such a classification could determine which
polarization configurations have nonvanishing neutral or charged
projections without evaluating the pure spinor component expansions.
In particular, it could extend the classification of the exclusively
charged NS--NS configurations to channels with mixed charge content
and to the R--R polarizations.

\paragraph{Massive scalar vertices}
It would be interesting to compare the NS--NS and R--R
components of $v_\pm$ in \dytwistnorm\ with those of the twisted
first-massive scalar vertex used in the study of holographic
three-point functions of short operators
\refs{\MinahanShort,\BargheerMinahanPereira}.

\paragraph{Higher massive levels} A natural extension of the
present analysis is to investigate amplitudes involving states at
higher massive levels. In particular, the similarities between
the superspace equations of motion of the first- and second-massive
open-string superfields constructed in \HuangMafraMassTwo\
suggest that the BRST construction underlying the one-loop
amplitude $A_{1000}$ of \massiveoneloop\ could be adapted to
the amplitude $A_{2000}$ involving one second-massive-level state
and three massless states.
It would be interesting to determine the corresponding
BRST-invariant kinematic factors and investigate whether they
lead to analogous charge-dependent relations in the closed-string
amplitudes.
The additional representation content of the higher massive
supermultiplets may increase the multiplicities of the scalar
Ward tensors, thereby modifying the polarization independence
of the amplitude ratios found here.

\paragraph{Higher multiplicity} Another natural extension concerns
amplitudes involving one massive state and more than three
massless states. The special role of four-point kinematics is
illustrated by the argument in section 3.6 of \AldayMaldacena:
in massless theories with sixteen supercharges the four-point
amplitude is fixed by supersymmetry up to a scalar function of the
Mandelstam invariants, since the tensor product of two massless
supermultiplets forms a single massive representation at generic
momenta. In our case the analogous uniqueness of the polarization
dependence holds separately in each of the three allowed total-charge
sectors. It is therefore natural to ask whether the relations found
here are special to four points.
Increasing the multiplicity increases the number of Grassmann variables
remaining after imposing the supersymmetry Ward identities and
generally reduces the stabilizer of the external momenta.
It would be interesting to determine the allowed charge sectors
and the multiplicities of their scalar Ward tensors, and to
understand under which circumstances polarization-independent
relations between tree-level and loop kinematic factors persist.

\paragraph{Superspace and worldsheet interpretation} While the
polarization independence of the ratios follows from the Ward
identities, their momentum dependence requires dynamical
information. The charged polynomial was determined in
section~\scalarfuncsec\ from the component expressions.
It would be interesting to understand whether the replacement
of $S^2$ by $S(S+P)$ in the charged sector admits an independent
interpretation in terms of the worldsheet description or the
effective interactions of the massive string states.
A direct superspace proof of \master\ by reducing the unreduced
BRST-closed residual to a BRST-exact expression would also be
of interest.
Our derivation concerns the kinematic factors rather than the
complete amplitudes including their worldsheet integrals, and
does not assume continuous $U(1)$ charge conservation in the
interacting massive string. A possible connection of the charged
polynomial with nonperturbative duality remains an open question.

\bigskip
\noindent{\bf Acknowledgements:} OpenAI's GPT-6 model was used to assist with the calculations and
derivations. CRM is responsible for the scientific content.

\appendix{A}{Tensorial embeddings of the massive polarizations}
\applab\embedapp

\noindent In this appendix, we collect the polarization projectors
and the explicit tensorial embeddings of all the irreducible NS--NS
polarizations at the first massive level of the type IIB superstring,
as well as compact formulas for their sixteen charged R--R partners
and the six independent neutral R--R copies.
We classify the complete NS--NS and R--R spectra according to their
irreducible representations of the massive little group, their exchange
symmetry and their eigenvalues of $q^2$. Using the charge-partner map
of section~\rrpartnerapp, we explain how supersymmetry relates the
NS--NS and R--R eigenspaces of $q^2$ and show how their dimensions
follow directly from the Clifford construction of the charge operator
in \CompanionCharge. We conclude by collecting the massless polarization
substitutions used in our component amplitude calculations.

\paragraph{Polarization projectors} We use ten-dimensional covariant
projectors onto the three irreducible representations of the massive
open-string supermultiplet. The massive polarization is assigned to
external leg 1, with momentum $k_1$ (written $k$ when the particle label
is suppressed). We define the transverse metric and gamma matrices by
\eqnn\transmetric
$$\eqalignno{
 \widehat\delta_{mn}&=\eta_{mn}+{k_{1m}k_{1n}\over M^2},
 &\transmetric\cr
 \widehat\gamma_{m\,\alpha\beta}
 &=\widehat\delta_{mn}\gamma^n_{\alpha\beta},\qquad
 \widehat\gamma_m^{\alpha\beta}
 =\widehat\delta_{mn}\gamma^{n\,\alpha\beta}.\cr
}$$
The transverse metric satisfies
\eqn\transmetricproperties{
 k_{1m}\widehat\delta_{mn}=0,\qquad
 \widehat\delta_{mm}=9,\qquad
 \widehat\delta_{mp}\widehat\delta_{pn}=\widehat\delta_{mn}.
}
The projectors onto the symmetric traceless tensor,
the three-form and the gamma-traceless vector-spinor
are respectively given by
\eqnn\littleprojectors
$$\eqalignno{
 \Pi^{mn}_{pq}
 &={1\over2}(\widehat\delta_{mp}\widehat\delta_{nq}
 +\widehat\delta_{mq}\widehat\delta_{np})
 -{1\over9}\widehat\delta_{mn}\widehat\delta_{pq},
 &\littleprojectors\cr
 \Pi^{mnp}_{abc}
 &=\widehat\delta_{m[a}
   \widehat\delta_{nb}\widehat\delta_{pc]},\cr
 (\Pi_{mn})_\alpha{}^\beta
 &=\widehat\delta_{mn}\delta_\alpha{}^\beta
 -{1\over9}\widehat\gamma_{m\,\alpha\gamma}
            \widehat\gamma_n^{\gamma\beta}.\cr
}$$
Vector index positions are understood as in the conventions of the
introduction. The first two projectors were given in (B.22) of
\massiveoneloop. For a general discussion of projectors onto irreducible
tensor representations of $SO(d)$, see
\refs{\hansenI,\hansenII}. The antisymmetrization in the three-form projector
includes a factor of $1/3!$. These projectors satisfy
\eqnn\projectorproducts
$$\eqalignno{
 \Pi^{mn}_{pq}\Pi^{pq}_{rs}&=\Pi^{mn}_{rs},
 &\projectorproducts\cr
 \Pi^{mnp}_{abc}\Pi^{abc}_{qrs}&=\Pi^{mnp}_{qrs},\cr
 (\Pi_{mn})_\alpha{}^\gamma
 (\Pi_{np})_\gamma{}^\beta&=(\Pi_{mp})_\alpha{}^\beta.\cr
}$$
In the massive rest frame their temporal components vanish,
and their spatial components are obtained by replacing
$\widehat\delta_{ij}$ and $\widehat\gamma_i$ by
$\delta_{ij}$ and $\gamma_i$, respectively.

\paragraph{Dual fundamental polarizations}
The projectors above allow us to define the dual elements to the
fundamental massive polarizations $g_{mn}, b_{mnp}$ and $h_{m\a}$. Their defining relations are
given by
\eqnn\dualpolarizations
$$\eqalignno{
 \mathsf g^{*mn}(\mathsf g_{pq})
 &=\Pi^{mn}_{pq},&\dualpolarizations\cr
 \mathsf b^{*mnp}(\mathsf b_{abc})
 &=\Pi^{mnp}_{abc},\cr
 \mathsf h^{*m}{}_\alpha(\mathsf h_n{}^\beta)
 &=(\Pi_{mn})_\alpha{}^\beta.\cr
}$$

\toptable\NSNStable{
\halign{\strut$#$\hfil\quad&$#$\hfil\quad&$#$\hfil\quad&
\hfil$#$\hfil\quad&\hfil$#$\hfil\quad&\hfil$#$\hfil\quad&\hfil$#$\hfil\cr
\hbox{Dim}&\hbox{Dynkin}&\hbox{Young}&m_{\rm s}&m_{\rm a}&
q^2\ \hbox{(sym.)}&q^2\ \hbox{(antisym.)}\cr
\noalign{\hrule\smallskip}
1&[0000]&\cdot&2&0&0,16&\hbox{--}\cr
36&[0100]&\yng(1,1)&0&2&\hbox{--}&1,9\cr
44&[2000]&\yng(2)&2&0&0,4&\hbox{--}\cr
84&[0010]&\yng(1,1,1)&1&2&0&1,9\cr
126&[0002]&\yng(1,1,1,1)&1&0&4&\hbox{--}\cr
231&[1100]&\yng(2,1)&1&1&4&1\cr
450&[4000]&\yng(4)&1&0&0&\hbox{--}\cr
495&[0200]&\yng(2,2)&2&0&0,4&\hbox{--}\cr
594&[1010]&\yng(2,1,1)&0&1&\hbox{--}&1\cr
910&[2100]&\yng(3,1)&0&1&\hbox{--}&1\cr
924&[1002]&\yng(2,1,1,1)&2&1&0,4&1\cr
1980&[0020]&\yng(2,2,2)&1&0&0&\hbox{--}\cr
2457&[2010]&\yng(3,1,1)&1&1&0&1\cr
2772&[0102]&\yng(2,2,1,1)&0&1&\hbox{--}&1\cr
}}{Irreducible NS--NS polarizations at the first
massive level of the type IIB superstring. The multiplicities
$m_{\rm s}$ and $m_{\rm a}$ count the copies of each $SO(9)$
representation in ${\rm Sym}^2 B$ and ${\rm Alt}^2 B$,
respectively, where $B={\bf44}\oplus{\bf84}$.
The last two columns list the eigenvalues of $q^2$ on these
copies separately for the two eigenspaces of $\mathsf P$ in \symdec.
A dash indicates that the representation is absent from
that exchange sector.}

\newsubsec\nsnsapp NS--NS polarizations

\NSNStable\ summarizes the irreducible NS--NS polarizations
and the eigenvalues of $q^2$ derived in section~\chargesec.
The symmetric and antisymmetric sectors have dimensions
$8256$ and $8128$, respectively, and contain 24 irreducible
copies in total. The dimensions of the $q^2=0,1,4,9,16$
subspaces are respectively $6435,8008,1820,120,1$,
which sum to $16384$.
We shall now give the explicit tensorial embeddings
of all these representations.

The embeddings of the ${\bf84}$ and ${\bf924}$ into two three-forms
require the nine-dimensional epsilon tensor of the space transverse to $k_1$.
In manifestly ten-dimensional notation, it is obtained by contracting
one slot of the ten-dimensional epsilon tensor with the normalized
massive momentum $k_1/M$. In the FORM conventions used here we define
\eqn\epsnine{
\epsilon_{9\,m_1\ldots m_9}={i\over M}k_1{}^n\epsilon_{10\,nm_1\ldots m_9}.
}
Here $\epsilon_{10}$ denotes the ten-dimensional epsilon tensor in the
FORM conventions. In the Lorentzian rest frame $k_1{}^0=M$ and
$\epsilon_{10\,0\,1\cdots9}=-i$, so that $\epsilon_{9\,1\cdots9}=+1$.
This gives precisely the nine-dimensional Levi-Civita tensor denoted by $\epsilon_9$
in Table~1 of \massiveoneloop, where its occurrence in the embeddings of
the ${\bf84}$ and ${\bf924}$ into the product of two three-forms was
indicated but the explicit embeddings were omitted. The construction
is the ten-dimensional counterpart of the induced spatial epsilon
tensor obtained by contracting a spacetime volume form with a unit
normal vector (see e.g. eq.~(30) of \CardallSpatialEpsilon).
For the use of volume forms in the dualization of tensors of mixed
Young symmetry, see also \DuboisVioletteHenneaux.
Although each of the nine free indices in \epsnine\ takes ten-dimensional
values, the tensor is transverse in every slot by antisymmetry:
\eqn\epsninetrans{k_{1m_1}\epsilon_{9\,m_1\ldots m_9}=0.}
In the rest frame of the massive state only the nine spatial directions
remain, and $\epsilon_9$ is the nine-dimensional epsilon tensor,
with orientation fixed by \epsnine. It is invariant under the $SO(9)$
little group.

\paragraph{Charge eigenstates} We list the NS--NS eigenstates of $q^2$
by their $SO(9)$ Young diagrams and Dynkin labels. The notation $v_{R\epsilon}^{[Q]}$ denotes
absolute charge $Q$ and coefficient-exchange symmetry $\epsilon={\rm s},{\rm a}$.
The arrows give the substitutions for the numerical components of the
indicated tensor products for each state;
all parent products not displayed are zero. The target tensors $g^{(R)}$
are transverse, traceless and have the indicated Young symmetries, with
slots ordered column by column.\foot{The spin-two product for the ${\bf495}$ in (B.15) of \massiveoneloop\ contains an overall factor of two too many. We use the corrected expression below. The fully transverse ten-index epsilon term in (B.12) of that reference vanishes in the nine-dimensional transverse space.} The elementary tensor polarizations are
defined in \elementarypols. For the multiplicity-two spaces the basis
tensors $U_R,V_R$ are given after the charge eigenstates, with the
normalization of \qmatrices, so that $v_{R\epsilon}^{[Q]}=U_R+z_R V_R$
(with superscripts ${\rm a}$ on odd basis tensors).
\medskip\noindent${\bf 1}$, $[0000]$:\par\nobreak
\eqn\catalogueOneSymZero{
v_{1{\rm s}}^{[0]}:\quad\left\{\eqalign{
g_{mn}\otimes\widetilde g_{pq}&\longrightarrow \Pi^{mn}_{pq}g^{(1)}\cr
b_{mnp}\otimes\widetilde b_{qrs}&\longrightarrow {11\over42}\,6\ap\Pi^{mnp}_{qrs}g^{(1)}\cr
}\right.
}
\eqn\catalogueOneSymFour{
v_{1{\rm s}}^{[4]}:\quad\left\{\eqalign{
g_{mn}\otimes\widetilde g_{pq}&\longrightarrow \Pi^{mn}_{pq}g^{(1)}\cr
b_{mnp}\otimes\widetilde b_{qrs}&\longrightarrow -{1\over2}\,6\ap\Pi^{mnp}_{qrs}g^{(1)}\cr
}\right.
}
\eqnn\maps
$$\eqalignno{
U_1&=g^{(1)}\mathsf g_{ij}\otimes\widetilde{\mathsf g}_{ij}&\maps\cr
V_1&=6\ap g^{(1)}\mathsf b_{ijk}\otimes\widetilde{\mathsf b}_{ijk}\cr
}$$
\medskip\noindent${\bf 36}=\yng(1,1)$, $[0100]$:\par\nobreak
\eqn\oddthirtysixmaps{
v_{36{\rm a}}^{[1]}:\quad\left\{\eqalign{
g_{mn}\otimes\widetilde g_{pq}&\longrightarrow \Pi^{mn}_{au}\Pi^{pq}_{av}g^{(36)}_{uv}\cr
b_{mnp}\otimes\widetilde b_{qrs}&\longrightarrow {33\over14} \ap\Pi^{mnp}_{abu}\Pi^{qrs}_{abv}g^{(36)}_{uv}\cr
}\right.
}
\eqn\catalogueThirtySixAntiThree{
v_{36{\rm a}}^{[3]}:\quad\left\{\eqalign{
g_{mn}\otimes\widetilde g_{pq}&\longrightarrow \Pi^{mn}_{au}\Pi^{pq}_{av}g^{(36)}_{uv}\cr
b_{mnp}\otimes\widetilde b_{qrs}&\longrightarrow -{9\over2} \ap\Pi^{mnp}_{abu}\Pi^{qrs}_{abv}g^{(36)}_{uv}\cr
}\right.
}
\eqnn\tensorthirtysix
$$\eqalignno{
U_{36}^{\rm a}&=g^{(36)}_{uv}\mathsf g_{au}\otimes\widetilde{\mathsf g}_{av}&\tensorthirtysix\cr
V_{36}^{\rm a}&=\ap g^{(36)}_{uv}\mathsf b_{abu}\otimes\widetilde{\mathsf b}_{abv}\cr
}$$
\medskip\noindent${\bf 44}=\yng(2)$, $[2000]$:\par\nobreak
\eqn\catalogueFortyFourSymZero{
v_{44{\rm s}}^{[0]}:\quad\left\{\eqalign{
g_{mn}\otimes\widetilde g_{pq}&\longrightarrow \Pi^{mn}_{au}\Pi^{pq}_{av}g^{(44)}_{uv}\cr
b_{mnp}\otimes\widetilde b_{qrs}&\longrightarrow {13\over2} \ap\Pi^{mnp}_{abu}\Pi^{qrs}_{abv}g^{(44)}_{uv}\cr
}\right.
}
\eqn\catalogueFortyFourSymTwo{
v_{44{\rm s}}^{[2]}:\quad\left\{\eqalign{
g_{mn}\otimes\widetilde g_{pq}&\longrightarrow \Pi^{mn}_{au}\Pi^{pq}_{av}g^{(44)}_{uv}\cr
b_{mnp}\otimes\widetilde b_{qrs}&\longrightarrow -{3\over2} \ap\Pi^{mnp}_{abu}\Pi^{qrs}_{abv}g^{(44)}_{uv}\cr
}\right.
}
\eqnn\mapsfortyfour
$$\eqalignno{
U_{44}&=g^{(44)}_{uv}\mathsf g_{au}\otimes\widetilde{\mathsf g}_{av}&\mapsfortyfour\cr
V_{44}&=\ap g^{(44)}_{uv}\mathsf b_{abu}\otimes\widetilde{\mathsf b}_{abv}\cr
}$$
\medskip\noindent${\bf 84}=\yng(1,1,1)$, $[0010]$:\par\nobreak
\eqn\catalogueEightyFourSymZero{
v_{84{\rm s}}^{[0]}:\quad\left\{\eqalign{
g_{ij}\otimes\widetilde b_{klm}&\longrightarrow 6\Pi^{ij}_{au}\Pi^{klm}_{avw}g^{(84)}_{uvw}\cr
b_{klm}\otimes\widetilde g_{ij}&\longrightarrow 6\Pi^{ij}_{au}\Pi^{klm}_{avw}g^{(84)}_{uvw}\cr
}\right.
}
\eqn\oddeightyfourmaps{
v_{84{\rm a}}^{[1]}:\quad\left\{\eqalign{
g_{ij}\otimes\widetilde b_{klm}&\longrightarrow 6\Pi^{ij}_{au}\Pi^{klm}_{avw}g^{(84)}_{uvw}\cr
b_{klm}\otimes\widetilde g_{ij}&\longrightarrow -6\Pi^{ij}_{au}\Pi^{klm}_{avw}g^{(84)}_{uvw}\cr
b_{abc}\otimes\widetilde b_{def}&\longrightarrow {11\over5}{iM\ap\over3!}\epsilon_{9\,abcdefijk}g^{(84)}_{ijk}\cr
}\right.
}
\eqn\catalogueEightyFourAntiThree{
v_{84{\rm a}}^{[3]}:\quad\left\{\eqalign{
g_{ij}\otimes\widetilde b_{klm}&\longrightarrow 6\Pi^{ij}_{au}\Pi^{klm}_{avw}g^{(84)}_{uvw}\cr
b_{klm}\otimes\widetilde g_{ij}&\longrightarrow -6\Pi^{ij}_{au}\Pi^{klm}_{avw}g^{(84)}_{uvw}\cr
b_{abc}\otimes\widetilde b_{def}&\longrightarrow -{iM\ap\over3!}\epsilon_{9\,abcdefijk}g^{(84)}_{ijk}\cr
}\right.
}
\eqnn\tensoreightyfour
$$\eqalignno{
X_{84}^{(\sigma)}&=6g^{(84)}_{uvw}(\mathsf g_{au}\otimes\widetilde{\mathsf b}_{avw}&\tensoreightyfour\cr
&\quad+\sigma\mathsf b_{avw}\otimes\widetilde{\mathsf g}_{au}),\qquad\sigma=\pm1\cr
v_{84{\rm s}}^{[0]}&=X_{84}^{(+)},\qquad U_{84}^{\rm a}=X_{84}^{(-)}\cr
V_{84}^{\rm a}&={iM\ap\over3!}\epsilon_{9\,abcdefijk}g^{(84)}_{ijk}\mathsf b_{abc}\otimes\widetilde{\mathsf b}_{def}\cr
B_{84}^{\rm a}(g^{(84)})_{abc,def}&={1\over3!}\epsilon_{9\,abcdefijk}g^{(84)}_{ijk}\cr
}$$
\medskip\noindent${\bf 126}=\yng(1,1,1,1)$, $[0002]$:\par\nobreak
\eqn\catalogueOneTwoSixSymTwo{
v_{126{\rm s}}^{[2]}:\quad\left\{b_{mnp}\otimes\widetilde b_{qrs}\longrightarrow \ap\Pi^{mnp}_{auv}\Pi^{qrs}_{axy}g^{(126)}_{uvxy}\right.
}
\eqn\tensoronetwentysix{v_{126{\rm s}}^{[2]}=\ap g^{(126)}_{uvxy}\mathsf b_{auv}\otimes\widetilde{\mathsf b}_{axy}}
\medskip\noindent${\bf 231}=\yng(2,1)$, $[1100]$:\par\nobreak
\eqn\hookchargeembed{
v_{231{\rm s}}^{[2]}:\quad\left\{\eqalign{
g_{ij}\otimes\widetilde b_{klm}&\longrightarrow 6\Pi^{ij}_{au}\Pi^{klm}_{avw}g^{(231)}_{vw;u}\cr
b_{klm}\otimes\widetilde g_{ij}&\longrightarrow 6\Pi^{ij}_{au}\Pi^{klm}_{avw}g^{(231)}_{vw;u}\cr
}\right.
}
\eqn\catalogueTwoThreeOneAntiOne{
v_{231{\rm a}}^{[1]}:\quad\left\{\eqalign{
g_{ij}\otimes\widetilde b_{klm}&\longrightarrow 6\Pi^{ij}_{au}\Pi^{klm}_{avw}g^{(231)}_{vw;u}\cr
b_{klm}\otimes\widetilde g_{ij}&\longrightarrow -6\Pi^{ij}_{au}\Pi^{klm}_{avw}g^{(231)}_{vw;u}\cr
}\right.
}
\eqnn\tensorhook
$$\eqalignno{
v_{231{\rm s}}^{[2]}&=6g^{(231)}_{vw;u}(\mathsf g_{au}\otimes\widetilde{\mathsf b}_{avw}+\mathsf b_{avw}\otimes\widetilde{\mathsf g}_{au})&\tensorhook\cr
v_{231{\rm a}}^{[1]}&=6g^{(231)}_{vw;u}(\mathsf g_{au}\otimes\widetilde{\mathsf b}_{avw}-\mathsf b_{avw}\otimes\widetilde{\mathsf g}_{au})\cr
}$$
\medskip\noindent${\bf 450}=\yng(4)$, $[4000]$:\par\nobreak
\eqn\catalogueFourFiveZeroSymZero{
v_{450{\rm s}}^{[0]}:\quad\left\{g_{mn}\otimes\widetilde g_{pq}\longrightarrow g^{(450)}_{mnpq}\right.
}
\eqn\tensorfourfifty{v_{450{\rm s}}^{[0]}=g^{(450)}_{mnpq}\mathsf g_{mn}\otimes\widetilde{\mathsf g}_{pq}}
\medskip\noindent${\bf 495}=\yng(2,2)$, $[0200]$:\par\nobreak
\eqn\mapsfourninetyfive{
v_{495{\rm s}}^{[0]}:\quad\left\{\eqalign{
g_{mn}\otimes\widetilde g_{pq}&\longrightarrow g^{(495)}_{mp,qn}+g^{(495)}_{np,qm}\cr
b_{mnp}\otimes\widetilde b_{qrs}&\longrightarrow -{27\over5} \ap\Pi^{mnp}_{auv}\Pi^{qrs}_{axy}g^{(495)}_{uv,xy}\cr
}\right.
}
\eqn\catalogueFourNineFiveSymTwo{
v_{495{\rm s}}^{[2]}:\quad\left\{\eqalign{
g_{mn}\otimes\widetilde g_{pq}&\longrightarrow g^{(495)}_{mp,qn}+g^{(495)}_{np,qm}\cr
b_{mnp}\otimes\widetilde b_{qrs}&\longrightarrow 9 \ap\Pi^{mnp}_{auv}\Pi^{qrs}_{axy}g^{(495)}_{uv,xy}\cr
}\right.
}
\eqnn\tensorfourninefive
$$\eqalignno{
U_{495}&=2g^{(495)}_{ac,db}\mathsf g_{ab}\otimes\widetilde{\mathsf g}_{cd}&\tensorfourninefive\cr
V_{495}&=\ap g^{(495)}_{uv,xy}\mathsf b_{auv}\otimes\widetilde{\mathsf b}_{axy}\cr
}$$
\medskip\noindent${\bf 594}=\yng(2,1,1)$, $[1010]$:\par\nobreak
\eqn\catalogueFiveNineFourAntiOne{
v_{594{\rm a}}^{[1]}:\quad\left\{b_{mnp}\otimes\widetilde b_{qrs}\longrightarrow \ap\Pi^{mnp}_{auv}\Pi^{qrs}_{axy}g^{(594)}_{uvx;y}\right.
}
\eqn\tensorfiveninefour{v_{594{\rm a}}^{[1]}=\ap g^{(594)}_{uvx;y}\mathsf b_{auv}\otimes\widetilde{\mathsf b}_{axy}}
\medskip\noindent${\bf 910}=\yng(3,1)$, $[2100]$:\par\nobreak
\eqn\catalogueNineOneZeroAntiOne{
v_{910{\rm a}}^{[1]}:\quad\left\{g_{mn}\otimes\widetilde g_{pq}\longrightarrow 4\Pi^{mn}_{ab}\Pi^{pq}_{cd}g^{(910)}_{ac;bd}\right.
}
\eqn\tensornineonezero{v_{910{\rm a}}^{[1]}=4g^{(910)}_{ac;bd}\mathsf g_{ab}\otimes\widetilde{\mathsf g}_{cd}}
\medskip\noindent${\bf 924}=\yng(2,1,1,1)$, $[1002]$:\par\nobreak
\eqn\hodgemap{H_{abcde;f}={1\over4!}\epsilon_{9\,abcdeijkl}g^{(924)}_{ijkl;f}}
\eqn\catalogueNineTwoFourSymZero{
v_{924{\rm s}}^{[0]}:\quad\left\{\eqalign{
g_{ij}\otimes\widetilde b_{klm}&\longrightarrow g^{(924)}_{iklm;j}+g^{(924)}_{jklm;i}\cr
b_{klm}\otimes\widetilde g_{ij}&\longrightarrow g^{(924)}_{iklm;j}+g^{(924)}_{jklm;i}\cr
b_{abc}\otimes\widetilde b_{def}&\longrightarrow 5\,{iM\ap\over3}\big(H_{abcde;f}-H_{abcdf;e}+H_{abcef;d}\big)\cr
}\right.
}
\eqn\catalogueNineTwoFourSymTwo{
v_{924{\rm s}}^{[2]}:\quad\left\{\eqalign{
g_{ij}\otimes\widetilde b_{klm}&\longrightarrow g^{(924)}_{iklm;j}+g^{(924)}_{jklm;i}\cr
b_{klm}\otimes\widetilde g_{ij}&\longrightarrow g^{(924)}_{iklm;j}+g^{(924)}_{jklm;i}\cr
b_{abc}\otimes\widetilde b_{def}&\longrightarrow -3\,{iM\ap\over3}\big(H_{abcde;f}-H_{abcdf;e}+H_{abcef;d}\big)\cr
}\right.
}
\eqn\catalogueNineTwoFourAntiOne{
v_{924{\rm a}}^{[1]}:\quad\left\{\eqalign{
g_{ij}\otimes\widetilde b_{klm}&\longrightarrow g^{(924)}_{iklm;j}+g^{(924)}_{jklm;i}\cr
b_{klm}\otimes\widetilde g_{ij}&\longrightarrow -\big(g^{(924)}_{iklm;j}+g^{(924)}_{jklm;i}\big)\cr
}\right.
}
\eqnn\tensorninetwofour
$$\eqalignno{
U_{924}&=2g^{(924)}_{iklm;j}(\mathsf g_{ij}\otimes\widetilde{\mathsf b}_{klm}+\mathsf b_{klm}\otimes\widetilde{\mathsf g}_{ij})&\tensorninetwofour\cr
v_{924{\rm a}}^{[1]}&=2g^{(924)}_{iklm;j}(\mathsf g_{ij}\otimes\widetilde{\mathsf b}_{klm}-\mathsf b_{klm}\otimes\widetilde{\mathsf g}_{ij})\cr
}$$
\eqn\tensorninetwofourb{V_{924}=iM\ap H_{abcde;f}\mathsf b_{abc}\otimes\widetilde{\mathsf b}_{def}}
\eqn\bbmap{V_{924}(g^{(924)})_{abc,def}={iM\ap\over3}\big(H_{abcde;f}-H_{abcdf;e}+H_{abcef;d}\big)}
\medskip\noindent${\bf 1980}=\yng(2,2,2)$, $[0020]$:\par\nobreak
\eqn\catalogueNineteenEightySymZero{
v_{1980{\rm s}}^{[0]}:\quad\left\{b_{mnp}\otimes\widetilde b_{qrs}\longrightarrow g^{(1980)}_{mnp;qrs}\right.
}
\eqn\tensornineteeneighty{v_{1980{\rm s}}^{[0]}=g^{(1980)}_{mnp;qrs}\mathsf b_{mnp}\otimes\widetilde{\mathsf b}_{qrs}}
\medskip\noindent${\bf 2457}=\yng(3,1,1)$, $[2010]$:\par\nobreak
\eqn\catalogueTwoFourFiveSevenSymZero{
v_{2457{\rm s}}^{[0]}:\quad\left\{\eqalign{
g_{ij}\otimes\widetilde b_{klm}&\longrightarrow g^{(2457)}_{klm;ij}\cr
b_{klm}\otimes\widetilde g_{ij}&\longrightarrow g^{(2457)}_{klm;ij}\cr
}\right.
}
\eqn\catalogueTwoFourFiveSevenAntiOne{
v_{2457{\rm a}}^{[1]}:\quad\left\{\eqalign{
g_{ij}\otimes\widetilde b_{klm}&\longrightarrow g^{(2457)}_{klm;ij}\cr
b_{klm}\otimes\widetilde g_{ij}&\longrightarrow -g^{(2457)}_{klm;ij}\cr
}\right.
}
\eqnn\newtwofourfivemaps
$$\eqalignno{
v_{2457{\rm s}}^{[0]}&=g^{(2457)}_{klm;ij}(\mathsf g_{ij}\otimes\widetilde{\mathsf b}_{klm}+\mathsf b_{klm}\otimes\widetilde{\mathsf g}_{ij})&\newtwofourfivemaps\cr
v_{2457{\rm a}}^{[1]}&=g^{(2457)}_{klm;ij}(\mathsf g_{ij}\otimes\widetilde{\mathsf b}_{klm}-\mathsf b_{klm}\otimes\widetilde{\mathsf g}_{ij})\cr
}$$
\medskip\noindent${\bf 2772}=\yng(2,2,1,1)$, $[0102]$:\par\nobreak
\eqn\catalogueTwoSevenSevenTwoAntiOne{
v_{2772{\rm a}}^{[1]}:\quad\left\{\eqalign{
b_{mnp}\otimes\widetilde b_{qrs}\longrightarrow g^{(2772)}_{mnpq;rs}
+g^{(2772)}_{mnps;qr}+g^{(2772)}_{mnpr;sq}
}\right.
}
\eqn\tensortwoseven{v_{2772{\rm a}}^{[1]}=3g^{(2772)}_{mnpq;rs}\mathsf b_{mnp}\otimes\widetilde{\mathsf b}_{qrs}}
Our choice $\epsilon_{9\,123456789}=+1$ in \epsnine\ agrees
with the orientation of the real Clifford basis in appendix A
of \CompanionCharge, for which
$\gamma^{1\cdots9}_{\alpha\beta}=\delta_{\alpha\beta}$
in the rest frame. Reversing only the epsilon convention
reverses the sign of the corresponding epsilon embeddings and of their
relative coefficients $z_R$, but not the physical eigenspaces.
The two factors of $i$ in $iM\ap\epsilon_9$, with $\epsilon_9$ defined
in \epsnine, must both be retained in the amplitude substitution.

\toptable\RRtable{
\halign{\strut$#$\hfil\quad&$#$\hfil\quad&$#$\hfil\quad&
\hfil$#$\hfil\quad&\hfil$#$\hfil\quad&\hfil$#$\hfil\quad&\hfil$#$\hfil\cr
\hbox{Dim}&\hbox{Dynkin}&\hbox{Young}&m_{\rm s}&m_{\rm a}&
q^2\ \hbox{(sym.)}&q^2\ \hbox{(antisym.)}\cr\noalign{\hrule\smallskip}
1&[0000]&\cdot&1&0&16&\hbox{--}\cr
9&[1000]&\yng(1)&1&0&0&\hbox{--}\cr
36&[0100]&\yng(1,1)&0&2&\hbox{--}&1,9\cr
44&[2000]&\yng(2)&1&0&4&\hbox{--}\cr
84&[0010]&\yng(1,1,1)&0&2&\hbox{--}&1,9\cr
126&[0002]&\yng(1,1,1,1)&2&0&0,4&\hbox{--}\cr
156&[3000]&\yng(3)&1&0&0&\hbox{--}\cr
231&[1100]&\yng(2,1)&1&1&4&1\cr
495&[0200]&\yng(2,2)&1&0&4&\hbox{--}\cr
594&[1010]&\yng(2,1,1)&1&1&0&1\cr
910&[2100]&\yng(3,1)&0&1&\hbox{--}&1\cr
924&[1002]&\yng(2,1,1,1)&1&1&4&1\cr
1650&[0110]&\yng(2,2,1)&1&0&0&\hbox{--}\cr
2457&[2010]&\yng(3,1,1)&0&1&\hbox{--}&1\cr
2772&[0102]&\yng(2,2,1,1)&0&1&\hbox{--}&1\cr
3900&[2002]&\yng(3,1,1,1)&1&0&0&\hbox{--}\cr
}}{Irreducible R--R polarizations at the first massive
level of the type IIB superstring. The multiplicities $m_{\rm s}$ and
$m_{\rm a}$ count the copies of each $SO(9)$ representation in
${\rm Sym}^2({\bf128})$ and ${\rm Alt}^2({\bf128})$, respectively.
The last two columns list the eigenvalues of $q^2$ on these copies
separately for the two eigenspaces of $\mathsf P$ in \symdec.
A dash indicates that the representation is absent from that exchange sector.}

\newsubsec\rrcatalogueapp Irreducible R--R polarizations

The open-string polarization space $F={\bf128}_{[1001]}$ is the
gamma-traceless part of ${\bf9}\otimes{\bf16}={\bf128}\oplus{\bf16}$.
Resolving the R--R space according to $\mathsf P$ as in \symdec,
its decomposition into irreducible representations
of $SO(9)$ reads \LiE
\eqnn\appendrrdecomposition
$$\eqalignno{
 {\cal F}_{\rm s}&={\bf1}\oplus{\bf9}\oplus{\bf44}\oplus2({\bf126})
 \oplus{\bf156}\oplus{\bf231}&\appendrrdecomposition\cr
 &\quad\oplus{\bf495}\oplus{\bf594}\oplus{\bf924}\oplus{\bf1650}
 \oplus{\bf3900},\cr
 {\cal F}_{\rm a}&=2({\bf36})\oplus2({\bf84})\oplus{\bf231}\oplus{\bf594}
 \oplus{\bf910}\oplus{\bf924}\oplus{\bf2457}\oplus{\bf2772}.\cr}$$
\RRtable\ summarizes the irreducible R--R polarizations and the
$q^2$ eigenvalues of their individual copies. The symmetric and
antisymmetric sectors have dimensions $8256$ and $8128$, respectively,
and contain 22 irreducible copies in total. The dimensions of the
$q^2=0,1,4,9,16$ subspaces are respectively $6435,8008,1820,120,1$,
which sum to $16384$. Together with the NS--NS sector, this accounts
for all $32768$ bosonic polarizations of the first massive closed-string
multiplet.

These dimensions also follow from the Clifford construction
in \CompanionCharge. Starting with the scalar vacuum $v_-$
of \dytwistnorm, the states of charge $\pm Q$ have occupation
number $8\pm2Q$ by \chargegeneral. For $Q>0$ the two signs
therefore contribute $2{16\choose 8-2Q}$ states in total.
Since $q^2=Q^2$ on this subspace, $q/Q$ is its own inverse
and interchanges the NS--NS and R--R sectors. Each sector
thus contributes $ {16\choose 8-2Q}$ states. Subtracting the
charged states from $128^2$ in each sector leaves $6435$
neutral states in each, with different little-group content.

\paragraph{Charged R--R polarizations}
Applying \rrtensormap\ to the sixteen charged NS--NS polarizations
of appendix~\nsnsapp\ gives the following R--R partners, with their
relative normalizations fixed by \rrpartneraction. We use the same
irreducible tensors $g^{(R)}$ in the same column order as in
appendix~\nsnsapp.
For the singlet and the symmetric traceless tensor we obtain
\eqnn\rrsingletandtensor
$$\eqalignno{
 \rho_{1{\rm s}}^{[4]}
 &=-{81i k_p\over 2M^2}g^{(1)}\widehat\delta_{mn}\gamma^{p}_{\beta\delta}
 \mathsf h_m{}^\beta\otimes\widetilde{\mathsf h}_n{}^\delta,&\rrsingletandtensor\cr
 \rho_{44{\rm s}}^{[2]}
 &=-{81i k_p\over 4M^2}g^{(44)}_{mn}\gamma^{p}_{\beta\delta}
 \mathsf h_m{}^\beta\otimes\widetilde{\mathsf h}_n{}^\delta.\cr
}$$
The two copies of each of the $\bf36$ and $\bf84$ are
distinguished by the relative coefficients of the two gamma-matrix
structures,
\eqnn\rrtwocopies
$$\eqalignno{
 \rho_{36{\rm a}}^{[1]}
 &=-{513i k_p\over 28M^2}\big(g^{(36)}_{mn}\gamma^{p}_{\beta\delta}-{17\over 76}\widehat\delta_{mn}g^{(36)}_{ab}\gamma^{abp}_{\beta\delta}\big)
 \mathsf h_m{}^\beta\otimes\widetilde{\mathsf h}_n{}^\delta,&\rrtwocopies\cr
 \rho_{36{\rm a}}^{[3]}
 &=-{81i k_p\over 4M^2}\big(g^{(36)}_{mn}\gamma^{p}_{\beta\delta}+{1\over 4}\widehat\delta_{mn}g^{(36)}_{ab}\gamma^{abp}_{\beta\delta}\big)
 \mathsf h_m{}^\beta\otimes\widetilde{\mathsf h}_n{}^\delta.\cr
}$$
\eqnn\rrthreecopies
$$\eqalignno{
 \rho_{84{\rm a}}^{[1]}
 &=-{243\over 5}\big(g^{(84)}_{amn}\gamma^{a}_{\beta\delta}+{1\over 4}\widehat\delta_{mn}g^{(84)}_{abc}\gamma^{abc}_{\beta\delta}\big)
 \mathsf h_m{}^\beta\otimes\widetilde{\mathsf h}_n{}^\delta,&\rrthreecopies\cr
 \rho_{84{\rm a}}^{[3]}
 &=-81\big(g^{(84)}_{amn}\gamma^{a}_{\beta\delta}-{1\over 12}\widehat\delta_{mn}g^{(84)}_{abc}\gamma^{abc}_{\beta\delta}\big)
 \mathsf h_m{}^\beta\otimes\widetilde{\mathsf h}_n{}^\delta.\cr
}$$
For the charged four-form and the two copies of the $\bf231$ we find
\eqnn\rrfourhook
$$\eqalignno{
 \rho_{126{\rm s}}^{[2]}
 &=-{9i k_p\over 8M^2}\big(g^{(126)}_{abmn}\gamma^{abp}_{\beta\delta}+{1\over 8}\widehat\delta_{mn}g^{(126)}_{abcd}\gamma^{abcdp}_{\beta\delta}\big)
 \mathsf h_m{}^\beta\otimes\widetilde{\mathsf h}_n{}^\delta,&\rrfourhook\cr
 \rho_{231{\rm s}}^{[2]}
 &={81\over 2}(g^{(231)}_{am;n}+g^{(231)}_{an;m})\gamma^{a}_{\beta\delta}
 \mathsf h_m{}^\beta\otimes\widetilde{\mathsf h}_n{}^\delta,\cr
 \rho_{231{\rm a}}^{[1]}
 &=-{243\over 4}(g^{(231)}_{am;n}-g^{(231)}_{an;m})\gamma^{a}_{\beta\delta}
 \mathsf h_m{}^\beta\otimes\widetilde{\mathsf h}_n{}^\delta.\cr
}$$
The remaining partners with four tensor indices are
\eqnn\rrfourindices
$$\eqalignno{
 \rho_{495{\rm s}}^{[2]}
 &={81i k_p\over 4M^2}g^{(495)}_{ab,mn}\gamma^{abp}_{\beta\delta}
 \mathsf h_m{}^\beta\otimes\widetilde{\mathsf h}_n{}^\delta,&\rrfourindices\cr
 \rho_{594{\rm a}}^{[1]}
 &=-{27i k_p\over 32M^2}(g^{(594)}_{abm;n}+g^{(594)}_{abn;m})\gamma^{abp}_{\beta\delta}
 \mathsf h_m{}^\beta\otimes\widetilde{\mathsf h}_n{}^\delta,\cr
 \rho_{910{\rm a}}^{[1]}
 &=-{81i k_p\over 4M^2}g^{(910)}_{ab;mn}\gamma^{abp}_{\beta\delta}
 \mathsf h_m{}^\beta\otimes\widetilde{\mathsf h}_n{}^\delta.\cr
}$$
Finally, for the tensors with five and six indices we obtain
\eqnn\rrhigherpartners
$$\eqalignno{
 \rho_{924{\rm s}}^{[2]}
 &=-{27\over 4}(g^{(924)}_{abcm;n}-g^{(924)}_{abcn;m})\gamma^{abc}_{\beta\delta}
 \mathsf h_m{}^\beta\otimes\widetilde{\mathsf h}_n{}^\delta,&\rrhigherpartners\cr
 \rho_{924{\rm a}}^{[1]}
 &={81\over 16}(g^{(924)}_{abcm;n}+g^{(924)}_{abcn;m})\gamma^{abc}_{\beta\delta}
 \mathsf h_m{}^\beta\otimes\widetilde{\mathsf h}_n{}^\delta,\cr
 \rho_{2457{\rm a}}^{[1]}
 &={27\over 8}g^{(2457)}_{abc;mn}\gamma^{abc}_{\beta\delta}
 \mathsf h_m{}^\beta\otimes\widetilde{\mathsf h}_n{}^\delta,\cr
 \rho_{2772{\rm a}}^{[1]}
 &={27i k_p\over 32}g^{(2772)}_{abcd;mn}\gamma^{abcdp}_{\beta\delta}
 \mathsf h_m{}^\beta\otimes\widetilde{\mathsf h}_n{}^\delta.\cr
}$$

\paragraph{Neutral R--R polarizations}
The sixteen charged NS--NS polarizations have sixteen
R--R partners since $q/Q$ is an invertible map between
the two sectors for $Q\neq0$. The remaining eight
NS--NS and six R--R polarizations are annihilated by
$q$. Their little-group contents are
\eqnn\neutralirreps
$$\eqalignno{
 \ker q\big|_{\rm NS-NS}
 &={\bf1}\oplus{\bf44}\oplus{\bf84}\oplus{\bf450}
 \oplus{\bf495}\oplus{\bf924}\oplus{\bf1980}
 \oplus{\bf2457},&\neutralirreps\cr
 \ker q\big|_{\rm R-R}
 &={\bf9}\oplus{\bf126}\oplus{\bf156}\oplus{\bf594}
 \oplus{\bf1650}\oplus{\bf3900}.\cr
}$$
Both spaces have dimension 6435 but have no irreducible
representation in common. This explains why the NS--NS
and R--R sectors contain 24 and 22 irreducible copies,
respectively.

The representations ${\bf9}$, ${\bf156}$, ${\bf594}$,
${\bf1650}$ and ${\bf3900}$ occur with multiplicity one
in ${\rm Sym}^2({\bf128})$ and are absent from the
exchange-symmetric NS--NS sector. Since $q$ commutes
with both the little group and coefficient exchange,
it necessarily annihilates these five representations.
By Schur's lemma their embeddings are unique up to
normalization. It therefore suffices to construct any
nonvanishing covariant contraction of the corresponding
irreducible tensor with gamma matrices and the two
elementary vector-spinors, symmetric under coefficient
exchange. We obtain
\eqnn\neutralRRsimple
$$\eqalignno{
 \rho_{9{\rm s}}^{[0]}
 &=\widehat\delta_{mn}g^{(9)}_{a}\gamma^{a}_{\beta\delta}
 \mathsf h_m{}^\beta\otimes\widetilde{\mathsf h}_n{}^\delta,&\neutralRRsimple\cr
 \rho_{156{\rm s}}^{[0]}
 &=g^{(156)}_{amn}\gamma^{a}_{\beta\delta}
 \mathsf h_m{}^\beta\otimes\widetilde{\mathsf h}_n{}^\delta,\cr
 \rho_{594{\rm s}}^{[0]}
 &=-{k_p\over 2M}(g^{(594)}_{abm;n}-g^{(594)}_{abn;m})\gamma^{abp}_{\beta\delta}
 \mathsf h_m{}^\beta\otimes\widetilde{\mathsf h}_n{}^\delta,\cr
 \rho_{1650{\rm s}}^{[0]}
 &=g^{(1650)}_{abc;mn}\gamma^{abc}_{\beta\delta}
 \mathsf h_m{}^\beta\otimes\widetilde{\mathsf h}_n{}^\delta,\cr
 \rho_{3900{\rm s}}^{[0]}
 &=-{k_p\over M}g^{(3900)}_{abcd;mn}\gamma^{abcdp}_{\beta\delta}
 \mathsf h_m{}^\beta\otimes\widetilde{\mathsf h}_n{}^\delta.\cr
}$$
The two symmetric copies of the $\bf126$ have $q^2=0$ and
$q^2=4$. Applying $1-q^2/4$ to the state
$-k_p g^{(126)}_{abmn}\gamma^{abp}_{\beta\delta}
\mathsf h_m{}^\beta\otimes\widetilde{\mathsf h}_n{}^\delta/M$
removes its charged component and gives
\eqnn\neutralRRoneTwoSix
$$\eqalignno{
 \rho_{126{\rm s}}^{[0]}
 &=-{2k_p\over 3M}\big(g^{(126)}_{abmn}\gamma^{abp}_{\beta\delta}-{1\over 16}\widehat\delta_{mn}g^{(126)}_{abcd}\gamma^{abcdp}_{\beta\delta}\big)
 \mathsf h_m{}^\beta\otimes\widetilde{\mathsf h}_n{}^\delta.&\neutralRRoneTwoSix\cr
}$$
The vanishing of $q^2$ on these tensors, their little-group Casimir
and physical vector-spinor constraints have been checked independently.

\newsubsec\masslesspolapp Massless polarization substitutions

For the component
calculations involving massless external states we use the polarization
conventions and relative normalizations derived in \CompanionCharge.

The NS--NS polarization substitutions are
\eqnn\masslessdilatonsubstitution
$$\eqalignno{
 \left.e_m\otimes\widetilde e_n\right|_h
 &=h_{mn},&\masslessdilatonsubstitution\cr
 \left.e_m\otimes\widetilde e_n\right|_{b_0}
 &=(b_0)_{mn},\cr
 \left.e_m\otimes\widetilde e_n\right|_\phi
 &=\phi(\eta_{mn}-k_m\bar k_n-k_n\bar k_m),
 \qquad k^2=\bar k^2=0,\qquad k\cdot\bar k=1.\cr}$$
Denote the massless open gluino by $\chi^\alpha=W^\alpha|$ and
let $a$ denote the R--R axion polarization, $(C_0)_{mn}$ the R--R
two-form partner of the NS--NS two-form $(b_0)_{mn}$, and $c_{mnpq}$
the transverse chiral four-form potential. The subscript 0 on $C_0$
labels the massless two-form state. As in \CompanionCharge, the
direct product of the two gluino wavefunctions gives the R--R
bispinors
\eqnn\appendmasslessRR
$$\eqalignno{
 \left.\chi^\alpha\otimes\widetilde\chi^\beta\right|_a
 &=-{1\over2}F_m\gamma_m^{\alpha\beta}
 =-{i\over2}\phi k_m\gamma_m^{\alpha\beta},&\appendmasslessRR\cr
 \left.\chi^\alpha\otimes\widetilde\chi^\beta\right|_{C_0}
 &=-{1\over4\cdot3!}F_{mnp}\gamma_{mnp}^{\alpha\beta}
 =-{i\over8}k_m(b_0)_{np}\gamma_{mnp}^{\alpha\beta},\cr
 \left.\chi^\alpha\otimes\widetilde\chi^\beta\right|_c
 &=-{1\over8\cdot5!}F_{mnpqr}\gamma_{mnpqr}^{\alpha\beta}
 =-{i\over192}k_m c_{npqr}\gamma_{mnpqr}^{\alpha\beta}.\cr}$$
Here $F_1=da$, $F_3=dC_0$ and $F_5=dc$ are the linearized R--R
field strengths in the component coordinates of this equation,
with $F_5$ self-dual. In the axion and R--R two-form substitutions we have
deliberately used the same polarization coefficients
$\phi$ and $(b_0)_{mn}$ as for their NS--NS partners,
thereby making their relative normalizations manifest.

\ninepoint
\listrefs
\bye